\documentclass[twocolumn]{aastex701}
\usepackage{amsmath}
\usepackage{graphicx}

\shorttitle{JWST and Roman proper motions in NGC 3324 and G286.21+0.17}
\shortauthors{Mart\'{\i}n \& Tata}

\newcommand{\masyr}{mas\,yr$^{-1}$}
\newcommand{\kms}{km\,s$^{-1}$}
\newcommand{\pmra}{\mu_{\alpha*}}
\newcommand{\pmde}{\mu_\delta}
\newcommand{\pmem}{p_\mathrm{mem}}
\newcommand{\ppm}{p_\mathrm{pm}}
\newcommand{\um}{\,$\mu$m}
\def\tablecomments#1{\vskip1pt{\small\vskip1sp\indent\vrule height 11pt depth 2pt
width 0pt\currtabletypesize{\sc Note}.\ {#1}\vskip1pt}}

\begin{document}


\title{A Proper Motion Study in the Carina Star-Forming Region from James Webb Space Telescope and Nancy Grace Roman Space Telescope Observations}

\author[orcid=0000-0002-1208-4833]{E. L. Mart\'{\i}n}
\affiliation{Instituto de Astrof\'{\i}sica de Canarias, E-38205 La Laguna, Tenerife, Spain}
\email[show]{ege@iac.es}

\author[orcid=0009-0005-1055-5848]{R. Tata}
\affiliation{Department of Physics and Astronomy, Ohio University, Athens, OH 45701, USA}
\email[show]{tatar@ohio.edu}

\begin{abstract}
During commissioning in 2026 October, the Nancy Grace Roman Space Telescope imaged two fields in the Carina star-formation complex that had been observed by the James Webb Space Telescope with NIRCam in 2022 and 2024. They include the Cosmic Cliffs, on the rim of the H\,{\sc ii} region of the cluster NGC 3324, and the protocluster G286.21+0.17 (G286). Tied to Gaia DR4, the cross matching of these observations yields proper motions for 10,459 objects, with median uncertainties of 0.6\,\masyr\ over 4.4\,yr in the Cosmic Cliffs and 1.1--1.3\,\masyr\ over 2.5\,yr in G286, where the two-epoch motions are offset by 0.7\,\masyr\ per coordinate. 
We report that out of 84 published young star candidates 
60\% form a component whose mean proper motion is within 0.12\,\masyr\ of NGC 3324; 
faint stars undetected by Gaia contain a co-moving component of 40--80 stars, depending on the field model. 
We do not find a population streaming outward at the 11\,\kms\ of the surrounding H\,{\sc i} shell.
From motions and colors we present 48 candidate members in the Cosmic Cliffs, 17 of them undetected by Gaia and selected mainly by color, and 45 candidates in the G286 protocluster. If confirmed by spectroscopy, some of the candidates could be the first substellar objects identified in this region. 
\end{abstract}

\keywords{\uat{Proper motions}{1295}; \uat{Astrometry}{80}; \uat{Star forming regions}{1565}; \uat{Young star clusters}{1833}; \uat{Pre-main sequence stars}{1290}; \uat{Stellar kinematics}{1608}}

\section{Introduction}\label{sec:intro}

Most stars are thought to form in clustered environments \citep{LadaLada2003,Krumholz2019}, and the H\,{\sc ii} regions that massive stars ionize sweep the surrounding gas into dense shells and ridges. Low-mass young stars are often found on these rims, and they are thought to have been formed deep inside the molecular clouds and later revealed by the ionization and shock fronts coming from massive stars \citep{1962Herbig,ElmegreenLada1977}. Stellar kinematics are a key ingredient to advance on the understanding of the complex interplay between newly formed stars and interstellar material. Proper motions are helpful to identify the members of a young region independently of their colors, and they measure the bulk motion of an embedded population relative to the clusters around it \citep{Wright2020}. Because most young stars have low masses, and the youngest are still embedded in their parental clouds, proper motion measurements benefit from deep multi-epoch infrared observations.

\begin{figure*}
\centering
\includegraphics{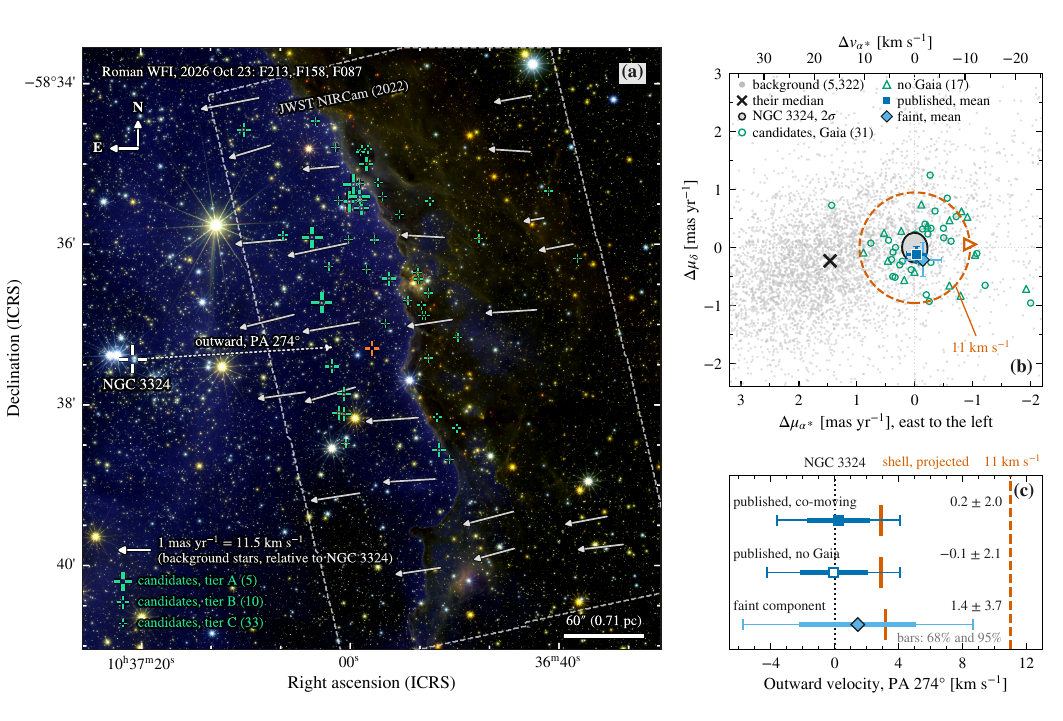}
\caption{Motions of the stars of the Cosmic Cliffs relative to NGC 3324. (a) Roman WFI image of 2026 October 23 in F213, F158 and F087 (red, green, blue), north up and east to the left; the dashed outline is the NIRCam field of 2022. Gray arrows give the median proper motion relative to NGC 3324 of the stars classified as contaminants by \citet{Crompvoets2024}, mostly background stars, with uncertainties below 0.7\,\masyr, in cells of 63\arcsec; the arrow at lower left shows 1\,\masyr\ (11.5\,\kms\ at 2.43\,kpc). Green crosshairs with a central gap mark the 48 candidate members, with longer and thicker arms for tiers B and A (Sect.~\ref{sec:selection}). The white crosshair marks the center of NGC 3324 in the Gaia DR4 fit, the dotted arrow the outward direction (position angle 274\arcdeg), and the small red crosshair the center of the panel, at $(\alpha,\delta)=(10^\mathrm{h}36^\mathrm{m}57.9^\mathrm{s}, -58\arcdeg37\arcmin18\arcsec)$. (b) Proper motions relative to NGC 3324, with $\Delta\pmra$ increasing to the left so that directions match panel (a), and the corresponding velocities at 2.43\,kpc on the top axis: the stars classified as contaminants (gray) and their median (cross), the candidates detected and undetected by Gaia (green circles and triangles), twice the intrinsic dispersion of the cluster (filled ellipse), and the means of the co-moving components of the published young-star candidates (blue square) and of the faint stars undetected by Gaia (light blue diamond), with 68\% uncertainties that include the local and tie terms (Sect.~\ref{sec:errors}). The dashed circle has a radius of 11\,\kms, the expansion speed of the H\,{\sc i} shell \citep{Cappa2008}, and the open triangle shows the outward direction on it. (c) Outward velocity relative to the cluster of the co-moving components of the published candidates (all, and those undetected by Gaia) and of the faint stars, with 68\% (thick) and 95\% (thin) intervals. The dashed line is at 11\,\kms; the short vermilion bars show the outward velocity in the plane of the sky expected if the stars of each component sat on an 11\,\kms\ shell of 8\,pc radius and were seen at their projected separations from the cluster.\label{fig:hero}}
\end{figure*}

The astrometry of the Gaia mission \citep{Gaia2016} has transformed this field for the young regions within about 2\,kpc. With Gaia, the expansion of young clusters and associations has been measured systematically \citep{Kuhn2019}, in individual clusters such as NGC 6530 \citep{Wright2019} and in associations such as Vela OB2 \citep{Armstrong2022}, and the dynamical state of the Orion Nebula Cluster has been modeled in detail \citep{Kounkel2022}; all-sky catalogs now list the astrometric parameters of thousands of clusters \citep{CantatGaudin2020,HuntReffert2023}. Hubble Space Telescope (HST) imaging over several years has measured proper motions of fainter stars in the cores of massive young clusters, such as Westerlund 2 \citep{Sabbi2020,Zeidler2021}, NGC 346 \citep{Sabbi2022}, the Arches cluster \citep{Hosek2015} and the Orion Nebula Cluster \citep{Kim2019,Platais2020}, and HST positions tied to the Gaia frame have pushed such measurements to fainter stars \citep{delPino2022,McKinnon2024}. Gaia, however, is an optical instrument limited to $G\approx21$ \citep{GaiaDR3}, and HST has observed few young regions at several epochs, so precise motions of the low-mass population of embedded regions beyond are scarce. Deep infrared imaging of nearby young open clusters has revealed substellar objects down to the planetary-mass regime with the James Webb Space Telescope (JWST)  \citep{
Luhman2024,Langeveld2024,DeFurio2025} and Euclid \citep{Martin2025,2026Barrado,2026Tsilia}, and JWST has charted the low-mass content of more distant massive clusters \citep{Muzic2017,Muzic2019,AlmendrosAbad2023,Guarcello2025}. The membership of these faint objects has been assigned mainly from photometry, sometimes supported by spectra; proper motions are seldom available and would add a criterion that is independent of both \citep{Bouy2025}.

The Carina Nebula complex, with 65 O-type stars, is the richest nearby laboratory for star formation under the feedback of massive stars \citep{Smith2006,SmithBrooks2008}. Its young stars have been cataloged in X-rays by the Chandra Carina Complex Project \citep{Townsley2011,Feigelson2011}, in the mid-infrared with Spitzer \citep{Smith2010,Povich2011} and in the near-infrared with HAWK-I at the Very Large Telescope and with the Visible and Infrared Survey Telescope for Astronomy \citep[VISTA;][]{Preibisch2011,Preibisch2014b}, and the low-mass populations of its central clusters have been studied spectroscopically \citep{Damiani2017,Itrich2024}. HST images have measured the proper motions of jets from its embedded protostars \citep{ReiterSmith2014,Reiter2017}. Gaia has given the distances and kinematics of its optically visible clusters and massive stars \citep{Shull2021,Goppl2022,Berlanas2023,Goppl2025} and of its young stellar objects \citep{Yang2026}. On the northwestern side of the complex, the cluster NGC 3324 ionizes the H\,{\sc ii} region Gum 31 \citep{Cappa2008}, whose shell contains young stellar objects \citep{Ohlendorf2013,Preibisch2014,Duronea2015} and a molecular complex that extends toward the Carina Nebula \citep{Rebolledo2016}. The JWST Early Release Observations \citep{Pontoppidan2022} imaged the rim of this H\,{\sc ii} region, now known as the Cosmic Cliffs, and revealed outflows from embedded protostars \citep{Reiter2022}, substructure in the bubble wall \citep{Dewangan2023} and hundreds of young-star candidates \citep{Crompvoets2024}. North of Gum 31, the dense clump G286.21+0.17 (hereafter G286) is forming a massive protocluster \citep{Barnes2010,Andersen2017,Cheng2018,Cheng2020}, whose hub-filament system has also been imaged with JWST \citep{Dewangan2026}. Its young stars have been observed with HST and JWST to measure the kinematics of the forming cluster \citep{Andersen2023,Kane2025}.

Infrared astrometry with space telescopes can extend proper motions to the faint embedded population. The Near Infrared Camera (NIRCam) of JWST \citep{Gardner2023,Rieke2023} has already been used for astrometry of star clusters \citep{Nardiello2022,Nardiello2023}, and JWST images combined with HST images have given proper motions \citep{Libralato2023}. The Nancy Grace Roman Space Telescope \citep{Spergel2015,Akeson2019} carries the Wide Field Instrument (WFI), whose eighteen $4096\times4096$ infrared detectors \citep{Mosby2020} sample a field of 0.28\,deg$^2$ at 0.11\arcsec\ per pixel. Its astrometric potential, alone and in combination with Gaia, was recognized during its design \citep{WFIRST2019,McKinnon2026}, and its surveys will include the Galactic plane \citep{Schlieder2024,RomanGPS2025}. Roman began its commissioning in 2026, and the first public images include a field in Carina that overlaps both JWST fields. The fourth Gaia data release \citep[DR4;][]{GaiaDR4}, which extends to fainter stars with smaller astrometric uncertainties than DR3 \citep{Hernandez2026}, provides the reference frame.

This work explores what Roman, together with JWST, can contribute to the kinematics of young stars in massive star-forming regions beyond 2\,kpc. In Carina we use the motions to ask whether the young stars of the Cosmic Cliffs move outward from NGC 3324 with the expanding H\,{\sc ii} region or stay with the cluster (Fig.~\ref{fig:hero}). The paper is structured as follows. Section~\ref{sec:obs} describes the JWST, Roman and HST observations, and Sect.~\ref{sec:regions} the two regions they cover. Section~\ref{sec:astrometry} explains the astrometry and the error calibration. Section~\ref{sec:bulk} describes the bulk kinematics of NGC 3324 from Gaia DR4 and from the infrared motions of its embedded population, the motion of that population relative to the cluster, and the bulk motion of the hub of G286. Section~\ref{sec:members} uses stars with a high Gaia DR4 cluster probability as benchmarks, describes the selection of candidate members, and presents the candidates in the Cosmic Cliffs and the targets in the hub of G286. Section~\ref{sec:final} discusses what the motions show and what Roman can do for this topic.

\section{Observations}\label{sec:obs}

\begin{deluxetable*}{lllllll}
\tablecaption{Observations used for the astrometry.\label{tab:obs}}
\tabletypesize{\footnotesize}
\tablehead{\colhead{Telescope} & \colhead{Instrument} & \colhead{Program} & \colhead{Field} & \colhead{Date} & \colhead{Exposure [s]} & \colhead{Filters used}}
\startdata
JWST & NIRCam & 2731 & Cosmic Cliffs & 2022 Jun 3 & 161--290 & F090W, F187N, F200W \\
JWST & NIRCam & 3768 & G286 & 2024 Apr 19--20 & 183--290 & F115W, F162M, F182M, F200W \\
Roman & WFI & 1059 & both & 2026 Oct 23 & 193--285 & F087, F158, F184, F213 \\
HST & ACS, WFPC2 & 9857, 10475, 11800 & Cosmic Cliffs & 2004--2008 & \nodata & six bands$^\mathrm{a}$ \\
HST & WFC3/IR & 13742, 14595, 14680 & G286 & 2014--2018 & \nodata & six bands$^\mathrm{b}$ \\
\enddata
\tablecomments{$^\mathrm{a}$ACS/WFC F550M, F658N and F660N; WFPC2 F502N, F656N and F673N. $^\mathrm{b}$F110W, F128N, F130N, F139M, F160W and F167N. The long-wavelength NIRCam channel observed F335M, F444W and F470N in program 2731, and F356W, F405N, F410M and F470N in program 3768; Roman also observed F062, F106, F129 and F146. Each Roman filter consists of 18 exposures with all 18 detectors; we used the 112 detector exposures that overlap the NIRCam fields in the four listed filters. The narrow-band F187N exposures, in which fewer Gaia stars saturate, serve only to tie other exposures to the Gaia frame. The HST images provide earlier epochs for the stars in common with the infrared catalog (Sect.~\ref{sec:astrometry}).}
\end{deluxetable*}

The observations are listed in Table~\ref{tab:obs}. JWST observed the Cosmic Cliffs on 2022 June 3 as part of the Early Release Observations \citep[program 2731;][]{Pontoppidan2022}, with NIRCam in six filters: there are 160 short-wavelength detector exposures of 161\,s in each of F090W and F200W, and 64 of 290\,s in F187N. JWST observed G286 on 2024 April 19--20 \citep[program 3768;][]{Andersen2023} with NIRCam in eight filters, with 96 detector exposures of 183--290\,s in each short-wavelength filter. We used the calibrated exposures produced by the JWST pipeline \citep{Bushouse2022}.

Roman imaged a field of about $1\fdg1\times1\fdg5$ in Carina on 2026 October 23, during its commissioning (program 1059). Each of its eight filters was observed with 18 exposures of 108--285\,s, six dithered exposures at each of three mosaic positions, so that the mosaic covers the gaps between detectors. Both JWST fields are within this mosaic. We used the calibrated detector images in F087, F158, F184 and F213, with exposures of 193--285\,s, because these filters are closest in wavelength to the NIRCam bands used for positions.

Older images from HST lengthen the time baseline. In the Cosmic Cliffs, the Advanced Camera for Surveys \citep[ACS;][]{Sirianni2005} and the Wide Field and Planetary Camera 2 \citep[WFPC2;][]{Holtzman1995} imaged parts of the field in narrow and medium bands between 2004 and 2008, including the H$\alpha$ survey of the Carina Nebula \citep{Smith2010b}. G286 was observed in 2014--2018 with the infrared channel of the Wide Field Camera 3 \citep[WFC3/IR;][]{Kimble2008}, in programs designed to measure the motions of its young stars. For the candidate members we also used the images of the JWST Mid-Infrared Instrument \citep[MIRI;][]{WrightMIRI2023} from program 2731 and the Spitzer images of the Galactic Legacy Infrared Mid-Plane Survey Extraordinaire \citep[GLIMPSE;][]{Benjamin2003}. Our reference frame comes from Gaia DR4 \citep{GaiaDR4}, whose astrometry refers to the epoch J2017.5 \citep{Hernandez2026}.

\section{The regions covered}\label{sec:regions}

\begin{figure*}
\centering
\includegraphics{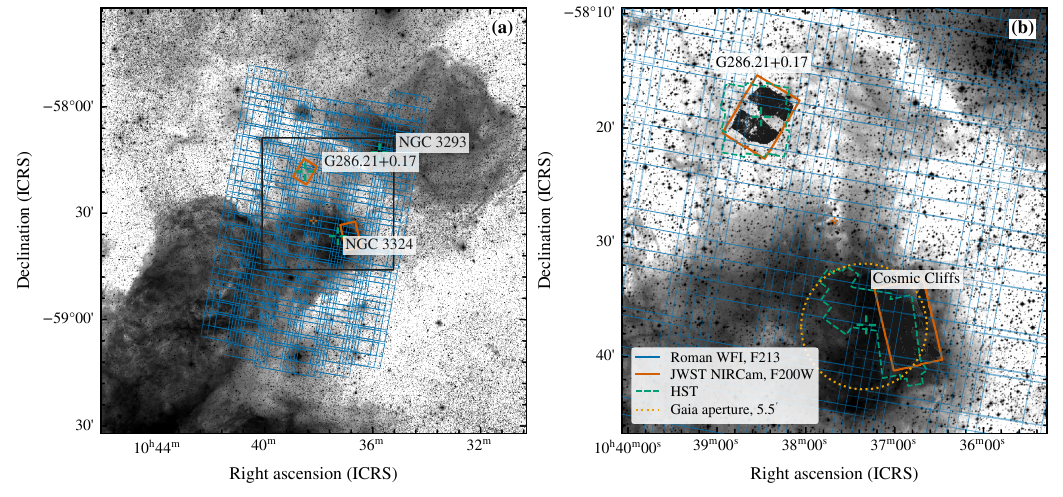}
\caption{The fields on a red image of the second Digitized Sky Survey (DSS2). (a) The Roman F213 detector footprints of program 1059 (blue), the NIRCam F200W footprints of the two JWST programs (red) and the centers of three clusters (green crosshairs). The black square shows the area of panel (b). (b) The two JWST fields with the HST footprints used for the astrometry (green dashed), the 5\farcm5 aperture of the Gaia DR4 analysis of NGC 3324 (orange dotted) and the positions of the measured motions (black dots). A small red crosshair marks the center of each panel, at $(\alpha,\delta)=(10^\mathrm{h}38^\mathrm{m}12^\mathrm{s}, -58\arcdeg32\arcmin57\arcsec)$ in (a) and $(10^\mathrm{h}37^\mathrm{m}41^\mathrm{s}, -58\arcdeg28\arcmin11\arcsec)$ in (b). Coordinates are in the International Celestial Reference System (ICRS); north is up and east to the left.\label{fig:sky}}
\end{figure*}

Figure~\ref{fig:sky} shows the two fields. The Cosmic Cliffs field covers 32.2\,arcmin$^2$ of the northwestern rim of the H\,{\sc ii} region excavated by NGC 3324, where the ionization front meets a dense molecular ridge (Fig.~\ref{fig:hero}a). The center of the cluster itself, with the O stars that ionize the region \citep{Carraro2001,Bisht2021}, lies 1\farcm4 east of the edge of the NIRCam field and inside the Roman mosaic. Published distances of NGC 3324 based on the parallaxes of Gaia Early Data Release 3 (EDR3) and DR3 are 2.3--2.4\,kpc \citep{Goppl2022,Goppl2025}. The rim contains young stars at several evolutionary stages, from protostars that drive jets \citep{Reiter2022} to disk-free pre-main-sequence stars, and 450 of the 19,497 sources in the published NIRCam catalog are classified as young-star candidates from their infrared colors \citep{Crompvoets2024}.

The second field, 25.7\,arcmin$^2$ in size, is centered on G286, 20\arcmin\ north-northeast of NGC 3324. This massive clump contains a young embedded cluster seen in the near-infrared \citep{Andersen2017}, a population of dense cores \citep{Cheng2018} and protostellar disks \citep{Cheng2022}, gas that is falling onto a central hub \citep{Cheng2020} and an outbursting young star \citep{Cheng2020b}. Its stars are more deeply embedded than those of the Cosmic Cliffs, and only four of the stars with measured motions are in the Spitzer/IRAC Candidate YSO catalog \citep[SPICY;][]{Kuhn2021}, which selects young stellar objects from images of the Spitzer Infrared Array Camera. Several young clusters of the complex, among them NGC 3293 (Fig.~\ref{fig:sky}), fall in the Roman mosaic but outside both NIRCam fields; a second Roman epoch would measure their motions.

\section{Astrometry}\label{sec:astrometry}

\subsection{Positions and the Gaia DR4 reference frame}\label{sec:frame}

We measured positions in the calibrated detector pixels of every exposure, before any resampling, by fitting empirical point-spread functions \citep{AndersonKing2000,Bellini2011,Nardiello2022} built for each detector exposure from its isolated bright stars, and converted them to sky coordinates with the distortion solution attached to each exposure. Stars that saturate the cores of the short NIRCam exposures were measured from the unsaturated wings of their images (Appendix~\ref{app:astrometry}).

From the 222,153 DR4 sources within 0\fdg65 of the center of the observed area we kept as Gaia stars the 169,897 that have a full astrometric solution flagged as reliable, are at least 0\farcs2 from any other DR4 source, and have a renormalized unit weight error below 1.4. The separation cut removes close pairs, whose solutions can be affected by the companion \citep{Harrison2026}. We corrected every parallax by the tentative parallax bias given for each source in DR4 (median $-0.052$\,mas in this field), because the validation of DR4 finds a systematic shift of the parallaxes toward smaller values \citep{Fabricius2026}. We divided these stars at random into three groups. Two thirds, the reference stars, define the transformations; the others are split between calibration stars, which set any error term that must be added to the uncertainties, and test stars, which serve only to check the result (Sect.~\ref{sec:errors}).

For each exposure we propagated the reference stars to the epoch of observation with their proper motions and parallaxes and fitted an affine transformation from the measured to the Gaia positions, refined by a local correction where the exposure has enough reference stars. Many NIRCam detectors and HST exposures contain too few unsaturated Gaia stars for a direct fit, and we transformed them instead onto the positions of stars measured in directly tied exposures of the same epoch. In G286 no NIRCam exposure contains enough unsaturated Gaia stars, so there the anchor is a fit of the wings of saturated Gaia stars in 32 F162M detector exposures together with the geometry of the focal plane, to which the other exposures of that epoch are referred. Appendix~\ref{app:astrometry} lists the numbers of exposures tied in each way.

\subsection{Proper motions}\label{sec:motions}

Within each epoch we combined the repeated detections of a star in each band into a band position. Its covariance has two parts: a random error, from the centroid errors and the scatter of the repeated measurements, and a transformation term, from the scatter of the reference stars about the transformations, which is common to all positions of the same epoch. Because every position is tied to the same Gaia stars, positions at different epochs have correlated errors; we propagated the influence of each reference star on each band position and kept these covariances between epochs.

We fitted a linear motion, $(\pmra,\pmde)$ with $\pmra=\mu_\alpha\cos\delta$, and an annual parallax to the band positions of each star by generalized least squares, with the Gaia DR4 parallax and its error as a prior where available, so that the motion of every star, Gaia stars included, comes from its images. For the other stars the prior is $0.435\pm0.435$\,mas, which spans the distances of the cluster and of the background stars that dominate the infrared images. Because the two epochs fall in different seasons, a wrong parallax shifts the fitted motion, mainly in $\pmra$; the catalog lists this sensitivity for every star (Appendix~\ref{app:astrometry}). Archival HST positions were added where a star has a unique counterpart. We call a fit good when its $\chi^2$ probability, $p_\mathrm{fit}$, exceeds 0.01, both uncertainties are below 5\,\masyr, and the positions of the star in different bands of one epoch agree.

The red-band sample pairs the NIRCam F200W positions in the Cosmic Cliffs, or the F162M, F182M and F200W positions in G286, with the Roman F158, F184 and F213 positions. These bands are close in wavelength, which limits color-dependent centroid shifts. We then matched the remaining sources between the bluest bands (NIRCam F090W or F115W and Roman F087) or, where one end was missing, between a blue and a red band, and call these the blue-band additions.

\subsection{Error calibration}\label{sec:errors}

\begin{deluxetable*}{lllrrrrrrr}
\tablecaption{Comparison of the measured motions with Gaia DR4 for Gaia stars withheld from the transformations.\label{tab:valid}}
\tablehead{\colhead{Field} & \colhead{Solution} & \colhead{Stars} & \colhead{$N$} & \multicolumn{2}{c}{Median residual [\masyr]} & \multicolumn{2}{c}{Scatter [\masyr]} & \multicolumn{2}{c}{Scatter/uncertainty} \\
\colhead{} & \colhead{} & \colhead{} & \colhead{} & \colhead{$\pmra$} & \colhead{$\pmde$} & \colhead{$\pmra$} & \colhead{$\pmde$} & \colhead{$\pmra$} & \colhead{$\pmde$}}
\startdata
Cosmic Cliffs & JWST and Roman & test & 92 & +0.06 & +0.07 & 0.59 & 0.57 & 0.69 & 0.65 \\
Cosmic Cliffs & JWST and Roman & calibration & 76 & +0.04 & $-$0.06 & 0.74 & 0.51 & 0.85 & 0.62 \\
Cosmic Cliffs & with HST & test & 14 & $-$0.34 & +0.03 & 0.74 & 0.32 & 1.41 & 1.07 \\
Cosmic Cliffs & with HST & calibration & 15 & +0.06 & $-$0.11 & 0.54 & 0.35 & 1.00 & 1.05 \\
G286 & JWST and Roman & test & 23 & +0.69 & +0.64 & 1.59 & 1.71 & 1.03 & 0.81 \\
G286 & JWST and Roman & calibration & 18 & +0.73 & +0.81 & 1.32 & 1.11 & 1.06 & 0.66 \\
G286 & with HST & test & 13 & +0.02 & +0.00 & 0.18 & 0.56 & 0.51 & 1.39 \\
G286 & with HST & calibration & 13 & +0.01 & $-$0.14 & 0.27 & 0.36 & 1.00 & 1.04 \\
\enddata
\tablecomments{Residuals are measured minus Gaia DR4 proper motion. The scatter is 1.4826 times the median absolute deviation; the last two columns divide each residual by the quadrature sum of the two uncertainties. Test and calibration stars were withheld from the transformations; the calibration stars set the added error term, which is zero for the JWST and Roman solutions in both fields.}
\end{deluxetable*}

We checked the uncertainties against the Gaia DR4 proper motions of the calibration and test stars, which were withheld from the transformations (Table~\ref{tab:valid}). The calibration stars determine whether a term must be added in quadrature to the uncertainties of a field, and the test stars provide an independent check. Both groups have $G=16$--21 and F200W $=13$--17\,mag. In the Cosmic Cliffs, the 92 test stars have median residuals of $+0.06$ and $+0.07$\,\masyr, each uncertain by 0.06\,\masyr, so the JWST and Roman motions are on the Gaia DR4 frame within that uncertainty; we add it to every mean motion of a population as the uncertainty of the tie to the Gaia frame. The 14 test stars with HST positions have a median residual of $-0.34$\,\masyr\ in $\pmra$ and scatter 1.4 times more than expected, a marginal excess for so few stars. The residuals of the JWST and Roman motions scatter 0.69 and 0.65 times as much as their uncertainties imply, because for these bright stars the uncertainties are dominated by the transformation terms, which we count in full for every star although they are partly common to all stars of an epoch; no error term needs to be added.

The Gaia stars are too bright to test the random errors of the faint stars, which dominate the uncertainties beyond F200W $\approx21$. For these we used the positions that the Roman F158 and F213 images give for the same star at the same epoch, which are independent measurements. For the 3407 stars of the Cosmic Cliffs without a Gaia counterpart, most of them fainter than F200W $=19$\,mag, the differences scatter 0.80--1.07 times as much as their random errors imply, and the NIRCam F090W and F200W positions agree better than their errors imply. In a single Roman exposure, the positions of stars with signal-to-noise ratios of 30--100 repeat to 2.7--3.5\,mas between dithers, or 0.025--0.03 pixel, including the transformation of each exposure. The residuals of the withheld Gaia stars show no trend with F090W$-$F200W color between 0.2 and 6.5\,mag (slopes of $-0.10\pm0.09$ and $+0.05\pm0.09$\,\masyr\ per magnitude), so color-dependent centroid shifts between the NIRCam and Roman bands are below the uncertainties for stars of these colors.

Errors shared by the stars of one region of the field, for example through the local corrections of the transformations, do not average out in the mean motion of a population, and two groups of stars measure them. Divided by position into four to eight regions, the mean residuals of the withheld stars, and the median motions of the 4938 unsaturated stars classified as contaminants by \citet{Crompvoets2024}, differ from region to region by up to 0.20\,\masyr\ in $\pmra$ more than their uncertainties allow; in $\pmde$ the withheld stars show no excess, and the contaminants up to 0.14\,\masyr. The two patterns do not agree, so the bright withheld stars, all but one measured from the wings of saturated images, cannot be used to correct the faint ones, and part of the variation of the contaminants may be real, since the cloud hides the more distant stars in some regions more than in others. We nevertheless treat 0.20 and 0.14\,\masyr\ as offsets common to the stars of each region and independent between regions, and add to the mean motion of each population of Sect.~\ref{sec:embedded} its share of these offsets, which depends on how its members are spread over the regions: 0.09--0.11\,\masyr\ in $\pmra$ and 0.06--0.08\,\masyr\ in $\pmde$, comparable to the statistical uncertainties of those means.

In G286 the residuals of the 41 withheld stars scatter as expected about a common offset of $(+0.69\pm0.26,+0.71\pm0.27)$\,\masyr\ (Table~\ref{tab:valid}). An offset common to all stars of the region shifts their motions without increasing their scatter, and this one is consistent with the transformation term of the 2024 NIRCam epoch: none of its exposures could be tied directly to unsaturated Gaia stars (Sect.~\ref{sec:frame}), and its transformation terms, 1.8 and 2.3\,mas against 1.4--1.5\,mas for the other epochs, contribute together with the Roman term 0.9 and 1.1\,\masyr\ to the uncertainty of every two-epoch motion in G286. The 13 test stars with HST positions and baselines of 9--12\,yr have median residuals of $+0.02$ and $+0.00$\,\masyr, so the motions with HST positions are on the Gaia frame. The catalog lists the two-epoch motions as measured, with the offset stated here; we use the motions with HST positions wherever an absolute motion in G286 matters (Sect.~\ref{sec:g286bulk}), and Sect.~\ref{sec:g286} shows how the selection of hub targets changes when the offset is subtracted.

\subsection{The catalog}\label{sec:catalog}

\begin{deluxetable}{llrccc}
\tablecaption{Proper-motion catalog by field and adopted solution.\label{tab:catalog}}
\tablehead{\colhead{Field} & \colhead{Motions} & \colhead{$N$} & \colhead{Baseline} & \multicolumn{2}{c}{Median uncertainty} \\
\colhead{} & \colhead{} & \colhead{} & \colhead{[yr]} & \colhead{$\pmra$} & \colhead{$\pmde$}}
\startdata
Cosmic Cliffs & red bands & 5{,}591 & 4.4 & 0.61 & 0.56 \\
Cosmic Cliffs & blue bands & 1{,}114 & 4.4 & 0.64 & 0.60 \\
Cosmic Cliffs & with HST & 109 & 18.2--22.2 & 0.48 & 0.27 \\
G286 & red bands & 2{,}426 & 2.5 & 1.11 & 1.30 \\
G286 & blue bands & 82 & 2.5 & 1.28 & 1.36 \\
G286 & with HST & 1{,}137 & 9.1--12.1 & 0.31 & 0.37 \\
\enddata
\tablecomments{Uncertainties in \masyr. Motions from JWST and Roman positions in the red bands or in the blue bands (Sect.~\ref{sec:motions}), or with HST positions added (both samples).}
\end{deluxetable}

\begin{figure*}
\centering
\includegraphics{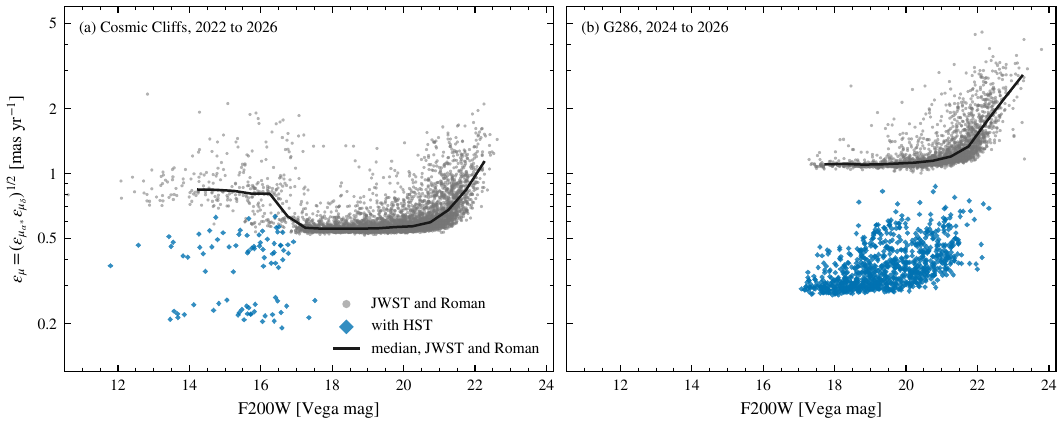}
\caption{Geometric mean of the two proper-motion uncertainties against F200W magnitude in the red-band sample, for solutions from JWST and Roman (gray points, black line for the running median) and with HST positions added (blue diamonds). In G286 (b) the F200W magnitudes come from the 2024 NIRCam point-spread-function fluxes, placed on the Vega scale with the zero point of the 2022 F200W fluxes of the Cosmic Cliffs stars.\label{fig:precision}}
\end{figure*}

The catalog contains 10,459 proper motions, 6814 in the Cosmic Cliffs and 3645 in G286 (Table~\ref{tab:catalog}; Appendix~\ref{app:catalog} lists its contents). The red-band sample accounts for 5686 of the Cosmic Cliffs motions, 95 of them with HST positions, and for 3445 of the G286 motions, 1019 with HST positions. Positions tied to Gaia in at least two exposures per band at both epochs cover 16.6\,arcmin$^2$ of the Cosmic Cliffs field and 13.4\,arcmin$^2$ of G286, about half of each NIRCam field, and within this area crowding, saturation and bright nebulosity remove further sources. Figure~\ref{fig:precision} shows the uncertainties as the geometric mean $\epsilon_\mu$ of the two, a single measure of precision that lies between the uncertainties of the two coordinates. In the Cosmic Cliffs the uncertainty is close to 0.56\,\masyr\ from F200W $=17$ to 21\,mag, where the transformation terms set it, and it rises to 1.2\,\masyr\ at F200W $=22$. Stars brighter than F200W $\approx16.7$ have larger uncertainties, 0.8\,\masyr, because their positions come from the wings of saturated images. In G286, where the baseline is shorter and the transformation terms larger, the uncertainty is 1.1\,\masyr\ to F200W $=20$ and 1.8\,\masyr\ at 22. The 1246 motions that include HST positions have median uncertainties of 0.31 and 0.36\,\masyr. Most stars in the catalog are beyond the reach of Gaia: of the 6814 in the Cosmic Cliffs, 6120 have no DR4 counterpart of any kind within 0\farcs2. At 2.43\,kpc (Sect.~\ref{sec:gaia}), the typical uncertainty of 0.56\,\masyr\ corresponds to 6.5\,\kms.

\section{Bulk kinematics}\label{sec:bulk}

\subsection{NGC 3324 in Gaia DR4}\label{sec:gaia}

\begin{deluxetable*}{lrrcccc}
\tablecaption{Mean motions of NGC 3324 and of the young population in the Cosmic Cliffs.\label{tab:bulk}}
\tabletypesize{\footnotesize}
\tablehead{\colhead{Sample} & \colhead{$N_\mathrm{c}$} & \colhead{$N_{0.9}$} & \colhead{$\pmra$} & \colhead{$\pmde$} & \colhead{$\varpi$} & \colhead{$\sigma_{\pmra}$, $\sigma_{\pmde}$} \\
\colhead{} & \colhead{} & \colhead{} & \colhead{[\masyr]} & \colhead{[\masyr]} & \colhead{[mas]} & \colhead{[\masyr]}}
\startdata
Gaia DR4, $r<3^\prime$ & 280 & 141 & $-$7.080 $\pm$ 0.010 & +2.743 $\pm$ 0.011 & 0.4107 $\pm$ 0.0020 & 0.10, 0.11 \\
Gaia DR4, $r<5\farcm5$ & 435 & 137 & $-$7.092 $\pm$ 0.009 & +2.757 $\pm$ 0.010 & 0.4113 $\pm$ 0.0018 & 0.11, 0.13 \\
Gaia DR4, $r<8^\prime$ & 501 & 98 & $-$7.090 $\pm$ 0.009 & +2.749 $\pm$ 0.010 & 0.4123 $\pm$ 0.0017 & 0.12, 0.13 \\
Published young-star candidates & 50 & \nodata & $-$7.12$^{+0.11}_{-0.11}$ & +2.64$^{+0.09}_{-0.09}$ & \nodata & \nodata \\
Same, undetected by Gaia & 38 & \nodata & $-$7.10$^{+0.13}_{-0.13}$ & +2.59$^{+0.11}_{-0.11}$ & \nodata & \nodata \\
Faint co-moving component & 42 & \nodata & $-$7.23 $\pm$ 0.30 & +2.55 $\pm$ 0.28 & \nodata & $<$0.49 \\
Same, uncertainties $\times0.8$ & 44 & \nodata & $-$7.27 & +2.54 & \nodata & $<$0.38 \\
Same, uncertainties $\times1.35$ & 39 & \nodata & $-$7.01 & +2.40 & \nodata & $<$0.74 \\
Same, field of three Gaussians & 45 & \nodata & $-$7.31 & +2.51 & \nodata & \nodata \\
Same, field of six Gaussians & 43 & \nodata & $-$7.11 & +2.48 & \nodata & \nodata \\
Same, field from F200W $>19$ & 79 & \nodata & $-$7.30 & +2.57 & \nodata & \nodata \\
\enddata
\tablecomments{$N_\mathrm{c}$: fitted number of stars in the cluster or co-moving component. Gaia DR4 rows: cluster component of the mixture fitted inside the given radius from the cluster center; $N_{0.9}$ is the number of stars with a cluster probability above 0.9, which falls at 8\arcmin\ because the field grows faster than the cluster, and the last column gives the intrinsic dispersions. Uncertainties of the Gaia means are statistical and conditional on the field model, and the parallaxes include the DR4 tentative bias correction. Other rows: JWST and Roman motions in the Cosmic Cliffs, with statistical uncertainties only (Sect.~\ref{sec:embedded} adds the local and tie terms). Published young-star candidates: 68\% profile-likelihood intervals. Faint co-moving component: standard deviation of the mean in simulations of the fitted model; its variants, with scaled uncertainties or other field models (three or six Gaussians, or four fitted only to stars fainter than F200W $=19$), are best fits. For the faint component the last column is the 95\% upper limit on an isotropic intrinsic dispersion.}
\end{deluxetable*}

\begin{figure*}
\centering
\includegraphics{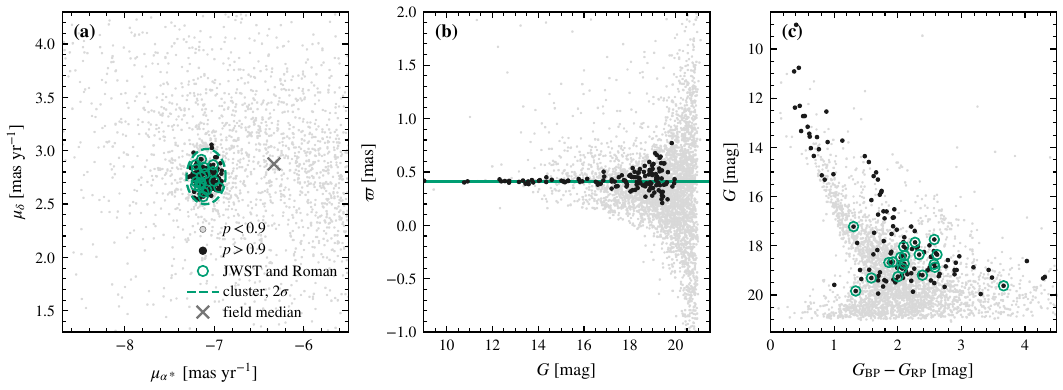}
\caption{Gaia DR4 stars within 5\farcm5 of the center of NGC 3324. (a) Proper motions; (b) parallax against $G$ magnitude; (c) color-magnitude diagram in $G$ and the color $G_\mathrm{BP}-G_\mathrm{RP}$ between the blue and red Gaia photometers. Black points have a cluster probability above 0.9 in the mixture model, gray points below. The green dashed ellipse marks twice the intrinsic dispersion of the cluster, the green line in (b) its mean parallax, and the gray cross the median motion of the field stars outside 8\farcm25. Green rings mark the 19 cluster stars in this aperture that also have JWST and Roman motions; a twentieth such star (Sect.~\ref{sec:benchmarks}) lies outside it.\label{fig:gaia}}
\end{figure*}

We measured the mean motion and parallax of NGC 3324 from the Gaia DR4 stars with a renormalized unit weight error below 1.4 within 5\farcm5 of its center, with a mixture of a cluster and a field population in proper motion and parallax. The cluster is a Gaussian with a free mean and intrinsic covariance. The field is a five-component Gaussian mixture fitted to the stars between 8\farcm25 and 22\arcmin\ from the center, from which we subtracted the median observational covariance. Both populations are convolved with the uncertainties and correlations of each star \citep[e.g.,][]{Bovy2011}. Because the likelihood of such a mixture can have several maxima, we searched it from 16 starting points and adopted the highest maximum whose cluster component has a proper-motion dispersion below 6\,\kms\ at the distance of the cluster, several times the dispersions of young clusters \citep{Kuhn2019}. In this aperture all 16 starts end with such a component, and the adopted maximum is the highest of all. The search matters for the distance: a fit from a single starting point ends at a lower maximum with the same proper motion within 0.013\,\masyr\ and a parallax of 0.394\,mas, which would place the cluster 0.11\,kpc farther.

The results are in Table~\ref{tab:bulk} and Fig.~\ref{fig:gaia}. Inside 5\farcm5, the cluster component has about 435 stars, 137 of them with a cluster probability above 0.9. The cluster has a mean proper motion of $(\pmra,\pmde)=(-7.092\pm0.009,+2.757\pm0.010)$\,\masyr\ and a mean parallax of $0.4113\pm0.0018$\,mas, which places it at 2.43\,kpc. Fits within 3\arcmin\ and 8\arcmin\ give the same motion within 0.014\,\masyr\ and the same parallax within 0.001\,mas. A systematic parallax error of 0.01\,mas, smaller than the bias correction we applied, would move the distance by 60\,pc. The intrinsic proper-motion dispersions of 0.11 and 0.13\,\masyr\ correspond to 1.3 and 1.5\,\kms, typical of young clusters \citep{Kuhn2019}, and the intrinsic parallax dispersion of 0.010\,mas is below the resolution of the parallaxes. The cluster stars form a pre-main sequence at $G=16$--20 in the color-magnitude diagram, with its brightest stars above it (Fig.~\ref{fig:gaia}c).

From Gaia DR3, \citet{Goppl2025} found $(-7.07,+2.87)$\,\masyr\ and 2.38\,kpc for NGC 3324, 0.11\,\masyr\ from our value in $\pmde$, and $(-7.12,+2.76)$\,\masyr\ and 2.51\,kpc for a group of 24 stars on the side of the Cosmic Cliffs, which matches our value within 0.03\,\masyr; earlier proper motions of the cluster are given by \citet{Bisht2021}. Relative to the Sun, NGC 3324 moves by 7.6\,\masyr\ (88\,\kms), but it is only 0.77\,\masyr\ (8.9\,\kms) from the median motion of the field stars outside 8\farcm25 (Fig.~\ref{fig:gaia}a), because the field stars along this line of sight share the rotation of the Galactic disk. In the infrared images the field is dominated by stars behind the cloud: the 5322 stars with good fits that \citet{Crompvoets2024} classify confidently as contaminants have a median motion of $(-5.63,+2.53)$\,\masyr, 1.5\,\masyr\ from the cluster toward the east, and scatter by 1.4 and 0.9\,\masyr\ about it (Fig.~\ref{fig:hero}a, b). In the infrared, cluster and field motions thus overlap within the uncertainty of a single motion.

\subsection{The embedded population in the Cosmic Cliffs}\label{sec:embedded}

\begin{figure*}
\centering
\includegraphics{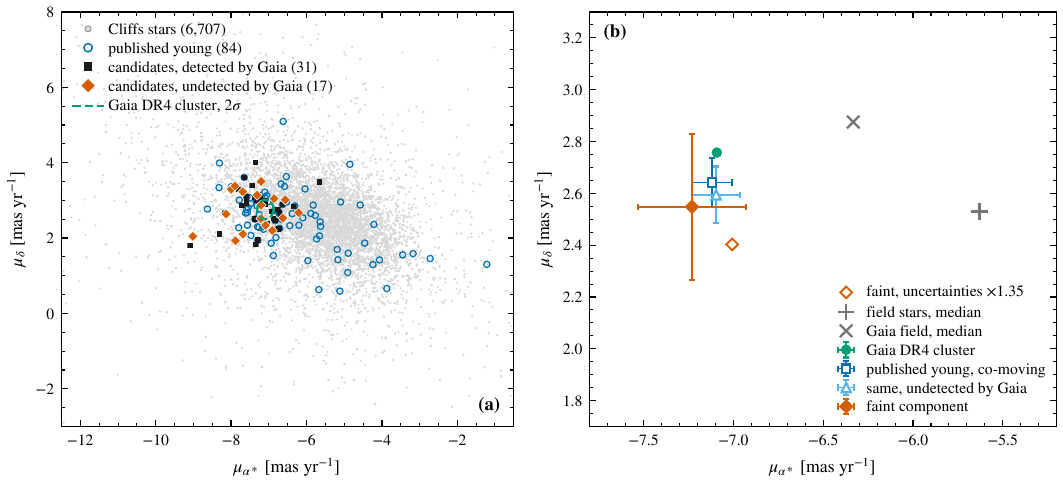}
\caption{JWST and Roman proper motions in the Cosmic Cliffs. (a) Stars with a good fit (gray), published young-star candidates \citep{Crompvoets2024} (blue rings) and the candidate members of this work detected and undetected by Gaia (black squares and red diamonds); the green dashed ellipse marks twice the intrinsic dispersion of NGC 3324 in Gaia DR4. (b) Mean motions with 68\% statistical uncertainties: the Gaia DR4 cluster, the co-moving component of the published young-star candidates (all, and those undetected by Gaia), the faint co-moving component (open diamond: best fit with the uncertainties scaled by 1.35), and the medians of the field stars in the infrared images and in Gaia DR4.\label{fig:vpd}}
\end{figure*}

The young-star candidates that \citet{Crompvoets2024} selected from their NIRCam colors provide a sample of the embedded young population chosen independently of kinematics. Of the 450 candidates, 84 (19\%) have a good fit. They are the brighter and less reddened part of the list, since the median published candidate has F200W $=20.6$\,mag; the others are too faint or too red for the Roman images, blended, or outside the area covered at both epochs. We fitted the motions of the 84 with a mixture of the Gaia DR4 cluster, with its mean and intrinsic covariance, and a field model, both convolved with the individual uncertainties. The field model is a four-component Gaussian mixture fitted, with deconvolution of the individual uncertainties, to the 4371 stars classified as contaminants that belong to the red-band sample and have NIRCam colors, so that it shares the magnitude and extinction selection of the infrared sample; field models with three or six Gaussians, or with four fitted only to the stars fainter than F200W $=19$, change the fraction below by at most 0.01 and the mean by less than 0.01\,\masyr. A fraction of $0.60^{+0.07}_{-0.07}$ of the young-star candidates belongs to the cluster component, which is detected with a likelihood-ratio statistic of 91 for one parameter, about 9.5 standard deviations (Table~\ref{tab:bulk}). With a free mean, the component is offset by $(-0.03,-0.12)$\,\masyr\ from the Gaia DR4 cluster, with statistical uncertainties of 0.11 and 0.09\,\masyr, and the 72 young-star candidates undetected by Gaia lead to the same result with a fraction of 0.52 (Fig.~\ref{fig:vpd}b).

The faint stars undetected by Gaia, most of which are not in the published list of young-star candidates, provide a second test. Among the 4314 such stars in the red-band sample with colors and a good fit (the faint sample), we fitted a co-moving component with a free mean, an isotropic intrinsic dispersion and a free fraction against the fixed field model. The photometry enters through a ratio $R$, the density of the published young-star candidates divided by that of the other stars \citep{Crompvoets2024} at the position of the star in F200W against F090W$-$F200W, or against F200W$-$F444W when F090W is missing, estimated with Gaussian kernels of 0.30\,mag in color and 0.65\,mag in magnitude and without the star itself. Because $R$ multiplies the cluster term of the likelihood of each star, the mixture is fitted to motions and color-magnitude positions together, with the color-magnitude densities of the two populations taken from the published classification. The faint co-moving component has about 42 stars, 1\% of the faint sample, and its mean is offset by $(-0.14,-0.21)$\,\masyr\ from the Gaia cluster (Table~\ref{tab:bulk}), with statistical uncertainties of 0.30 and 0.28\,\masyr\ from 400 simulations of the fitted model. Its intrinsic dispersion is unresolved, with a 95\% upper limit of 0.49\,\masyr\ (5.6\,\kms). In 1000 simulations from the field model alone, a likelihood-ratio statistic as large as the observed 19.5 occurs in 0.5\% of cases. The size of the component depends on the field model more than its mean does: the three alternative field models give 43 to 79 stars and statistics of 19 to 42, with means within 0.2\,\masyr\ of the adopted one, and scaling the uncertainties by 0.8 or by 1.35, a range wider than the checks of Sect.~\ref{sec:errors} allow, shifts the mean by up to 0.22\,\masyr\ (Table~\ref{tab:bulk}). These shifts are as large as the offset of the component from the cluster, so the faint co-moving stars move with the optically visible cluster within the uncertainty of about 0.3\,\masyr\ (3.5\,\kms).

The motion relative to the cluster bears on how these stars formed. The Cosmic Cliffs lie 2\farcm2--6\farcm0 (1.5--4.2\,pc) west of the center of NGC 3324, at a mean position angle of 274\arcdeg, so a motion away from the cluster appears almost entirely in $\pmra$. Projected on this direction, with the statistical, local and tie uncertainties combined, the co-moving component of the published candidates moves outward at $0.2\pm2.0$\,\kms\ relative to the cluster (95\% interval $-3.6$ to 4.1\,\kms), and the faint co-moving component at $1.4\pm3.7$\,\kms\ (Fig.~\ref{fig:hero}c); perpendicular to this direction both move by less than their uncertainties. How these values compare with the expansion of the H\,{\sc ii} region depends on the positions of the stars along the line of sight. The H\,{\sc i} shell around Gum 31 expands at 11\,\kms\ and has a radius of about 8\,pc at 2.43\,kpc \citep{Cappa2008}, and the young stellar objects on the rim of Gum 31 have been proposed to form by the collect-and-collapse process \citep{Ohlendorf2013}. Stars moving outward at 11\,\kms\ in the plane of the sky would be offset by 0.95\,\masyr\ from the cluster motion, 5.5 standard deviations from the mean of the published candidates and 2.6 from that of the faint component, and a fit that adds such an outward-moving young component limits it to 6\% of the published candidates at 95\% confidence. If instead these stars sat on the 8\,pc shell and appeared at 1.6--2.9\,pc from the cluster only in projection, most of the expansion would be along the line of sight, and the outward motion in the plane of the sky would average 2.9\,\kms, 1.4 standard deviations from the measurement.

\subsection{Published young-star candidates with discrepant motions}\label{sec:rejected}

\begin{deluxetable}{lrrrl}
\tablecaption{Published young-star candidates with motions inconsistent with NGC 3324.\label{tab:rejected}}
\tabletypesize{\footnotesize}
\tablehead{\colhead{Name} & \colhead{F200W} & \colhead{$\pmra$} & \colhead{$\pmde$} & \colhead{Reason} \\ \colhead{} & \colhead{[mag]} & \colhead{[\masyr]} & \colhead{[\masyr]} & \colhead{}}
\startdata
J103659.66$-$583646.2 & 20.20 & $-$0.27 $\pm$ 0.78 & $-$0.83 $\pm$ 0.73 & static \\
J103650.79$-$583524.9 & 19.62 & $-$1.22 $\pm$ 0.68 & +1.30 $\pm$ 0.59 & static \\
J103652.78$-$583638.8 & 19.42 & $-$2.72 $\pm$ 0.57 & +1.46 $\pm$ 0.54 & motion \\
J103649.85$-$583825.3 & 18.27 & $-$3.45 $\pm$ 0.58 & +1.55 $\pm$ 0.53 & motion \\
J103650.66$-$583713.6 & 20.50 & $-$3.87 $\pm$ 0.62 & +0.66 $\pm$ 0.54 & motion \\
J103649.89$-$583756.7 & 21.45 & $-$3.17 $\pm$ 0.70 & +1.59 $\pm$ 0.61 & motion \\
J103651.75$-$583811.4 & 20.76 & $-$4.24 $\pm$ 0.61 & +1.30 $\pm$ 0.56 & motion \\
J103703.78$-$583531.8 & 20.39 & $-$5.11 $\pm$ 0.60 & +0.59 $\pm$ 0.58 & motion \\
J103651.17$-$583758.1 & 20.68 & $-$4.21 $\pm$ 0.63 & +2.36 $\pm$ 0.59 & motion \\
J103650.16$-$583809.5 & 15.61 & $-$4.91 $\pm$ 0.60 & +1.09 $\pm$ 0.55 & motion \\
J103655.65$-$583531.8 & 20.69 & $-$4.46 $\pm$ 0.63 & +1.87 $\pm$ 0.61 & motion \\
J103653.84$-$583551.0 & 19.84 & $-$5.67 $\pm$ 0.62 & +0.63 $\pm$ 0.55 & motion \\
J103651.35$-$583817.9 & 19.81 & $-$6.62 $\pm$ 0.59 & +5.10 $\pm$ 0.57 & motion \\
J103641.06$-$583553.6 & 19.84 & $-$5.19 $\pm$ 0.56 & +1.70 $\pm$ 0.53 & motion \\
J103706.76$-$583723.8 & 21.49 & $-$4.85 $\pm$ 0.65 & +3.96 $\pm$ 0.60 & motion \\
J103649.75$-$583818.8 & 20.43 & $-$5.17 $\pm$ 0.60 & +1.42 $\pm$ 0.57 & motion \\
\enddata
\tablecomments{Young-star candidates of \citet{Crompvoets2024} whose motion differs from the Gaia DR4 cluster at a probability below 0.0027. Reason: motion, the motion is that of the field; static, the motion is also consistent with zero at this probability. Names give the JWST-epoch position in the International Celestial Reference System (ICRS).}
\end{deluxetable}

The mixture of Sect.~\ref{sec:embedded} assigns 40\% of the published young-star candidates to the field. Sixteen of the 84 differ from the motion of NGC 3324 by more than three standard deviations, taking into account the intrinsic dispersion of the cluster (Table~\ref{tab:rejected}). Fourteen have the motions of the stars behind the cloud, with $\pmra$ between $-6.6$ and $-2.7$\,\masyr, and two have motions also consistent with zero, as expected for galaxies or very distant stars. We regard most of the 16 as reddened background objects with the infrared colors of young stars. They set a lower limit of a fifth on the fraction of the published candidates with motions that do not belong to NGC 3324, for which the mixture gives 40\%.

\subsection{The bulk motion of the G286 hub}\label{sec:g286bulk}

The protocluster in G286 is too embedded for Gaia. Within 2--3\arcmin\ of the hub, the mixture of Sect.~\ref{sec:gaia} finds only three to five stars with a cluster probability above 0.9, and within 4\arcmin\ it finds only a broad component. The motions with HST positions, which are on the Gaia DR4 frame (Sect.~\ref{sec:errors}) and have uncertainties of about 0.3\,\masyr, measure the bulk motion of the hub without any kinematic or photometric selection; the two-epoch motions, which carry the common offset of Sect.~\ref{sec:errors}, do not enter this measurement. Within 45\arcsec\ of the hub center \citep{Dewangan2026}, 52 stars have such motions. A mixture of a hub component, with a free mean, intrinsic dispersion and fraction, and a field model fitted to the 882 stars with HST positions beyond 75\arcsec\ assigns about 32 of them to the hub, with a likelihood-ratio statistic of 87 for the four parameters of the hub component (about 8.5 standard deviations), and gives a mean motion of $(-6.75\pm0.08,+2.42\pm0.17)$\,\masyr, with the uncertainty of the tie to the Gaia frame included and an unresolved intrinsic dispersion. Within 60\arcsec\ the mean is $(-6.78,+2.44)$\,\masyr. For stars on circular Galactic orbits in this direction, with a flat rotation curve of 236\,\kms\ and the Galactocentric frame of Astropy, the expected proper motion changes by only 0.05\,\masyr\ per 100\,pc of distance, so the difference from NGC 3324 reflects the velocities of the two groups unless they are about 1\,kpc apart. At 2.43\,kpc, the hub moves at $5.6\pm1.5$\,\kms\ relative to NGC 3324, almost perpendicular to the 14.5\,pc that separate them in projection: across this line the relative motion is $5.3\pm1.2$\,\kms, and along it $-1.6\pm1.8$\,\kms, so the protocluster is not moving away from the cluster.

\section{The JWST and Roman view of the cluster population}\label{sec:members}

\subsection{Benchmarks}\label{sec:benchmarks}

\begin{figure*}
\centering
\includegraphics{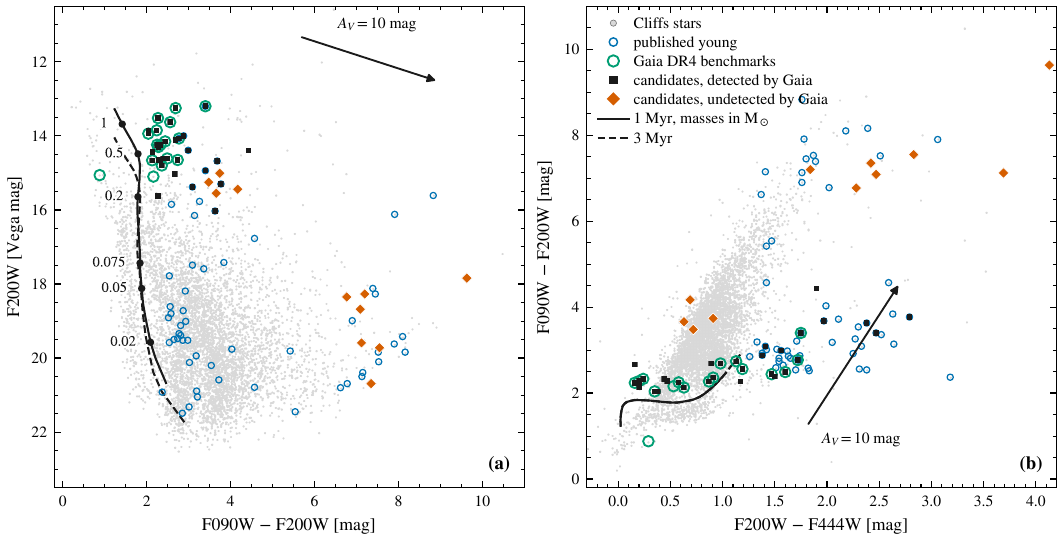}
\caption{(a) Color-magnitude and (b) color-color diagrams of the Cosmic Cliffs stars with good JWST and Roman fits, from the NIRCam photometry of \citet{Crompvoets2024}. Symbols as in Fig.~\ref{fig:vpd}; green rings mark the Gaia DR4 benchmarks. Black curves are the isochrones of \citet[BHAC15]{Baraffe2015} at 1\,Myr (solid, labeled in $M_\odot$) and 3\,Myr (dashed) for 2.43\,kpc and no extinction, with colors from the BT-Settl model atmospheres \citep{Allard2012}. Arrows show $A_V=10$\,mag for the extinction law of \citet{Gordon2023} with a ratio of total to selective extinction $R_V=3.1$.\label{fig:cmd}}
\end{figure*}

We use as benchmarks the 20 stars of the Cosmic Cliffs field that have JWST and Roman motions and a cluster probability above 0.9 in the Gaia DR4 mixture of Sect.~\ref{sec:gaia}, which we evaluated for every Gaia star of the region. They have $G=17.2$--19.8 and F200W $=13.2$--15.1\,mag. For the eight that are not reference stars, the JWST and Roman motions differ from the Gaia DR4 motions by a median of $+0.11$ and $-0.15$\,\masyr, with a scatter of 0.51 and 0.36\,\masyr, consistent with the uncertainties of Sect.~\ref{sec:errors}. In the color-magnitude diagram (Fig.~\ref{fig:cmd}a) the benchmarks form a pre-main sequence at F090W$-$F200W $=2.0$--3.4\,mag, to the red of the 1\,Myr isochrone, as expected for stars of about 0.5--1.5\,$M_\odot$ behind a few magnitudes of visual extinction. Only three of them are among the 450 published young-star candidates, which were selected by their infrared colors \citep{Crompvoets2024}, so that list misses most of the bright members of NGC 3324 that Gaia detects in this region, although many of them have a modest excess at 4.4\um\ (Sect.~\ref{sec:candidates}).

\subsection{Selection of candidate members}\label{sec:selection}

We assigned each star in the Cosmic Cliffs a membership probability in three steps. First, we computed the likelihoods $L_\mathrm{c}$ and $L_\mathrm{f}$ of its motion under the cluster and field models. The cluster model is the Gaia DR4 cluster, with its mean and intrinsic covariance in proper motion, and the field model is the one fitted to the stars classified as contaminants (Sect.~\ref{sec:embedded}); both are convolved with the uncertainties of the star. For stars with a Gaia DR4 solution that passes the selection of Sect.~\ref{sec:frame}, the two likelihoods come instead from the Gaia proper motion and parallax under the cluster and field models of Sect.~\ref{sec:gaia}, because these are typically ten times more precise than the JWST and Roman motions. Second, we took the photometric ratio $R$ of Sect.~\ref{sec:embedded} at the position of the star in the color-magnitude diagram. Third, we combined them as
\begin{equation}
\pmem=\frac{f\,L_\mathrm{c}\,R}{f\,L_\mathrm{c}\,R+(1-f)\,L_\mathrm{f}},
\label{eq:pmem}
\end{equation}
where $f$, the cluster fraction fitted to the red-band sample, is 0.017. With $R=1$, Eq.~(\ref{eq:pmem}) gives the kinematic probability $\ppm$, which for Gaia stars includes the parallax. These are model probabilities: they follow from the adopted cluster, field and photometric models and are not calibrated against stars of known membership, so we use them to rank candidates. With JWST and Roman motions for all stars, instead of Gaia astrometry where available, the selection keeps 26 candidates instead of 48, including the same 17 undetected by Gaia. Because the field model was fitted to stars classified as contaminants, it contains some cluster members: a fit as in Sect.~\ref{sec:embedded} assigns 3.1\% of the 5322 such stars with motions, about 170, to the cluster, probably members without an infrared excess. The field likelihood near the cluster motion is therefore slightly too high, and $\pmem$ slightly too low.

We defined three nested tiers. Tier C requires $\pmem\geq0.5$, a good fit and NIRCam colors. Tier B, a subset of tier C, also requires $\pmem\geq0.8$, $\ppm\geq0.3$, and $\pmem\geq0.5$ when the cluster fraction is halved or when the field model is replaced by the Gaia DR4 field. Tier A, a subset of tier B, requires in addition $\pmem\geq0.95$, a minimum of 0.8 under the same alternatives, and a motion either from Gaia DR4 or from images that pass the precision checks (Appendix~\ref{app:astrometry}). Table~\ref{tab:cuts} lists the number of stars after each step. Fifteen of the 20 benchmarks are selected: five reach tier A, eight more tier B and two more only tier C. The other five lack photometry or a good fit, or have colors unlike those of the young-star sequence.

\begin{deluxetable}{llrr}
\tablecaption{Selection of candidate members in the Cosmic Cliffs.\label{tab:cuts}}
\tablehead{\colhead{Sample} & \colhead{Step} & \colhead{$N$} & \colhead{Undetected by Gaia}}
\startdata
red bands & Cosmic Cliffs motions & 5{,}686 & 5{,}161 \\
 & good fit & 5{,}591 & 5{,}075 \\
 & color available & 4{,}770 & 4{,}314 \\
 & $p_\mathrm{mem}\geq0.5$ (tier C or better) & 39 & 13 \\
 & tier B or better & 14 & 0 \\
 & tier A & 5 & 0 \\
blue bands & Cosmic Cliffs motions & 1{,}128 & 959 \\
 & good fit & 1{,}116 & 947 \\
 & color available & 990 & 834 \\
 & $p_\mathrm{mem}\geq0.5$ (tier C or better) & 9 & 4 \\
 & tier B or better & 1 & 0 \\
 & tier A & 0 & 0 \\
\enddata
\tablecomments{Number of stars after each step and, in the last column, how many of them are undetected by Gaia DR4 within 0\farcs2.}
\end{deluxetable}

\subsection{Candidate members in the Cosmic Cliffs}\label{sec:candidates}

\setlength{\tabcolsep}{3pt}
\begin{deluxetable*}{rlrrrrrcrrcccl}
\tablecaption{Candidate members of NGC 3324 in the Cosmic Cliffs.\label{tab:candidates}}
\tabletypesize{\scriptsize}
\tablehead{\colhead{\#} & \colhead{Name} & \colhead{F090W} & \colhead{F200W} & \colhead{$\pmra$} & \colhead{$\pmde$} & \colhead{$\epsilon_\mu$} & \colhead{$\varpi_\mathrm{DR4}$} & \colhead{$\ppm$} & \colhead{$\pmem$} & \colhead{Tier} & \colhead{$A_V$} & \colhead{$M_\mathrm{1\,Myr}$} & \colhead{Notes} \\
\colhead{} & \colhead{} & \colhead{[mag]} & \colhead{[mag]} & \colhead{[\masyr]} & \colhead{[\masyr]} & \colhead{[\masyr]} & \colhead{[mas]} & \colhead{} & \colhead{} & \colhead{} & \colhead{[mag]} & \colhead{[$M_\odot$]} & \colhead{}}
\startdata
1 & J103659.70$-$583515.6 & 15.94 & 13.25 & $-$7.37 & +3.09 & 1.02 & 0.47(7) & 0.80 & 0.99 & A & 0--10 & 0.71--2.0 & Ga,E \\
2 & J103700.08$-$583528.3 & 16.60 & 13.20 & $-$6.83 & +2.46 & 0.98 & 0.39(9) & 0.78 & 0.97 & A & 1--13 & 0.54--4.7 & Ga,Y,SP,E \\
3 & J103653.17$-$583645.7 & \nodata & 20.04 & $-$7.88 & +1.93 & 0.57 & \nodata & 0.11 & 0.97 & C & 35--59 & 0.07--1.4 & Y,E \\
4 & J103659.09$-$583524.6 & 16.84 & 14.07 & $-$7.37 & +2.50 & 1.21 & 0.37(10) & 0.64 & 0.96 & A & 0--6 & 0.20--1.0 & Ga,Y,SP,E \\
5 & J103703.64$-$583554.9 & 16.59 & 14.15 & $-$7.09 & +2.90 & 0.82 & 0.39(10) & 0.80 & 0.95 & A & 0--6 & 0.35--0.96 & Ga,E \\
6 & J103702.71$-$583643.8 & 16.19 & 13.63 & $-$6.76 & +2.76 & 0.80 & 0.49(8) & 0.64 & 0.95 & A & 0--10 & 0.60--1.6 & Ga,E \\
7 & J103701.07$-$583806.2 & 15.79 & 13.52 & $-$7.34 & +1.83 & 0.97 & 0.42(5) & 0.80 & 0.95 & B & 1--8 & 0.95--1.8 & Ga,E \\
8 & J103656.91$-$583524.5 & 27.47 & 17.84 & $-$7.69 & +2.10 & 0.55 & \nodata & 0.16 & 0.94 & C & 25--48 & 0.10--2.3 & Y,E \\
9 & J103710.17$-$583434.5 & 16.09 & 13.85 & $-$6.72 & +2.68 & 0.22 & 0.45(8) & 0.83 & 0.94 & B & 1--4 & 0.75--0.98 & Ga \\
10 & J103700.59$-$583806.8 & 17.38 & 14.39 & $-$7.65 & +3.61 & 0.85 & 0.40(21) & 0.48 & 0.93 & B & 0--6 & 0.33--0.99 & Ga,Y,E \\
11 & J103651.50$-$583833.8 & 17.39 & 14.65 & $-$7.59 & +2.93 & 0.71 & 0.77(23) & 0.56 & 0.91 & B & 0--4 & 0.22--0.50 & Ga,E \\
12 & J103658.44$-$583500.2 & 18.47 & 15.38 & $-$7.32 & +2.99 & 0.56 & 1.10(51) & 0.53 & 0.91 & B & 4--8 & 0.28--0.51 & Ga,Y,bb,E \\
13 & J103658.92$-$583533.3 & 16.58 & 14.30 & $-$6.69 & +2.55 & 1.00 & 0.39(10) & 0.80 & 0.90 & B & 0--3 & 0.55--0.70 & Ga \\
14 & J103656.27$-$583625.8 & 16.57 & 14.24 & $-$7.27 & +3.16 & 0.83 & 0.51(11) & 0.73 & 0.89 & B & 1--4 & 0.54--0.71 & Ga \\
15 & J103701.77$-$583731.4 & 17.10 & 14.61 & $-$7.44 & +3.39 & 0.46 & 0.35(11) & 0.69 & 0.89 & B & 0--5 & 0.29--0.70 & Ga,E \\
16 & J103659.09$-$583526.9 & 16.49 & 14.24 & $-$7.72 & +2.87 & 1.26 & 0.50(9) & 0.77 & 0.88 & B & 0--3 & 0.44--0.67 & Ga,E \\
17 & J103658.87$-$583449.5 & \nodata & 20.68 & $-$7.09 & +2.34 & 0.75 & \nodata & 0.10 & 0.86 & C & 48--61 & 0.16--0.88 & Y \\
18 & J103652.50$-$583725.2 & 16.88 & 14.00 & $-$7.29 & +1.94 & 0.73 & 0.36(14) & 0.27 & 0.85 & C & 0--6 & 0.38--1.2 & Ga,Y,SP,E \\
19 & J103700.58$-$583752.2 & 15.98 & 13.94 & $-$7.03 & +2.38 & 0.41 & 0.36(6) & 0.84 & 0.84 & B & 1--4 & 0.79--0.99 & Ga \\
20 & J103657.33$-$583514.0 & 27.27 & 19.72 & $-$8.13 & +2.63 & 0.65 & \nodata & 0.13 & 0.84 & C & 34--43 & 0.12--0.35 &  \\
21 & J103656.64$-$583659.1 & 18.36 & 14.68 & $-$6.71 & +2.26 & 0.59 & 1.24(46) & 0.24 & 0.83 & C & 1--7 & 0.20--0.81 & Ga,Y,SP,E \\
22 & J103649.70$-$583709.8 & 18.73 & 15.25 & $-$7.21 & +2.87 & 0.55 & \nodata & 0.20 & 0.81 & C & 4--7 & 0.37--0.50 & bb \\
23 & J103652.81$-$583653.3 & \nodata & 21.02 & $-$6.21 & +2.67 & 0.90 & \nodata & 0.02 & 0.81 & C & 49--63 & 0.14--0.76 & Y \\
24 & J103659.10$-$583514.6 & 18.34 & 14.94 & $-$8.16 & +2.66 & 1.52 & 1.32(57) & 0.19 & 0.80 & C & 3--9 & 0.13--0.61 & Ga,Y,E \\
25 & J103653.54$-$583621.0 & 18.75 & 15.01 & $-$7.31 & +3.14 & 0.60 & \nodata & 0.17 & 0.78 & C & 5--9 & 0.49--0.76 & bb \\
26 & J103657.65$-$583556.9 & 16.80 & 14.11 & $-$7.10 & +2.99 & 1.01 & 0.43(12) & 0.23 & 0.78 & C & 1--7 & 0.43--1.0 & Ga,E \\
27 & J103703.29$-$583428.2 & 19.66 & 16.03 & $-$7.59 & +3.09 & 0.59 & 1.43(70) & 0.42 & 0.78 & C & 1--6 & 0.07--0.28 & Ga,Y,bb,E \\
28 & J103650.49$-$583840.8 & 17.16 & 14.80 & $-$7.23 & +3.08 & 0.70 & 0.51(15) & 0.69 & 0.78 & C & 0--3 & 0.32--0.49 & Ga,E \\
29 & J103651.68$-$583809.2 & \nodata & 18.95 & $-$6.91 & +2.20 & 0.54 & \nodata & 0.11 & 0.73 & C & 25--32 & 0.12--0.28 &  \\
30 & J103652.38$-$583527.9 & 25.47 & 18.27 & $-$7.21 & +3.50 & 0.55 & \nodata & 0.07 & 0.72 & C & 16--18 & 0.10--0.16 &  \\
31 & J103659.02$-$583451.1 & 26.71 & 19.59 & $-$6.86 & +3.05 & 0.62 & \nodata & 0.09 & 0.69 & C & 40--51 & 0.19--0.78 &  \\
32 & J103649.80$-$583817.5 & \nodata & 20.09 & $-$8.00 & +3.29 & 0.57 & \nodata & 0.08 & 0.68 & C & 26--34 & 0.07--0.14 &  \\
33 & J103658.42$-$583619.2 & 19.07 & 15.30 & $-$6.64 & +2.89 & 0.53 & det. & 0.13 & 0.67 & C & 1--7 & 0.12--0.55 & Y,SP,bb,E \\
34 & J103700.13$-$583556.5 & 16.93 & 14.65 & $-$6.75 & +2.25 & 0.91 & 0.32(20) & 0.56 & 0.63 & C & 0--4 & 0.36--0.58 & Ga,E \\
35 & J103655.27$-$583538.1 & 28.04 & 20.69 & $-$6.63 & +2.53 & 0.74 & \nodata & 0.05 & 0.62 & C & 24--34 & 0.04--0.09 &  \\
36 & J103658.30$-$583449.1 & \nodata & 20.32 & $-$6.56 & +3.01 & 0.92 & \nodata & 0.06 & 0.61 & C & 24--32 & 0.05--0.11 & Y \\
37 & J103638.27$-$583610.8 & 19.21 & 15.55 & $-$7.90 & +3.38 & 0.58 & \nodata & 0.11 & 0.59 & C & 5--7 & 0.29--0.40 & bb \\
38 & J103653.06$-$583653.2 & 25.12 & 18.35 & $-$7.21 & +2.52 & 0.55 & \nodata & 0.17 & 0.57 & C & 15--19 & 0.09--0.15 &  \\
39 & J103706.42$-$583553.4 & 17.00 & 14.61 & $-$8.31 & +2.11 & 0.82 & 0.22(15) & 0.36 & 0.57 & C & 0--5 & 0.25--0.66 & Ga,E \\
40 & J103702.04$-$583616.9 & 16.79 & 14.66 & $-$5.66 & +3.49 & 0.84 & 0.46(15) & 0.69 & 0.57 & C & 0--3 & 0.37--0.50 & Ga,E \\
41 & J103652.49$-$583636.6 & 17.70 & 15.03 & $-$6.33 & +2.84 & 0.79 & 0.27(28) & 0.23 & 0.57 & C & 2--3 & 0.32--0.39 & Ga \\
42 & J103701.09$-$583527.4 & 17.89 & 15.62 & $-$6.88 & +2.52 & 0.56 & 0.68(40) & 0.66 & 0.55 & C & 0--2 & 0.16--0.27 & Ga,bb,E \\
43 & J103647.69$-$583555.7 & 18.83 & 14.40 & $-$6.92 & +2.71 & 0.57 & det. & 0.17 & 0.54 & C & 5--14 & 0.49--1.6 & bb,E \\
44 & J103701.38$-$583447.8 & 16.98 & 14.65 & $-$7.36 & +4.01 & 0.99 & 0.61(17) & 0.41 & 0.54 & C & 1--4 & 0.42--0.57 & Ga \\
45 & J103653.47$-$583626.2 & 25.77 & 18.68 & $-$9.01 & +2.05 & 0.71 & \nodata & 0.06 & 0.54 & C & 14--18 & 0.08--0.13 & E \\
46 & J103700.42$-$583829.0 & 15.91 & 13.87 & $-$9.09 & +1.80 & 1.05 & 0.27(9) & 0.52 & 0.53 & C & 1--4 & 1.0--1.4 & Ga \\
47 & J103641.06$-$583520.3 & 19.61 & 15.44 & $-$7.69 & +3.23 & 0.56 & \nodata & 0.14 & 0.51 & C & 6--9 & 0.36--0.54 & bb \\
48 & J103654.49$-$583642.3 & 16.58 & 14.44 & $-$7.81 & +3.29 & 0.80 & 0.30(9) & 0.53 & 0.50 & C & 0--2 & 0.49--0.57 & Ga \\
\enddata
\tablecomments{Ordered by $\pmem$. Names give the JWST-epoch position (ICRS). Magnitudes: NIRCam Vega magnitudes of \citet{Crompvoets2024}. $\pmra$, $\pmde$: JWST and Roman (and HST, where used) proper motion; $\epsilon_\mu$: geometric mean of its two uncertainties. $\varpi_\mathrm{DR4}$: Gaia DR4 parallax after the bias correction, with its uncertainty in units of the last digit in parentheses (cluster: 0.411\,mas); det.: detected by Gaia, with astrometry outside the reference selection. $\ppm$: kinematic probability. For the candidates marked Ga, the motion listed agrees with the Gaia DR4 proper motion within the 95\% interval of their combined uncertainties. $A_V$, $M_\mathrm{1\,Myr}$: ranges of visual extinction and of mass at 1\,Myr from the photometric fits of Sect.~\ref{sec:candidates}, for a member at 2.43\,kpc. Notes: Ga, membership probability from the Gaia DR4 proper motion and parallax; Y, published young-star candidate; SP, SPICY source; bb, blue-band addition; E, brighter at 4.4\um\ than the reddened photosphere under both extinction laws.}
\end{deluxetable*}
\setlength{\tabcolsep}{6pt}

There are 48 candidate members (Table~\ref{tab:candidates}), 39 from the red-band sample and nine from the blue-band additions. Five of them reach tier A, ten more reach tier B, and 33 meet only the criteria of tier C. The membership probabilities imply that about 11 of the 48 are non-members. Thirty-one candidates are detected by Gaia; they have $G=17.7$--21.0 and F200W $=13.2$--16.0\,mag, and for the 29 with a full DR4 solution the probability rests on the Gaia proper motion and parallax. All their parallaxes agree with that of the cluster within twice their uncertainties, and their weighted mean, 0.418\,mas, matches the cluster value. They occupy the same region of the color-magnitude diagram as the benchmarks, and 15 of them are benchmarks; the other 16 add young stars of the dusty rim to the members of NGC 3324 known from Gaia.

Most of the Gaia-detected candidates show signs of youth that are independent of the selection. In Gaia DR4, 27 of the 31 are flagged as photometrically variable and 18 are classified as young stellar objects by the DR4 classification of variable sources \citep{Gavras2026,Chornay2026}; among Gaia sources in the same field with the same distribution of $G$ magnitudes, 8.1 and 1.8 would be expected. In addition, 23 of them are brighter at 4.4\um\ than their reddened photospheres under both extinction laws considered below, and 15 show emission beyond 5.5\um\ in the Spitzer or MIRI images.

\begin{figure*}
\centering
\includegraphics{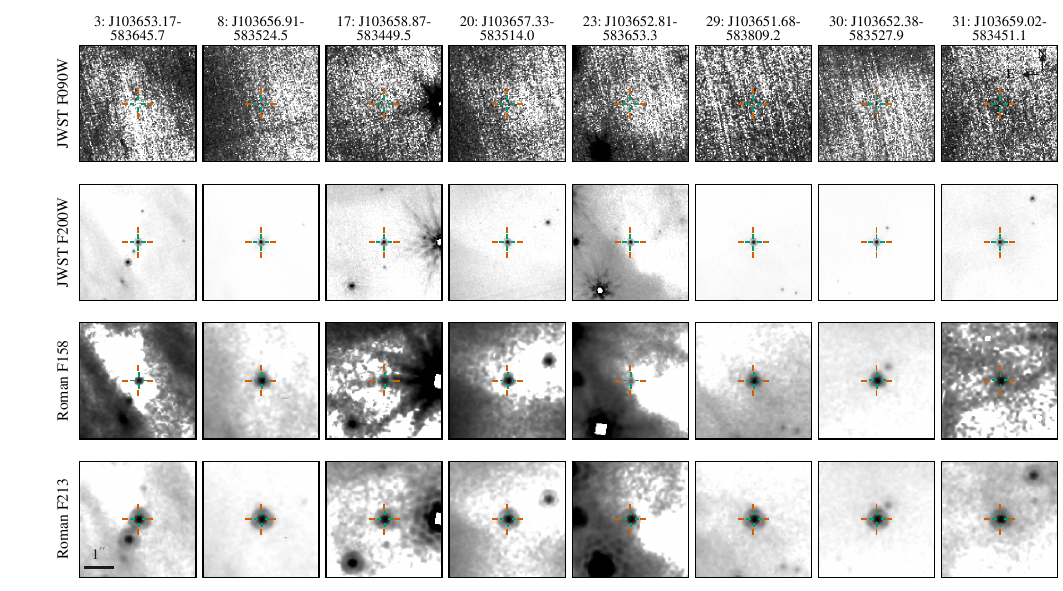}
\caption{The eight candidates with the highest membership probability among those undetected by Gaia in the red-band sample (Table~\ref{tab:candidates}). Rows: NIRCam F090W and F200W (2022 June 3) and Roman F158 and F213 (2026 October 23). Each stamp is the median of up to three calibrated exposures resampled onto the same north-up grid of 0\farcs03 pixels, 4\farcs2 on a side, with east to the left. Crosshairs with a central gap mark the catalog position at the JWST epoch (red, at the center of each stamp) and the position measured at the epoch of the row (green); the two coincide within 0\farcs05.\label{fig:stamps}}
\end{figure*}

The 17 candidates undetected by Gaia have motions measured here for the first time. They have F200W $=15.0$--21.0\,mag and very red colors, with F090W$-$F200W up to 9.6\,mag, and six are undetected in F090W. Five of them are published young-star candidates, and eight are fainter than F200W $=19$\,mag. All 17 are in tier C: their motions alone give $\ppm=0.024$--0.20, so that the motion favors the cluster over the field by factors of only 1.4--14, and their colors carry the rest of $\pmem$, through photometric ratios $R$ of 6--270. Because $R$ treats every published young-star candidate as young, while the mixture assigns 40\% of those with motions to the field (Sect.~\ref{sec:rejected}), these probabilities are optimistic: they imply about five non-members among the 17, and about six if only 60\% of the published candidates are young. For the four with $\ppm<0.06$, candidates 23, 35, 36 and 45, the motion is only consistent with membership. Figure~\ref{fig:stamps} shows the eight with the highest $\pmem$ among the 13 from the red-band sample. Each is a single point source in F200W and F213, and all except candidate 23 also in F158. Four are undetected in F090W and the other four have F090W $=25.5$--27.5\,mag. Candidate 3 has two neighbors, 0\farcs4 and 0\farcs8 to the south-southeast, that are partly blended with it in the Roman images.

To estimate what the candidates would be if they belong to NGC 3324, we fitted their 0.9--2.2\um\ fluxes, from the NIRCam photometry of \citet{Crompvoets2024} and from point-spread-function photometry in the Roman images, with single photospheres at 2.43\,kpc behind a free visual extinction $A_V$. The photospheres follow the 1 and 3\,Myr isochrones of \citet{Baraffe2015} below 1.4\,$M_\odot$ and those of the Padova and Trieste Stellar Evolution Code \citep[PARSEC;][]{Bressan2012} above, with colors from the BT-Settl model atmospheres \citep{Allard2012} and the extinction laws of \citet{Gordon2023} and \citet{WangChen2019}; where the 4.4\um\ flux exceeds the reddened photosphere we added a 1400\,K blackbody for hot dust near the inner edge of a disk. Table~\ref{tab:candidates} lists the ranges of $A_V$ and of theoretical mass at 1\,Myr over these fits; the masses at 3\,Myr are about twice as large.

The Gaia-detected candidates have $A_V=0$--14\,mag and masses of 0.07--4.7\,$M_\odot$ at 1\,Myr, with a median of 0.6\,$M_\odot$; the lowest mass, that of candidate 27, applies only when hot dust supplies much of its 2\um\ flux. The 17 candidates undetected by Gaia have $A_V=4$--63\,mag, and if they are members most are K- and M-type stars of 0.04--2\,$M_\odot$ at 1\,Myr. Only three of them are brighter at 4.4\um\ than their photospheres under both laws, so for most the photometry alone does not separate a young star in the cloud from a reddened star behind it. The mass ranges of four of them, candidates 3, 32, 35 and 36, extend below 0.075\,$M_\odot$ behind $A_V=24$--59\,mag, and also above it, because their colors allow a cooler object behind less extinction or a warmer one behind more. At 2.43\,kpc and 1\,Myr, an object at the hydrogen-burning limit has F200W $=17.4$\,mag without extinction, so at that age such objects would be brighter than the faint end of the catalog, near F200W $=22$, behind up to $A_V\approx38$\,mag.

\subsection{Targets in the hub of G286}\label{sec:g286}

\begin{figure*}
\centering
\includegraphics{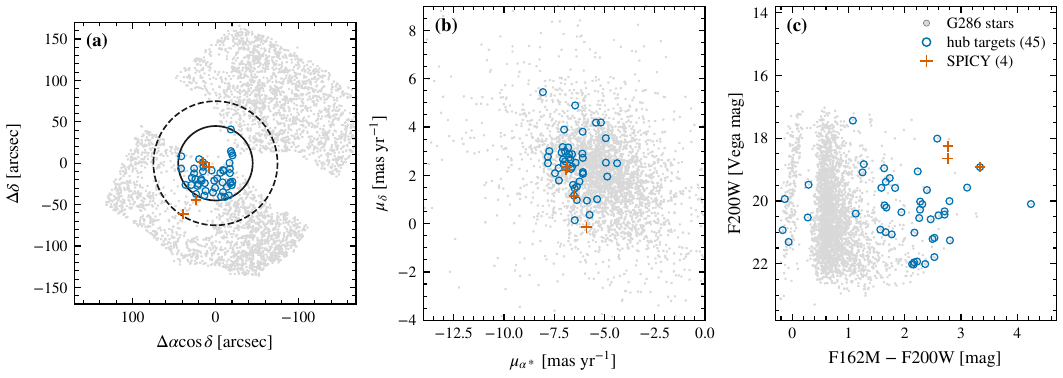}
\caption{The G286 field. (a) Offsets of the stars with motions from the center of the hub-filament system \citep{Dewangan2026}, with the 45\arcsec\ and 75\arcsec\ radii that delimit the central and outer samples; (b) proper motions; (c) F200W against F162M$-$F200W from the point-spread-function fluxes, with F200W on the Vega scale of Fig.~\ref{fig:precision}b and the color on the Vega scale of the NIRCam zero points of the SVO Filter Profile Service. Blue rings: the 45 hub targets; red crosses: SPICY young-star candidates \citep{Kuhn2021}.\label{fig:g286}}
\end{figure*}

To select individual targets for spectroscopy, we compared the stars within 45\arcsec\ of the hub center with those beyond 75\arcsec, in proper motion and in the F162M$-$F200W against F200W diagram (Fig.~\ref{fig:g286}), using all motions, with and without HST positions. This ranking model is separate from the bulk-motion fit of Sect.~\ref{sec:g286bulk}. The outer stars define the field, through a Gaussian mixture fitted to their motions and a density estimate of their colors and magnitudes shifted by a free differential extinction. The hub population has a Gaussian distribution in color and magnitude, an intrinsic dispersion of 0.2\,\masyr\ and the mean motion of the four SPICY sources with motions, $(-6.80\pm0.25,+2.12\pm0.31)$\,\masyr, which is dominated by the one with HST positions and agrees with the bulk motion of Sect.~\ref{sec:g286bulk}. In fivefold cross-validation, the two-population model predicts the held-out stars within 45\arcsec\ better than the field model alone, by 119 in log-likelihood for 103 stars, or 1.2 per star.

We selected as targets the 45 stars with a hub probability $p_\mathrm{hub}\geq0.8$ that keep $p_\mathrm{hub}\geq0.5$ with an inner radius of 60\arcsec\ and with the prior fixed at 20\%. They have F200W $=17.4$--22.0\,mag, and their median F162M$-$F200W color is 1.5\,mag redder than that of the outer stars. One of them is a SPICY source and three are detected in archival Chandra X-ray images. Because the model has no foreground population, a star in front of the cloud whose motion resembles that of the hub can also reach a high probability: targets 25, 31 and 38 are bluer than the field sequence and consistent with no extinction, and we flag them as probable foreground stars. The values of $p_\mathrm{hub}$ therefore rank the targets within this model and are not calibrated membership probabilities. The selection also depends on the offset of the two-epoch motions. When we subtract the offset measured with the 41 withheld stars, $(+0.69\pm0.26,+0.71\pm0.27)$\,\masyr, and repeat the selection, 40 of the 45 targets remain; the five that drop out all have HST positions and rank between 31 and 40, and seven stars with two-epoch motions enter. The twelve targets with HST positions have a mean motion of $(-6.82\pm0.09,+2.39\pm0.11)$\,\masyr, within 0.08\,\masyr\ of the bulk motion of the hub. The 45 targets are listed in Table~\ref{tab:g286} (Appendix~\ref{app:g286}), with the foreground and offset flags, and are flagged in the catalog.

\section{Discussion and final remarks}\label{sec:final}

We have combined the first public Roman images of the Carina complex with NIRCam images taken 2.5 and 4.4 years earlier and with archival HST images, and tied them to Gaia DR4. The resulting catalog of 10,459 proper motions extends about 4\,mag fainter in F200W than the faintest stars with Gaia astrometry in the same field, with uncertainties of 0.56\,\masyr\ (6.5\,\kms) over most of that range in the Cosmic Cliffs. From the withheld Gaia DR4 stars and the comparison of independent Roman bands, we find these uncertainties right for faint stars and about a third too large for bright ones. In G286, where no NIRCam exposure could be tied directly to unsaturated Gaia stars, the two-epoch motions have a common offset of 0.7\,\masyr\ in each coordinate, which the HST baselines remove.

Gaia DR4 places NGC 3324 at 2.43\,kpc with a mean motion of $(-7.09,+2.76)$\,\masyr. The embedded young stars on the rim of its H\,{\sc ii} region move with it: the mean motion of the co-moving component of the published infrared-excess candidates is within 1.4\,\kms\ of that of the cluster, and that of the faint stars undetected by Gaia within 2.9\,\kms, and the published candidates move away from the cluster at $0.2\pm2.0$\,\kms\ in the plane of the sky. Our interpretation is that these stars formed in gas that was nearly at rest relative to NGC 3324, in the dense ridge that the ionization front is now eroding, and were not carried outward with the H\,{\sc i} shell. This interpretation assumes that the ridge, an ionization front seen nearly edge-on, lies close to the plane of the sky through the cluster. If the rim stars instead sat on the shell far in front of or behind the cluster, the expansion would appear mostly along the line of sight, and the outward motion of about 3\,\kms\ that would remain in the plane of the sky is within 1.4 standard deviations of the measurement. Radial velocities of the rim stars, compared with those of the molecular gas, would separate the two geometries, and spectroscopic ages, compared with the age of NGC 3324, would date the formation of the rim population. Between a fifth and two fifths of the published infrared-excess candidates with motions do not move with the cluster, which shows how much a proper motion adds to color selection in this region. The stars of the G286 hub, 14.5\,pc from NGC 3324 in projection, move at 5.6\,\kms\ relative to the cluster, almost perpendicular to the line that joins them, along which their relative motion is $-1.6\pm1.8$\,\kms.

These kinematic results describe a selected part of the young population. The motions cover 84 of the 450 published candidates, the brighter and less reddened ones, in the half of each NIRCam field that both epochs cover, so they describe the young stars of the rim that Roman detects and not those still deeply embedded. The faint co-moving component has a stable mean, but its size ranges from 42 to 79 stars with the field model, and under the adopted model its detection has a false-alarm probability of 0.5\%. Offsets shared by the stars of one region of the field, about 0.2\,\masyr\ in $\pmra$, set a floor of about 0.1\,\masyr\ (1.3\,\kms) on the uncertainty of the mean motions measured here, and of more for a group confined to one region.

Because the motions of field stars behind the cloud overlap that of the cluster within the uncertainty of a single motion, the motion of one faint star leaves its membership open, and we combined motions with colors to list 48 candidate members, 17 of them undetected by Gaia, and 45 targets in the hub of G286. Their membership probabilities are model dependent: the photometric ratio treats every published candidate as young, and a contamination that varies with color and magnitude would change them in a way that a global reduction of the young fraction does not reproduce. Spectra will test the youth, extinction and spectral type of each candidate, and so calibrate these probabilities; JWST/NIRSpec \citep{Jakobsen2022} can observe the faint ones, and near-infrared spectrographs on large ground-based telescopes the brightest.

A second Roman epoch would extend this work to the whole complex. Roman covers the complex in a few pointings, so a second epoch in the same filters would provide motions for every star in its mosaic, including clusters such as NGC 3293 outside the JWST fields, free of the differences in bandpass and point-spread function between JWST and Roman. Because a single Roman exposure already measures stars with signal-to-noise ratios of 30--100 to about 3\,mas, an interval of a few years would achieve the precision shown here over the whole mosaic, and several epochs over a decade would bring the uncertainties down to the 1--2\,\kms\ internal motions of young clusters \citep{Kuhn2019}, below the present upper limit of 5.6\,\kms\ on the internal dispersion of the faint co-moving stars. The stars measured here, with their Gaia DR4 counterparts, also provide a reference set for the astrometric calibration of Roman in a crowded and nebulous field. 

Regarding substellar objects formed in the Carina complex, this work demonstrates that Roman is capable of detecting them down to brown dwarf masses. A handful of candidates are identified that require spectroscopic follow-up for verification. Deeper Roman observations would be required to reach the planetary-mass domain in this region. 

\section*{Data availability}

The JWST, Roman and HST data are available from MAST, and the Gaia DR4 data from the Gaia archive. The proper-motion catalog, the candidate lists and the epoch positions with their covariances will be made available as machine-readable tables with the published article.

\begin{acknowledgments}
The authors are funded by the European Union (ERC Advanced Grant, Substellar 101331394). This work is based on observations made with the NASA/ESA/CSA James Webb Space Telescope, the Nancy Grace Roman Space Telescope and the NASA/ESA Hubble Space Telescope, obtained from the Mikulski Archive for Space Telescopes (MAST) at the Space Telescope Science Institute, which is operated by the Association of Universities for Research in Astronomy, Inc., under NASA contract NAS 5-03127 for JWST and NAS 5-26555 for HST. The JWST observations are associated with programs 2731 and 3768, the Roman observations with program 1059, and the HST observations with programs 9857, 10475, 11800, 13742, 14595 and 14680. This work has made use of data from the European Space Agency (ESA) mission Gaia (\url{https://www.cosmos.esa.int/gaia}), processed by the Gaia Data Processing and Analysis Consortium (DPAC, \url{https://www.cosmos.esa.int/web/gaia/dpac/consortium}). Funding for the DPAC has been provided by national institutions, in particular the institutions participating in the Gaia Multilateral Agreement. This work is based in part on observations made with the Spitzer Space Telescope, which was operated by the Jet Propulsion Laboratory, California Institute of Technology under a contract with NASA. This research has made use of NASA's Astrophysics Data System, of the VizieR catalog access tool and of the hips2fits service of the CDS, Strasbourg, France, of the SVO Filter Profile Service, and of the Digitized Sky Survey.
\end{acknowledgments}

\facilities{JWST (NIRCam, MIRI), Roman (WFI), HST (ACS, WFPC2, WFC3), Gaia, Spitzer (IRAC)}

\software{Astropy \citep{Astropy2013,Astropy2018,Astropy2022}, NumPy \citep{Harris2020}, SciPy \citep{Virtanen2020}, Matplotlib \citep{Hunter2007}, pandas \citep{McKinney2010}, scikit-learn \citep{Pedregosa2011}, JWST calibration pipeline \citep{Bushouse2022}, AI tools:  Claude Opus 5.5 (Anthropic, via Claude Code), GPT-6 Astra (OpenAI, via the Codex CLI) and Gemini 4 Neon (Google, via Antigravity), SubstellarLLM.}

\clearpage
\appendix

\section{Details of the astrometry}\label{app:astrometry}

The point-spread function of each detector exposure was built on a grid four times finer than the pixels and fitted together with a local background. Stars bright enough to saturate the cores of the short NIRCam exposures were fitted in the unsaturated wings, starting from the Gaia position and with two different masks over the saturated core; we kept a wing position when the two fits agreed within 0.25 pixel (8\,mas in the short-wavelength channel). The transformations used isolated sources with a signal-to-noise ratio of at least 10 and a good point-spread-function fit. The affine transformations were fitted with iterative clipping, and positions were used only inside the convex hull of the reference stars of the exposure. Exposures with at least 25 reference stars received a local correction, a Gaussian-weighted average of the residuals of the nearest reference stars with a scale of 55\arcsec.

In G286, 344 of the 352 NIRCam detector exposures that are not anchors were referred to the 32 F162M anchor exposures. In all, 43 NIRCam detector exposures, 35 of the Cosmic Cliffs and 8 of G286, share too few stars with the tied exposures and were not used. In all, 1210 exposures were used: 158 NIRCam, 112 Roman and 137 HST exposures tied directly to Gaia, and 803 tied through stars in common.

A band position combines the detections of a star in at least two exposures of that band and epoch, after rejecting matches that join two sources of the same exposure, and its transformation term is at least 1\,mas. Stars were matched between the JWST and Roman epochs by unique mutual association within 0\farcs25, and we excluded stars with a second source within 0\farcs18 at either epoch. With a parallax prior of $1\pm1$\,mas instead of $0.435\pm0.435$\,mas, the motions of stars without Gaia parallaxes change by a median of 0.21 and 0.03\,\masyr\ in $\pmra$ and $\pmde$ in the Cosmic Cliffs, and by 0.33 and 0.20\,\masyr\ in G286; for stars at the distance of the cluster the change is negligible. We adopted the solution with HST positions when its $p_\mathrm{fit}$ exceeds 0.01 and it reduces both uncertainties. The positions of a star in two bands of one epoch agree when they differ by less than 15\,mas or by less than their uncertainties allow at a probability of 0.001. A motion passes the precision checks of the catalog when at least ten test stars are within 2\arcmin\ of it and at least ten share its bin of Roman signal-to-noise ratio, and both sets have median residuals below 0.8\,\masyr\ and a scatter 0.5--2 times the expected value.

\section{The catalog}\label{app:catalog}

The catalog will be published as a machine-readable table with one row per star. Table~\ref{tab:columns} lists its contents. The epoch positions and their covariance matrices will be provided separately, so that every motion can be refitted.

\begin{deluxetable*}{llllll}[h!]
\tablecaption{Contents of the proper-motion catalog.\label{tab:columns}}
\tabletypesize{\scriptsize}
\tablehead{\colhead{Quantity} & \colhead{Unit} & \colhead{Description} & \colhead{Quantity} & \colhead{Unit} & \colhead{Description}}
\startdata
Identifier & \nodata & motion identifier; field and sample & $\Delta\pmra$, $\Delta\pmde$ & \masyr & change of motion for a prior of $1\pm1$\,mas \\
$\alpha$, $\delta$ & deg & position at the JWST epoch (ICRS) & $\chi^2$, dof, $p_\mathrm{fit}$ & \nodata & fit statistic and fit probability \\
$\pmra$, $\pmde$ & \masyr & proper motion & Good fit & flag & Sect.~\ref{sec:motions} and Appendix~\ref{app:astrometry} \\
$\epsilon_{\pmra}$, $\epsilon_{\pmde}$ & \masyr & uncertainties & Checks passed & flag & precision checks of Appendix~\ref{app:astrometry} \\
$\mathrm{cov}(\pmra,\pmde)$ & mas$^2$\,yr$^{-2}$ & covariance of the motion & Gaia DR4 & \nodata & source identifier, group and astrometry \\
Baseline & yr & time between first and last epoch & NIRCam photometry & mag & F090W, F200W, F444W and class \\
Solution & \nodata & JWST and Roman, or with HST & $\ppm$, $\pmem$ & \nodata & probabilities of Eq.~(\ref{eq:pmem}) and variants \\
Sample & \nodata & red-band sample or blue-band addition & Tier & \nodata & A, B, C or not selected \\
$\varpi$ prior & mas & parallax prior and its error & Hub & \nodata & G286 hub probabilities and target flag \\
\enddata
\tablecomments{Gaia DR4 group: reference, calibration or test star (Sect.~\ref{sec:frame}). NIRCam photometry and class from \citet{Crompvoets2024}, for the Cosmic Cliffs.}
\end{deluxetable*}

\section{Targets in the hub of G286}\label{app:g286}

Table~\ref{tab:g286} lists the 45 hub targets of Sect.~\ref{sec:g286}, ordered by $p_\mathrm{hub}$; its notes flag the probable foreground stars and the targets whose selection depends on the offset of the two-epoch motions (Sect.~\ref{sec:errors}).

\setlength{\tabcolsep}{4pt}
\begin{deluxetable*}{rlrrrrrrcl}[p]
\tablecaption{Targets in the hub of G286.\label{tab:g286}}
\tabletypesize{\scriptsize}
\tablehead{\colhead{\#} & \colhead{Name} & \colhead{F200W} & \colhead{F162M$-$F200W} & \colhead{$\pmra$} & \colhead{$\pmde$} & \colhead{$\epsilon_\mu$} & \colhead{$p_\mathrm{hub}$} & \colhead{$A_V$} & \colhead{Notes} \\
\colhead{} & \colhead{} & \colhead{[mag]} & \colhead{[mag]} & \colhead{[\masyr]} & \colhead{[\masyr]} & \colhead{[\masyr]} & \colhead{} & \colhead{[mag]} & \colhead{}}
\startdata
1 & J103834.24$-$581908.7 & 18.92 & 3.34 & $-$6.52 & +1.16 & 1.09 & 1.00 & 63--74 & SP \\
2 & J103834.95$-$581934.7 & 19.57 & 3.11 & $-$6.09 & +2.06 & 1.14 & 1.00 & 59--69 & X \\
3 & J103831.17$-$581918.1 & 19.65 & 2.39 & $-$7.27 & +1.79 & 1.11 & 1.00 & 38--56 &  \\
4 & J103837.60$-$581916.2 & 20.33 & 2.71 & $-$6.48 & +1.46 & 1.11 & 1.00 & 38--61 &  \\
5 & J103834.82$-$581904.9 & 20.46 & 2.60 & $-$6.48 & +0.14 & 1.13 & 1.00 & 51--61 &  \\
6 & J103835.39$-$581929.0 & 20.54 & 2.26 & $-$7.82 & +2.50 & 1.13 & 1.00 & 46--56 &  \\
7 & J103831.18$-$581944.7 & 19.39 & 1.66 & $-$7.29 & +2.30 & 0.36 & 1.00 & 36--40 & H \\
8 & J103831.05$-$581919.0 & 20.44 & 2.71 & $-$6.10 & +2.90 & 1.13 & 1.00 & 51--62 &  \\
9 & J103831.58$-$581921.4 & 20.14 & 1.64 & $-$7.46 & +2.09 & 0.48 & 1.00 & 33--37 & H \\
10 & J103834.53$-$581929.0 & 18.02 & 2.58 & $-$5.87 & +0.95 & 1.19 & 1.00 & 53--62 & X \\
11 & J103830.12$-$581916.7 & 19.06 & 2.23 & $-$6.24 & +1.74 & 1.11 & 1.00 & 47--55 &  \\
12 & J103835.95$-$581927.3 & 20.01 & 2.79 & $-$5.37 & +1.01 & 1.12 & 1.00 & 52--61 &  \\
13 & J103836.03$-$581936.1 & 20.10 & 4.24 & $-$4.93 & +2.52 & 1.18 & 1.00 & 76--92 & X \\
14 & J103833.96$-$581933.9 & 21.18 & 2.53 & $-$7.82 & +2.77 & 1.17 & 1.00 & 47--57 &  \\
15 & J103830.11$-$581921.7 & 20.02 & 2.27 & $-$6.08 & +2.72 & 1.12 & 0.99 & 43--52 &  \\
16 & J103832.06$-$581928.0 & 19.59 & 1.83 & $-$6.96 & +2.58 & 1.09 & 0.99 & 36--41 &  \\
17 & J103835.30$-$581947.0 & 20.36 & 1.94 & $-$6.81 & +3.15 & 1.13 & 0.99 & 39--47 &  \\
18 & J103830.03$-$581932.7 & 20.58 & 2.46 & $-$6.07 & +2.07 & 1.16 & 0.99 & 45--55 &  \\
19 & J103832.91$-$581918.5 & 21.26 & 2.80 & $-$6.61 & +2.87 & 1.21 & 0.99 & 57--68 &  \\
20 & J103835.60$-$581921.9 & 21.79 & 2.53 & $-$6.96 & +2.99 & 1.20 & 0.98 & 48--57 &  \\
21 & J103834.17$-$581914.0 & 18.96 & 1.63 & $-$6.76 & +2.88 & 0.32 & 0.98 & 37--41 & H \\
22 & J103834.25$-$581919.5 & 18.83 & 1.27 & $-$7.03 & +2.44 & 0.48 & 0.98 & 24--31 & H \\
23 & J103829.82$-$581857.5 & 20.10 & 2.31 & $-$4.86 & +1.95 & 1.18 & 0.98 & 45--55 &  \\
24 & J103829.83$-$581936.3 & 20.28 & 2.27 & $-$4.94 & +3.54 & 1.13 & 0.98 & 44--53 &  \\
25 & J103836.91$-$581936.0 & 19.94 & $-$0.13 & $-$7.07 & +2.66 & 0.31 & 0.98 & 0--1 & H,fg \\
26 & J103833.84$-$581943.2 & 19.48 & 0.29 & $-$6.66 & +2.27 & 0.30 & 0.98 & 6--9 & H \\
27 & J103835.07$-$581937.2 & 21.00 & 1.66 & $-$6.61 & +2.36 & 1.14 & 0.97 & 25--34 &  \\
28 & J103830.88$-$581950.6 & 21.07 & 1.77 & $-$7.08 & +3.17 & 1.16 & 0.97 & 33--39 &  \\
29 & J103830.27$-$581948.7 & 20.21 & 1.67 & $-$7.01 & +3.90 & 1.11 & 0.97 & 32--37 &  \\
30 & J103831.47$-$581950.0 & 21.01 & 2.17 & $-$6.46 & +4.89 & 1.17 & 0.97 & 41--50 &  \\
31 & J103830.17$-$581909.3 & 21.31 & $-$0.06 & $-$6.38 & +1.53 & 0.34 & 0.96 & 0--4 & H,fg,o \\
32 & J103834.47$-$581930.9 & 19.58 & 1.58 & $-$6.08 & +2.13 & 1.11 & 0.96 & 34--39 &  \\
33 & J103835.60$-$581916.1 & 20.91 & 1.57 & $-$6.57 & +1.61 & 1.11 & 0.96 & 32--37 &  \\
34 & J103829.71$-$581900.3 & 20.53 & 0.28 & $-$6.77 & +2.73 & 0.32 & 0.96 & 3--8 & H,o \\
35 & J103834.02$-$581948.9 & 19.09 & 1.25 & $-$6.44 & +2.52 & 0.32 & 0.96 & 25--29 & H,o \\
36 & J103830.58$-$581938.3 & 20.41 & 1.13 & $-$6.38 & +0.98 & 0.47 & 0.96 & 25--28 & H,o \\
37 & J103830.05$-$581933.9 & 19.27 & 1.73 & $-$7.14 & +2.95 & 1.12 & 0.95 & 37--40 &  \\
38 & J103832.71$-$581945.1 & 20.93 & $-$0.17 & $-$7.75 & +3.00 & 0.41 & 0.95 & 0--1 & H,fg \\
39 & J103829.73$-$581932.1 & 21.96 & 2.17 & $-$6.09 & +3.81 & 1.27 & 0.95 & 41--50 &  \\
40 & J103829.97$-$581829.0 & 17.44 & 1.08 & $-$6.69 & +2.66 & 0.29 & 0.94 & 21--24 & H,o \\
41 & J103829.96$-$581855.1 & 21.21 & 2.49 & $-$4.37 & +2.50 & 1.34 & 0.93 & 45--54 &  \\
42 & J103832.51$-$581930.8 & 22.03 & 2.16 & $-$5.43 & +4.18 & 1.91 & 0.93 & 39--49 &  \\
43 & J103837.57$-$581901.4 & 21.93 & 2.22 & $-$5.75 & +0.36 & 1.32 & 0.93 & 42--51 &  \\
44 & J103831.24$-$581932.9 & 22.01 & 2.13 & $-$8.06 & +5.45 & 1.44 & 0.92 & 42--50 &  \\
45 & J103832.38$-$581939.5 & 22.01 & 2.36 & $-$5.18 & +4.19 & 1.44 & 0.92 & 48--57 &  \\
\enddata
\tablecomments{Ordered by probability. Names give the JWST-epoch position (ICRS). F200W and F162M$-$F200W: Vega magnitudes from the 2024 NIRCam point-spread-function fluxes, on the scale of Fig.~\ref{fig:precision}b. $\pmra$, $\pmde$: proper motion; $\epsilon_\mu$: geometric mean of its two uncertainties; two-epoch motions carry the offset of Sect.~\ref{sec:errors}. $p_\mathrm{hub}$: probability of the hub population within 45\arcsec\ (Sect.~\ref{sec:g286}). $A_V$: range of visual extinction from photometric fits as in Sect.~\ref{sec:candidates}, for a member at 2.43\,kpc. Notes: H, motion with HST positions; SP, SPICY source; X, detected in archival Chandra images; fg, probable foreground star (bluer than the field sequence, $A_V$ consistent with zero); o, not selected when the offset of the two-epoch motions is subtracted (Sect.~\ref{sec:g286}).}
\end{deluxetable*}
\setlength{\tabcolsep}{6pt}

\clearpage
\clearpage
\bibliography{refs}{}

@ARTICLE{LadaLada2003,
       author = {{Lada}, Charles J. and {Lada}, Elizabeth A.},
        title = "{Embedded Clusters in Molecular Clouds}",
      journal = {\araa},
         year = 2003,
        month = jan,
       volume = {41},
        pages = {57-115},
          doi = {10.1146/annurev.astro.41.011802.094844},
archivePrefix = {arXiv},
       eprint = {astro-ph/0301540},
 primaryClass = {astro-ph},
       adsurl = {https://scixplorer.org/abs/2003ARA&A..41...57L}
}

@ARTICLE{Krumholz2019,
       author = {{Krumholz}, Mark R. and {McKee}, Christopher F. and {Bland-Hawthorn}, Joss},
        title = "{Star Clusters Across Cosmic Time}",
      journal = {\araa},
         year = 2019,
        month = aug,
       volume = {57},
        pages = {227-303},
          doi = {10.1146/annurev-astro-091918-104430},
archivePrefix = {arXiv},
       eprint = {1812.01615},
 primaryClass = {astro-ph.GA},
       adsurl = {https://scixplorer.org/abs/2019ARA&A..57..227K}
}

@ARTICLE{Wright2020,
       author = {{Wright}, Nicholas J.},
        title = "{OB Associations and their origins}",
      journal = {\nar},
         year = 2020,
        month = nov,
       volume = {90},
          eid = {101549},
        pages = {101549},
          doi = {10.1016/j.newar.2020.101549},
archivePrefix = {arXiv},
       eprint = {2011.09483},
 primaryClass = {astro-ph.SR},
       adsurl = {https://scixplorer.org/abs/2020NewAR..9001549W}
}

@ARTICLE{Gaia2016,
       author = {{Gaia Collaboration} and {Prusti}, T. and {de Bruijne}, J.~H.~J. and {Brown}, A.~G.~A. and {Vallenari}, A. and {Babusiaux}, C. and {Bailer-Jones}, C.~A.~L. and {Bastian}, U. and {Biermann}, M. and {Evans}, D.~W. and {Eyer}, L. and {Jansen}, F. and {Jordi}, C. and {Klioner}, S.~A. and {Lammers}, U. and {Lindegren}, L. and {Luri}, X. and {Mignard}, F. and {Milligan}, D.~J. and {Panem}, C. and {Poinsignon}, V. and {Pourbaix}, D. and {Randich}, S. and {Sarri}, G. and {Sartoretti}, P. and {Siddiqui}, H.~I. and {Soubiran}, C. and {Valette}, V. and {van Leeuwen}, F. and {Walton}, N.~A. and {Aerts}, C. and {Arenou}, F. and {Cropper}, M. and {Drimmel}, R. and {H{\o}g}, E. and {Katz}, D. and {Lattanzi}, M.~G. and {O'Mullane}, W. and {Grebel}, E.~K. and {Holland}, A.~D. and {Huc}, C. and {Passot}, X. and {Bramante}, L. and {Cacciari}, C. and {Casta{\~n}eda}, J. and {Chaoul}, L. and {Cheek}, N. and {De Angeli}, F. and {Fabricius}, C. and {Guerra}, R. and {Hern{\'a}ndez}, J. and {Jean-Antoine-Piccolo}, A. and {Masana}, E. and {Messineo}, R. and {Mowlavi}, N. and {Nienartowicz}, K. and {Ord{\'o}{\~n}ez-Blanco}, D. and {Panuzzo}, P. and {Portell}, J. and {Richards}, P.~J. and {Riello}, M. and {Seabroke}, G.~M. and {Tanga}, P. and {Th{\'e}venin}, F. and {Torra}, J. and {Els}, S.~G. and {Gracia-Abril}, G. and {Comoretto}, G. and {Garcia-Reinaldos}, M. and {Lock}, T. and {Mercier}, E. and {Altmann}, M. and {Andrae}, R. and {Astraatmadja}, T.~L. and {Bellas-Velidis}, I. and {Benson}, K. and {Berthier}, J. and {Blomme}, R. and {Busso}, G. and {Carry}, B. and {Cellino}, A. and {Clementini}, G. and {Cowell}, S. and {Creevey}, O. and {Cuypers}, J. and {Davidson}, M. and {De Ridder}, J. and {de Torres}, A. and {Delchambre}, L. and {Dell'Oro}, A. and {Ducourant}, C. and {Fr{\'e}mat}, Y. and {Garc{\'\i}a-Torres}, M. and {Gosset}, E. and {Halbwachs}, J.-L. and {Hambly}, N.~C. and {Harrison}, D.~L. and {Hauser}, M. and {Hestroffer}, D. and {Hodgkin}, S.~T. and {Huckle}, H.~E. and {Hutton}, A. and {Jasniewicz}, G. and {Jordan}, S. and {Kontizas}, M. and {Korn}, A.~J. and {Lanzafame}, A.~C. and {Manteiga}, M. and {Moitinho}, A. and {Muinonen}, K. and {Osinde}, J. and {Pancino}, E. and {Pauwels}, T. and {Petit}, J.-M. and {Recio-Blanco}, A. and {Robin}, A.~C. and {Sarro}, L.~M. and {Siopis}, C. and {Smith}, M. and {Smith}, K.~W. and {Sozzetti}, A. and {Thuillot}, W. and {van Reeven}, W. and {Viala}, Y. and {Abbas}, U. and {Abreu Aramburu}, A. and {Accart}, S. and {Aguado}, J.~J. and {Allan}, P.~M. and {Allasia}, W. and {Altavilla}, G. and {{\'A}lvarez}, M.~A. and {Alves}, J. and {Anderson}, R.~I. and {Andrei}, A.~H. and {Anglada Varela}, E. and {Antiche}, E. and {Antoja}, T. and {Ant{\'o}n}, S. and {Arcay}, B. and {Atzei}, A. and {Ayache}, L. and {Bach}, N. and {Baker}, S.~G. and {Balaguer-N{\'u}{\~n}ez}, L. and {Barache}, C. and {Barata}, C. and {Barbier}, A. and {Barblan}, F. and {Baroni}, M. and {Barrado y Navascu{\'e}s}, D. and {Barros}, M. and {Barstow}, M.~A. and {Becciani}, U. and {Bellazzini}, M. and {Bellei}, G. and {Bello Garc{\'\i}a}, A. and {Belokurov}, V. and {Bendjoya}, P. and {Berihuete}, A. and {Bianchi}, L. and {Bienaym{\'e}}, O. and {Billebaud}, F. and {Blagorodnova}, N. and {Blanco-Cuaresma}, S. and {Boch}, T. and {Bombrun}, A. and {Borrachero}, R. and {Bouquillon}, S. and {Bourda}, G. and {Bouy}, H. and {Bragaglia}, A. and {Breddels}, M.~A. and {Brouillet}, N. and {Br{\"u}semeister}, T. and {Bucciarelli}, B. and {Budnik}, F. and {Burgess}, P. and {Burgon}, R. and {Burlacu}, A. and {Busonero}, D. and {Buzzi}, R. and {Caffau}, E. and {Cambras}, J. and {Campbell}, H. and {Cancelliere}, R. and {Cantat-Gaudin}, T. and {Carlucci}, T. and {Carrasco}, J.~M. and {Castellani}, M. and {Charlot}, P. and {Charnas}, J. and {Charvet}, P. and {Chassat}, F. and {Chiavassa}, A. and {Clotet}, M. and {Cocozza}, G. and {Collins}, R.~S. and {Collins}, P. and {Costigan}, G.},
        title = "{The Gaia mission}",
      journal = {\aap},
         year = 2016,
        month = nov,
       volume = {595},
          eid = {A1},
        pages = {A1},
          doi = {10.1051/0004-6361/201629272},
archivePrefix = {arXiv},
       eprint = {1609.04153},
 primaryClass = {astro-ph.IM},
       adsurl = {https://scixplorer.org/abs/2016A&A...595A...1G}
}

@ARTICLE{1962Herbig,
       author = {{Herbig}, G.~H.},
        title = "{The Properties and Problems of T Tauri Stars and Related Objects}",
      journal = {Advances in Astronomy and Astrophysics},
         year = 1962,
        month = jan,
       volume = {1},
        pages = {47-103},
          doi = {10.1016/B978-1-4831-9919-1.50006-6},
       adsurl = {https://scixplorer.org/abs/1962AdA&A...1...47H}
}

@ARTICLE{Kuhn2019,
       author = {{Kuhn}, Michael A. and {Hillenbrand}, Lynne A. and {Sills}, Alison and {Feigelson}, Eric D. and {Getman}, Konstantin V.},
        title = "{Kinematics in Young Star Clusters and Associations with Gaia DR2}",
      journal = {\apj},
         year = 2019,
        month = jan,
       volume = {870},
       number = {1},
          eid = {32},
        pages = {32},
          doi = {10.3847/1538-4357/aaef8c},
archivePrefix = {arXiv},
       eprint = {1807.02115},
 primaryClass = {astro-ph.GA},
       adsurl = {https://scixplorer.org/abs/2019ApJ...870...32K}
}

@ARTICLE{2026Barrado,
       author = {{Barrado}, D. and {Bouy}, H. and {Martin}, E.~L. and {Cuillandre}, J.-C. and {Hu{\'e}lamo}, N. and {{\v{Z}}erjal}, M. and {Dominguez-Tagle}, C. and {Mu{\~n}oz Torres}, S. and {Zhang}, J.-Y. and {Bertin}, E. and et al.},
        title = "{Euclid Early Release Observations of the Barnard 30 dark cloud: I. Brown dwarfs and planetary-mass candidate members at the core of the association}",
      journal = {\aap},
         year = 2026,
        month = sep,
       volume = {714},
          eid = {A30},
        pages = {A30},
          doi = {10.1051/0004-6361/202557069},
archivePrefix = {arXiv},
       eprint = {2608.07048},
 primaryClass = {astro-ph.SR},
       adsurl = {https://scixplorer.org/abs/2026A&A...714A..30B}
}

@ARTICLE{2026Tsilia,
       author = {{Tsilia}, Styliani and {Dominguez-Tagle}, Carlos and {{\v{Z}}erjal}, Maru{\v{s}}a and {Mart{\'\i}n}, Eduardo L. and {Bouy}, Herv{\'e} and {Sedighi}, Nafise and {Mu{\~n}oz Torres}, Sara and {Vitas}, Nikola and {Barkaoui}, Khalid and {Lodieu}, Nicolas and et al.},
        title = "{First L-type Substellar Object Discovered in the Vicinity of the Embedded Cluster NGC 2023}",
      journal = {\apj},
         year = 2026,
        month = nov,
       volume = {1012},
       number = {1},
          eid = {72},
        pages = {72},
          doi = {10.3847/1538-4357/aeb0a2},
archivePrefix = {arXiv},
       eprint = {2610.19009},
 primaryClass = {astro-ph.SR},
       adsurl = {https://scixplorer.org/abs/2026ApJ..1012...72T}
}

@ARTICLE{Wright2019,
       author = {{Wright}, Nicholas J. and {Jeffries}, R.~D. and {Jackson}, R.~J. and {Bayo}, A. and {Bonito}, R. and {Damiani}, F. and {Kalari}, V. and {Lanzafame}, A.~C. and {Pancino}, E. and {Parker}, R.~J. and {Prisinzano}, L. and {Randich}, S. and {Vink}, J.~S. and {Alfaro}, E.~J. and {Bergemann}, M. and {Franciosini}, E. and {Gilmore}, G. and {Gonneau}, A. and {Hourihane}, A. and {Jofr{\'e}}, P. and {Koposov}, S.~E. and {Lewis}, J. and {Magrini}, L. and {Micela}, G. and {Morbidelli}, L. and {Sacco}, G.~G. and {Worley}, C.~C. and {Zaggia}, S.},
        title = "{The Gaia-ESO Survey: asymmetric expansion of the Lagoon Nebula cluster NGC 6530 from GES and Gaia DR2}",
      journal = {\mnras},
         year = 2019,
        month = jun,
       volume = {486},
       number = {2},
        pages = {2477-2493},
          doi = {10.1093/mnras/stz870},
archivePrefix = {arXiv},
       eprint = {1903.12176},
 primaryClass = {astro-ph.SR},
       adsurl = {https://scixplorer.org/abs/2019MNRAS.486.2477W}
}

@ARTICLE{Armstrong2022,
       author = {{Armstrong}, Joseph J. and {Wright}, Nicholas J. and {Jeffries}, R.~D. and {Jackson}, R.~J. and {Cantat-Gaudin}, Tristan},
        title = "{The structure and 3D kinematics of vela OB2}",
      journal = {\mnras},
         year = 2022,
        month = dec,
       volume = {517},
       number = {4},
        pages = {5704-5720},
          doi = {10.1093/mnras/stac3101},
archivePrefix = {arXiv},
       eprint = {2208.05277},
 primaryClass = {astro-ph.SR},
       adsurl = {https://scixplorer.org/abs/2022MNRAS.517.5704A}
}

@ARTICLE{Kounkel2022,
       author = {{Kounkel}, Marina and {Stassun}, Keivan G. and {Covey}, Kevin and {Hartmann}, Lee},
        title = "{A gravitational and dynamical framework of star formation: the Orion nebula}",
      journal = {\mnras},
         year = 2022,
        month = nov,
       volume = {517},
       number = {1},
        pages = {161-174},
          doi = {10.1093/mnras/stac2695},
archivePrefix = {arXiv},
       eprint = {2111.01159},
 primaryClass = {astro-ph.GA},
       adsurl = {https://scixplorer.org/abs/2022MNRAS.517..161K}
}

@ARTICLE{CantatGaudin2020,
       author = {{Cantat-Gaudin}, T. and {Anders}, F. and {Castro-Ginard}, A. and {Jordi}, C. and {Romero-G{\'o}mez}, M. and {Soubiran}, C. and {Casamiquela}, L. and {Tarricq}, Y. and {Moitinho}, A. and {Vallenari}, A. and {Bragaglia}, A. and {Krone-Martins}, A. and {Kounkel}, M.},
        title = "{Painting a portrait of the Galactic disc with its stellar clusters}",
      journal = {\aap},
         year = 2020,
        month = aug,
       volume = {640},
          eid = {A1},
        pages = {A1},
          doi = {10.1051/0004-6361/202038192},
archivePrefix = {arXiv},
       eprint = {2004.07274},
 primaryClass = {astro-ph.GA},
       adsurl = {https://scixplorer.org/abs/2020A&A...640A...1C}
}

@ARTICLE{HuntReffert2023,
       author = {{Hunt}, Emily L. and {Reffert}, Sabine},
        title = "{Improving the open cluster census. II. An all-sky cluster catalogue with Gaia DR3}",
      journal = {\aap},
         year = 2023,
        month = may,
       volume = {673},
          eid = {A114},
        pages = {A114},
          doi = {10.1051/0004-6361/202346285},
archivePrefix = {arXiv},
       eprint = {2303.13424},
 primaryClass = {astro-ph.GA},
       adsurl = {https://scixplorer.org/abs/2023A&A...673A.114H}
}

@ARTICLE{Sabbi2020,
       author = {{Sabbi}, E. and {Gennaro}, M. and {Anderson}, J. and {Bajaj}, V. and {Bastian}, N. and {Gallagher}, III, J.~S. and {Gieles}, M. and {Lennon}, D.~J. and {Nota}, A. and {Sahu}, K.~C. and {Zeidler}, P.},
        title = "{Time-domain Study of the Young Massive Cluster Westerlund 2 with the Hubble Space Telescope. I}",
      journal = {\apj},
         year = 2020,
        month = mar,
       volume = {891},
       number = {2},
          eid = {182},
        pages = {182},
          doi = {10.3847/1538-4357/ab7372},
archivePrefix = {arXiv},
       eprint = {2002.04574},
 primaryClass = {astro-ph.SR},
       adsurl = {https://scixplorer.org/abs/2020ApJ...891..182S}
}

@ARTICLE{Zeidler2021,
       author = {{Zeidler}, Peter and {Sabbi}, Elena and {Nota}, Antonella and {McLeod}, Anna F.},
        title = "{The Young Massive Star Cluster Westerlund 2 Observed with MUSE. III. A Cluster in Motion{\textemdash}The Complex Internal Dynamics}",
      journal = {\aj},
         year = 2021,
        month = mar,
       volume = {161},
       number = {3},
          eid = {140},
        pages = {140},
          doi = {10.3847/1538-3881/abd6ca},
archivePrefix = {arXiv},
       eprint = {2101.01694},
 primaryClass = {astro-ph.SR},
       adsurl = {https://scixplorer.org/abs/2021AJ....161..140Z}
}

@ARTICLE{Sabbi2022,
       author = {{Sabbi}, E. and {Zeidler}, P. and {van der Marel}, R.~P. and {Nota}, A. and {Anderson}, J. and {Gallagher}, J.~S. and {Lennon}, D.~J. and {Smith}, L.~J. and {Gennaro}, M.},
        title = "{The Internal Proper Motion Kinematics of NGC 346: Past Formation and Future Evolution}",
      journal = {\apj},
         year = 2022,
        month = sep,
       volume = {936},
       number = {2},
          eid = {135},
        pages = {135},
          doi = {10.3847/1538-4357/ac8005},
archivePrefix = {arXiv},
       eprint = {2209.03215},
 primaryClass = {astro-ph.GA},
       adsurl = {https://scixplorer.org/abs/2022ApJ...936..135S}
}

@ARTICLE{Hosek2015,
       author = {{Hosek}, Jr., Matthew W. and {Lu}, Jessica R. and {Anderson}, Jay and {Ghez}, Andrea M. and {Morris}, Mark R. and {Clarkson}, William I.},
        title = "{The Arches Cluster: Extended Structure and Tidal Radius}",
      journal = {\apj},
         year = 2015,
        month = nov,
       volume = {813},
       number = {1},
          eid = {27},
        pages = {27},
          doi = {10.1088/0004-637X/813/1/27},
archivePrefix = {arXiv},
       eprint = {1509.04716},
 primaryClass = {astro-ph.SR},
       adsurl = {https://scixplorer.org/abs/2015ApJ...813...27H}
}

@ARTICLE{Kim2019,
       author = {{Kim}, Dongwon and {Lu}, Jessica R. and {Konopacky}, Quinn and {Chu}, Laurie and {Toller}, Elizabeth and {Anderson}, Jay and {Theissen}, Christopher A. and {Morris}, Mark R.},
        title = "{Stellar Proper Motions in the Orion Nebula Cluster}",
      journal = {\aj},
         year = 2019,
        month = mar,
       volume = {157},
       number = {3},
          eid = {109},
        pages = {109},
          doi = {10.3847/1538-3881/aafb09},
archivePrefix = {arXiv},
       eprint = {1812.04134},
 primaryClass = {astro-ph.SR},
       adsurl = {https://scixplorer.org/abs/2019AJ....157..109K}
}

@ARTICLE{Platais2020,
       author = {{Platais}, Imants and {Robberto}, Massimo and {Bellini}, Andrea and {Kozhurina-Platais}, Vera and {Gennaro}, Mario and {Strampelli}, Giovanni and {Hillenbrand}, Lynne A. and {de Mink}, Selma E. and {Soderblom}, David R.},
        title = "{Hubble Space Telescope Astrometry in the Orion Nebula Cluster: Census of Low-mass Runaways}",
      journal = {\aj},
         year = 2020,
        month = jun,
       volume = {159},
       number = {6},
          eid = {272},
        pages = {272},
          doi = {10.3847/1538-3881/ab8d42},
archivePrefix = {arXiv},
       eprint = {2004.14472},
 primaryClass = {astro-ph.SR},
       adsurl = {https://scixplorer.org/abs/2020AJ....159..272P}
}

@ARTICLE{delPino2022,
       author = {{del Pino}, Andr{\'e}s and {Libralato}, Mattia and {van der Marel}, Roeland P. and {Bennet}, Paul and {Fardal}, Mark A. and {Anderson}, Jay and {Bellini}, Andrea and {Tony Sohn}, Sangmo and {Watkins}, Laura L.},
        title = "{GaiaHub: A Method for Combining Data from the Gaia and Hubble Space Telescopes to Derive Improved Proper Motions for Faint Stars}",
      journal = {\apj},
         year = 2022,
        month = jul,
       volume = {933},
       number = {1},
          eid = {76},
        pages = {76},
          doi = {10.3847/1538-4357/ac70cf},
archivePrefix = {arXiv},
       eprint = {2205.08009},
 primaryClass = {astro-ph.GA},
       adsurl = {https://scixplorer.org/abs/2022ApJ...933...76D}
}

@ARTICLE{McKinnon2024,
       author = {{McKinnon}, Kevin A. and {del Pino}, Andr{\'e}s and {Rockosi}, Constance M. and {Apfel}, Miranda and {Guhathakurta}, Puragra and {van der Marel}, Roeland P. and {Bennet}, Paul and {Fardal}, Mark A. and {Libralato}, Mattia and {Sohn}, Sangmo Tony and {Vitral}, Eduardo and {Watkins}, Laura L.},
        title = "{BP3M: Bayesian Positions, Parallaxes, and Proper Motions Derived from the Hubble Space Telescope and Gaia Data}",
      journal = {\apj},
         year = 2024,
        month = sep,
       volume = {972},
       number = {2},
          eid = {150},
        pages = {150},
          doi = {10.3847/1538-4357/ad5834},
archivePrefix = {arXiv},
       eprint = {2310.20099},
 primaryClass = {astro-ph.GA},
       adsurl = {https://scixplorer.org/abs/2024ApJ...972..150M}
}

@ARTICLE{GaiaDR3,
       author = {{Gaia Collaboration} and {Vallenari}, A. and {Brown}, A.~G.~A. and {Prusti}, T. and {de Bruijne}, J.~H.~J. and {Arenou}, F. and {Babusiaux}, C. and {Biermann}, M. and {Creevey}, O.~L. and {Ducourant}, C. and {Evans}, D.~W. and {Eyer}, L. and {Guerra}, R. and {Hutton}, A. and {Jordi}, C. and {Klioner}, S.~A. and {Lammers}, U.~L. and {Lindegren}, L. and {Luri}, X. and {Mignard}, F. and {Panem}, C. and {Pourbaix}, D. and {Randich}, S. and {Sartoretti}, P. and {Soubiran}, C. and {Tanga}, P. and {Walton}, N.~A. and {Bailer-Jones}, C.~A.~L. and {Bastian}, U. and {Drimmel}, R. and {Jansen}, F. and {Katz}, D. and {Lattanzi}, M.~G. and {van Leeuwen}, F. and {Bakker}, J. and {Cacciari}, C. and {Casta{\~n}eda}, J. and {De Angeli}, F. and {Fabricius}, C. and {Fouesneau}, M. and {Fr{\'e}mat}, Y. and {Galluccio}, L. and {Guerrier}, A. and {Heiter}, U. and {Masana}, E. and {Messineo}, R. and {Mowlavi}, N. and {Nicolas}, C. and {Nienartowicz}, K. and {Pailler}, F. and {Panuzzo}, P. and {Riclet}, F. and {Roux}, W. and {Seabroke}, G.~M. and {Sordo}, R. and {Th{\'e}venin}, F. and {Gracia-Abril}, G. and {Portell}, J. and {Teyssier}, D. and {Altmann}, M. and {Andrae}, R. and {Audard}, M. and {Bellas-Velidis}, I. and {Benson}, K. and {Berthier}, J. and {Blomme}, R. and {Burgess}, P.~W. and {Busonero}, D. and {Busso}, G. and {C{\'a}novas}, H. and {Carry}, B. and {Cellino}, A. and {Cheek}, N. and {Clementini}, G. and {Damerdji}, Y. and {Davidson}, M. and {de Teodoro}, P. and {Nu{\~n}ez Campos}, M. and {Delchambre}, L. and {Dell'Oro}, A. and {Esquej}, P. and {Fern{\'a}ndez-Hern{\'a}ndez}, J. and {Fraile}, E. and {Garabato}, D. and {Garc{\'\i}a-Lario}, P. and {Gosset}, E. and {Haigron}, R. and {Halbwachs}, J.-L. and {Hambly}, N.~C. and {Harrison}, D.~L. and {Hern{\'a}ndez}, J. and {Hestroffer}, D. and {Hodgkin}, S.~T. and {Holl}, B. and {Jan{\ss}en}, K. and {Jevardat de Fombelle}, G. and {Jordan}, S. and {Krone-Martins}, A. and {Lanzafame}, A.~C. and {L{\"o}ffler}, W. and {Marchal}, O. and {Marrese}, P.~M. and {Moitinho}, A. and {Muinonen}, K. and {Osborne}, P. and {Pancino}, E. and {Pauwels}, T. and {Recio-Blanco}, A. and {Reyl{\'e}}, C. and {Riello}, M. and {Rimoldini}, L. and {Roegiers}, T. and {Rybizki}, J. and {Sarro}, L.~M. and {Siopis}, C. and {Smith}, M. and {Sozzetti}, A. and {Utrilla}, E. and {van Leeuwen}, M. and {Abbas}, U. and {{\'A}brah{\'a}m}, P. and {Abreu Aramburu}, A. and {Aerts}, C. and {Aguado}, J.~J. and {Ajaj}, M. and {Aldea-Montero}, F. and {Altavilla}, G. and {{\'A}lvarez}, M.~A. and {Alves}, J. and {Anders}, F. and {Anderson}, R.~I. and {Anglada Varela}, E. and {Antoja}, T. and {Baines}, D. and {Baker}, S.~G. and {Balaguer-N{\'u}{\~n}ez}, L. and {Balbinot}, E. and {Balog}, Z. and {Barache}, C. and {Barbato}, D. and {Barros}, M. and {Barstow}, M.~A. and {Bartolom{\'e}}, S. and {Bassilana}, J.-L. and {Bauchet}, N. and {Becciani}, U. and {Bellazzini}, M. and {Berihuete}, A. and {Bernet}, M. and {Bertone}, S. and {Bianchi}, L. and {Binnenfeld}, A. and {Blanco-Cuaresma}, S. and {Blazere}, A. and {Boch}, T. and {Bombrun}, A. and {Bossini}, D. and {Bouquillon}, S. and {Bragaglia}, A. and {Bramante}, L. and {Breedt}, E. and {Bressan}, A. and {Brouillet}, N. and {Brugaletta}, E. and {Bucciarelli}, B. and {Burlacu}, A. and {Butkevich}, A.~G. and {Buzzi}, R. and {Caffau}, E. and {Cancelliere}, R. and {Cantat-Gaudin}, T. and {Carballo}, R. and {Carlucci}, T. and {Carnerero}, M.~I. and {Carrasco}, J.~M. and {Casamiquela}, L. and {Castellani}, M. and {Castro-Ginard}, A. and {Chaoul}, L. and {Charlot}, P. and {Chemin}, L. and {Chiaramida}, V. and {Chiavassa}, A. and {Chornay}, N. and {Comoretto}, G. and {Contursi}, G. and {Cooper}, W.~J. and {Cornez}, T. and {Cowell}, S. and {Crifo}, F. and {Cropper}, M. and {Crosta}, M. and {Crowley}, C. and {Dafonte}, C. and {Dapergolas}, A. and {David}, M. and {David}, P. and {de Laverny}, P. and {De Luise}, F. and {De March}, R.},
        title = "{Gaia Data Release 3. Summary of the content and survey properties}",
      journal = {\aap},
         year = 2023,
        month = jun,
       volume = {674},
          eid = {A1},
        pages = {A1},
          doi = {10.1051/0004-6361/202243940},
archivePrefix = {arXiv},
       eprint = {2208.00211},
 primaryClass = {astro-ph.GA},
       adsurl = {https://scixplorer.org/abs/2023A&A...674A...1G}
}

@ARTICLE{Luhman2024,
       author = {{Luhman}, K.~L. and {Alves de Oliveira}, C. and {Baraffe}, I. and {Chabrier}, G. and {Geballe}, T.~R. and {Parker}, R.~J. and {Pendleton}, Y.~J. and {Tremblin}, P.},
        title = "{A JWST Survey for Planetary Mass Brown Dwarfs in IC 348}",
      journal = {\aj},
         year = 2024,
        month = jan,
       volume = {167},
       number = {1},
          eid = {19},
        pages = {19},
          doi = {10.3847/1538-3881/ad00b7},
       adsurl = {https://scixplorer.org/abs/2024AJ....167...19L}
}

@ARTICLE{Langeveld2024,
       author = {{Langeveld}, Adam B. and {Scholz}, Aleks and {Mu{\v{z}}i{\'c}}, Koraljka and {Jayawardhana}, Ray and {Capela}, Daniel and {Albert}, Lo{\"\i}c and {Doyon}, Ren{\'e} and {Flagg}, Laura and {de Furio}, Matthew and {Johnstone}, Doug and {Lafr{\`e}niere}, David and {Meyer}, Michael},
        title = "{The JWST/NIRISS Deep Spectroscopic Survey for Young Brown Dwarfs and Free-floating Planets}",
      journal = {\aj},
         year = 2024,
        month = oct,
       volume = {168},
       number = {4},
          eid = {179},
        pages = {179},
          doi = {10.3847/1538-3881/ad6f0c},
archivePrefix = {arXiv},
       eprint = {2408.12639},
 primaryClass = {astro-ph.EP},
       adsurl = {https://scixplorer.org/abs/2024AJ....168..179L}
}

@ARTICLE{DeFurio2025,
       author = {{De Furio}, Matthew and {Meyer}, Michael R. and {Greene}, Thomas and {Hodapp}, Klaus and {Johnstone}, Doug and {Leisenring}, Jarron and {Rieke}, Marcia and {Robberto}, Massimo and {Roellig}, Thomas and {Cugno}, Gabriele and {Fiorellino}, Eleonora and {Manara}, Carlo F. and {Raileanu}, Roberta and {van Terwisga}, Sierk},
        title = "{Identification of a Turnover in the Initial Mass Function of a Young Stellar Cluster Down to 0.5 M$_{J}$}",
      journal = {\apjl},
         year = 2025,
        month = mar,
       volume = {981},
       number = {2},
          eid = {L34},
        pages = {L34},
          doi = {10.3847/2041-8213/adb96a},
archivePrefix = {arXiv},
       eprint = {2409.04624},
 primaryClass = {astro-ph.SR},
       adsurl = {https://scixplorer.org/abs/2025ApJ...981L..34D}
}

@ARTICLE{Martin2025,
       author = {{Mart{\'\i}n}, E.~L. and {{\v{Z}}erjal}, M. and {Bouy}, H. and {Martin-Gonzalez}, D. and {Mu{\~n}oz Torres}, S. and {Barrado}, D. and {Olivares}, J. and {P{\'e}rez-Garrido}, A. and {Mas-Buitrago}, P. and {Cruz}, P. and {Solano}, E. and {Zapatero Osorio}, M.~R. and {Lodieu}, N. and {B{\'e}jar}, V.~J.~S. and {Zhang}, J.-Y. and {del Burgo}, C. and {Hu{\'e}lamo}, N. and {Laureijs}, R. and {Mora}, A. and {Saifollahi}, T. and {Cuillandre}, J.-C. and {Schirmer}, M. and {Tata}, R. and {Points}, S. and {Phan-Bao}, N. and {Goldman}, B. and {Casewell}, S.~L. and {Reyl{\'e}}, C. and {Smart}, R.~L. and {Dominguez-Tagle}, C. and {Escobar}, A. and {Sedighi}, N. and {Tsilia}, S. and {Vitas}, N. and {Ayadi}, A. and {Aghanim}, N. and {Altieri}, B. and {Andreon}, S. and {Auricchio}, N. and {Baldi}, M. and {Balestra}, A. and {Bardelli}, S. and {Basset}, A. and {Bender}, R. and {Bonino}, D. and {Branchini}, E. and {Brescia}, M. and {Brinchmann}, J. and {Camera}, S. and {Capobianco}, V. and {Carbone}, C. and {Carretero}, J. and {Casas}, S. and {Castellano}, M. and {Cavuoti}, S. and {Cimatti}, A. and {Congedo}, G. and {Conselice}, C.~J. and {Conversi}, L. and {Copin}, Y. and {Corcione}, L. and {Courbin}, F. and {Courtois}, H.~M. and {Cropper}, M. and {Da Silva}, A. and {Degaudenzi}, H. and {Di Giorgio}, A.~M. and {Dinis}, J. and {Dubath}, F. and {Dupac}, X. and {Dusini}, S. and {Ealet}, A. and {Farina}, M. and {Farrens}, S. and {Ferriol}, S. and {Fosalba}, P. and {Frailis}, M. and {Franceschi}, E. and {Fumana}, M. and {Galeotta}, S. and {Garilli}, B. and {Gillard}, W. and {Gillis}, B. and {Giocoli}, C. and {G{\'o}mez-Alvarez}, P. and {Grazian}, A. and {Grupp}, F. and {Guzzo}, L. and {Haugan}, S.~V.~H. and {Hoar}, J. and {Hoekstra}, H. and {Holmes}, W. and {Hook}, I. and {Hormuth}, F. and {Hornstrup}, A. and {Hu}, D. and {Hudelot}, P. and {Jahnke}, K. and {Jhabvala}, M. and {Keih{\"a}nen}, E. and {Kermiche}, S. and {Kiessling}, A. and {Kilbinger}, M. and {Kitching}, T. and {Kohley}, R. and {Kubik}, B. and {K{\"u}mmel}, M. and {Kunz}, M. and {Kurki-Suonio}, H. and {Le Mignant}, D. and {Ligori}, S. and {Lilje}, P.~B. and {Lindholm}, V. and {Lloro}, I. and {Maino}, D. and {Maiorano}, E. and {Mansutti}, O. and {Marggraf}, O. and {Martinet}, N. and {Marulli}, F. and {Massey}, R. and {Medinaceli}, E. and {Mei}, S. and {Melchior}, M. and {Mellier}, Y. and {Meneghetti}, M. and {Meylan}, G. and {Mohr}, J.~J. and {Moresco}, M. and {Moscardini}, L. and {Niemi}, S.-M. and {Padilla}, C. and {Paltani}, S. and {Pasian}, F. and {Pedersen}, K. and {Percival}, W.~J. and {Pettorino}, V. and {Pires}, S. and {Polenta}, G. and {Poncet}, M. and {Popa}, L.~A. and {Pozzetti}, L. and {Racca}, G.~D. and {Raison}, F. and {Rebolo}, R. and {Renzi}, A. and {Rhodes}, J. and {Riccio}, G. and {Rix}, Hans-Walter and {Romelli}, E. and {Roncarelli}, M. and {Rossetti}, E. and {Saglia}, R. and {Sapone}, D. and {Sartoris}, B. and {Sauvage}, M. and {Scaramella}, R. and {Schneider}, P. and {Secroun}, A. and {Seidel}, G. and {Seiffert}, M. and {Serrano}, S. and {Sirignano}, C. and {Sirri}, G. and {Stanco}, L. and {Tallada-Cresp{\'\i}}, P. and {Taylor}, A.~N. and {Teplitz}, H.~I. and {Tereno}, I. and {Toledo-Moreo}, R. and {Tsyganov}, A. and {Tutusaus}, I. and {Valenziano}, L. and {Vassallo}, T. and {Verdoes Kleijn}, G. and {Wang}, Y. and {Weller}, J. and {Williams}, O.~R. and {Zucca}, E. and {Baccigalupi}, C. and {Willis}, G. and {Simon}, P. and {Mart{\'\i}n-Fleitas}, J. and {Scott}, D.},
        title = "{Euclid: Early Release Observations -- A glance at free-floating newborn planets in the {\ensuremath{\sigma}} Orionis cluster}",
      journal = {\aap},
         year = 2025,
        month = may,
       volume = {697},
          eid = {A7},
        pages = {A7},
          doi = {10.1051/0004-6361/202450793},
archivePrefix = {arXiv},
       eprint = {2405.13497},
 primaryClass = {astro-ph.EP},
       adsurl = {https://scixplorer.org/abs/2025A&A...697A...7M}
}

@ARTICLE{Bouy2025,
       author = {{Bouy}, H. and {Mart{\'\i}n}, E.~L. and {Cuillandre}, J.-C. and {Barrado}, D. and {Tamura}, M. and {Bertin}, E. and {{\v{Z}}erjal}, M. and {Points}, S. and {Olivares}, J. and {Hu{\'e}lamo}, N. and {Rodrigues}, T.},
        title = "{Free-floating planetary mass objects in LDN 1495 from Euclid Early Release Observations}",
      journal = {\aap},
         year = 2025,
        month = apr,
       volume = {696},
          eid = {A80},
        pages = {A80},
          doi = {10.1051/0004-6361/202553979},
archivePrefix = {arXiv},
       eprint = {2502.16349},
 primaryClass = {astro-ph.SR},
       adsurl = {https://scixplorer.org/abs/2025A&A...696A..80B}
}

@ARTICLE{Muzic2017,
       author = {{Mu{\v{z}}i{\'c}}, Koraljka and {Sch{\"o}del}, Rainer and {Scholz}, Alexander and {Geers}, Vincent C. and {Jayawardhana}, Ray and {Ascenso}, Joana and {Cieza}, Lucas A.},
        title = "{The low-mass content of the massive young star cluster RCW 38}",
      journal = {\mnras},
         year = 2017,
        month = nov,
       volume = {471},
       number = {3},
        pages = {3699-3712},
          doi = {10.1093/mnras/stx1906},
archivePrefix = {arXiv},
       eprint = {1707.00277},
 primaryClass = {astro-ph.SR},
       adsurl = {https://scixplorer.org/abs/2017MNRAS.471.3699M}
}

@ARTICLE{Muzic2019,
       author = {{Mu{\v{z}}i{\'c}}, Koraljka and {Scholz}, Alexander and {Pe{\~n}a Ram{\'\i}rez}, Karla and {Jayawardhana}, Ray and {Sch{\"o}del}, Rainer and {Geers}, Vincent C. and {Cieza}, Lucas A. and {Bayo}, Amelia},
        title = "{Looking Deep into the Rosette Nebula{\textquoteright}s Heart: The (Sub)stellar Content of the Massive Young Cluster NGC 2244}",
      journal = {\apj},
         year = 2019,
        month = aug,
       volume = {881},
       number = {1},
          eid = {79},
        pages = {79},
          doi = {10.3847/1538-4357/ab2da4},
archivePrefix = {arXiv},
       eprint = {1907.00617},
 primaryClass = {astro-ph.SR},
       adsurl = {https://scixplorer.org/abs/2019ApJ...881...79M}
}

@ARTICLE{AlmendrosAbad2023,
       author = {{Almendros-Abad}, V. and {Mu{\v{z}}i{\'c}}, K. and {Bouy}, H. and {Bayo}, A. and {Scholz}, A. and {Pe{\~n}a Ram{\'\i}rez}, K. and {Moitinho}, A. and {Kubiak}, K. and {Sch{\"o}edel}, R. and {Bara{\v{c}}}, R. and {Br{\v{c}}i{\'c}}, P. and {Ascenso}, J. and {Jayawardhana}, R.},
        title = "{Spectroscopic substellar initial mass function of NGC 2244}",
      journal = {\aap},
         year = 2023,
        month = sep,
       volume = {677},
          eid = {A26},
        pages = {A26},
          doi = {10.1051/0004-6361/202346237},
archivePrefix = {arXiv},
       eprint = {2305.07158},
 primaryClass = {astro-ph.SR},
       adsurl = {https://scixplorer.org/abs/2023A&A...677A..26A}
}

@ARTICLE{Guarcello2025,
       author = {{Guarcello}, M.~G. and {Almendros-Abad}, V. and {Lovell}, J.~B. and {Monsch}, K. and {Mu{\v{z}}i{\'c}}, K. and {Mart{\'\i}nez-Galarza}, J.~R. and {Drake}, J.~J. and {Anastasopoulou}, K. and {Andersen}, M. and {Argiroffi}, C. and {Bayo}, A. and {Bonito}, R. and {Capela}, D. and {Damiani}, F. and {Gennaro}, M. and {Ginsburg}, A. and {Grebel}, E.~K. and {Hora}, J.~L. and {Moraux}, E. and {Najarro}, F. and {Negueruela}, I. and {Prisinzano}, L. and {Richardson}, N.~D. and {Ritchie}, B. and {Robberto}, M. and {Rom}, T. and {Sabbi}, E. and {Sciortino}, S. and {Umana}, G. and {Winter}, A. and {Wright}, N.~J. and {Zeidler}, P.},
        title = "{EWOCS-III: JWST observations of the supermassive star cluster Westerlund 1}",
      journal = {\aap},
         year = 2025,
        month = jan,
       volume = {693},
          eid = {A120},
        pages = {A120},
          doi = {10.1051/0004-6361/202452150},
archivePrefix = {arXiv},
       eprint = {2411.13051},
 primaryClass = {astro-ph.SR},
       adsurl = {https://scixplorer.org/abs/2025A&A...693A.120G}
}

@ARTICLE{Smith2006,
       author = {{Smith}, Nathan},
        title = "{A census of the Carina Nebula - I. Cumulative energy input from massive stars}",
      journal = {\mnras},
         year = 2006,
        month = apr,
       volume = {367},
       number = {2},
        pages = {763-772},
          doi = {10.1111/j.1365-2966.2006.10007.x},
archivePrefix = {arXiv},
       eprint = {astro-ph/0601060},
 primaryClass = {astro-ph},
       adsurl = {https://scixplorer.org/abs/2006MNRAS.367..763S}
}

@INCOLLECTION{SmithBrooks2008,
       author = {{Smith}, N. and {Brooks}, K.~J.},
        title = "{The Carina Nebula: A Laboratory for Feedback and Triggered Star Formation}",
    booktitle = {Handbook of Star Forming Regions, Volume II: The Southern Sky},
    publisher = {ASP},
         year = 2008,
       editor = {{Reipurth}, B.},
        pages = {138},
          doi = {10.48550/arXiv.0809.5081},
       adsurl = {https://scixplorer.org/abs/2008hsf2.book..138S}
}

@ARTICLE{Townsley2011,
       author = {{Townsley}, Leisa K. and {Broos}, Patrick S. and {Corcoran}, Michael F. and {Feigelson}, Eric D. and {Gagn{\'e}}, Marc and {Montmerle}, Thierry and {Oey}, M.~S. and {Smith}, Nathan and {Garmire}, Gordon P. and {Getman}, Konstantin V. and {Povich}, Matthew S. and {Remage Evans}, Nancy and {Naz{\'e}}, Ya{\"e}l and {Parkin}, E.~R. and {Preibisch}, Thomas and {Wang}, Junfeng and {Wolk}, Scott J. and {Chu}, You-Hua and {Cohen}, David H. and {Gruendl}, Robert A. and {Hamaguchi}, Kenji and {King}, Robert R. and {Mac Low}, Mordecai-Mark and {McCaughrean}, Mark J. and {Moffat}, Anthony F.~J. and {Oskinova}, L.~M. and {Pittard}, Julian M. and {Stassun}, Keivan G. and {ud-Doula}, Asif and {Walborn}, Nolan R. and {Waldron}, Wayne L. and {Churchwell}, Ed and {Nichols}, J.~S. and {Owocki}, Stanley P. and {Schulz}, N.~S.},
        title = "{An Introduction to the Chandra Carina Complex Project}",
      journal = {\apjs},
         year = 2011,
        month = may,
       volume = {194},
       number = {1},
          eid = {1},
        pages = {1},
          doi = {10.1088/0067-0049/194/1/1},
archivePrefix = {arXiv},
       eprint = {1102.4779},
 primaryClass = {astro-ph.SR},
       adsurl = {https://scixplorer.org/abs/2011ApJS..194....1T}
}

@ARTICLE{Feigelson2011,
       author = {{Feigelson}, Eric D. and {Getman}, Konstantin V. and {Townsley}, Leisa K. and {Broos}, Patrick S. and {Povich}, Matthew S. and {Garmire}, Gordon P. and {King}, Robert R. and {Montmerle}, Thierry and {Preibisch}, Thomas and {Smith}, Nathan and {Stassun}, Keivan G. and {Wang}, Junfeng and {Wolk}, Scott and {Zinnecker}, Hans},
        title = "{X-ray Star Clusters in the Carina Complex}",
      journal = {\apjs},
         year = 2011,
        month = may,
       volume = {194},
       number = {1},
          eid = {9},
        pages = {9},
          doi = {10.1088/0067-0049/194/1/9},
archivePrefix = {arXiv},
       eprint = {1103.0802},
 primaryClass = {astro-ph.SR},
       adsurl = {https://scixplorer.org/abs/2011ApJS..194....9F}
}

@ARTICLE{Smith2010,
       author = {{Smith}, Nathan and {Povich}, Matthew S. and {Whitney}, Barbara A. and {Churchwell}, Ed and {Babler}, Brian L. and {Meade}, Marilyn R. and {Bally}, John and {Gehrz}, Robert D. and {Robitaille}, Thomas P. and {Stassun}, Keivan G.},
        title = "{Spitzer Space Telescope observations of the Carina nebula: the steady march of feedback-driven star formation}",
      journal = {\mnras},
         year = 2010,
        month = aug,
       volume = {406},
       number = {2},
        pages = {952-974},
          doi = {10.1111/j.1365-2966.2010.16792.x},
archivePrefix = {arXiv},
       eprint = {1004.2263},
 primaryClass = {astro-ph.SR},
       adsurl = {https://scixplorer.org/abs/2010MNRAS.406..952S}
}

@ARTICLE{Povich2011,
       author = {{Povich}, Matthew S. and {Smith}, Nathan and {Majewski}, Steven R. and {Getman}, Konstantin V. and {Townsley}, Leisa K. and {Babler}, Brian L. and {Broos}, Patrick S. and {Indebetouw}, R{\'e}my and {Meade}, Marilyn R. and {Robitaille}, Thomas P. and {Stassun}, Keivan G. and {Whitney}, Barbara A. and {Yonekura}, Yoshinori and {Fukui}, Yasuo},
        title = "{A Pan-Carina Young Stellar Object Catalog: Intermediate-mass Young Stellar Objects in the Carina Nebula Identified Via Mid-infrared Excess Emission}",
      journal = {\apjs},
         year = 2011,
        month = may,
       volume = {194},
       number = {1},
          eid = {14},
        pages = {14},
          doi = {10.1088/0067-0049/194/1/14},
archivePrefix = {arXiv},
       eprint = {1103.2060},
 primaryClass = {astro-ph.SR},
       adsurl = {https://scixplorer.org/abs/2011ApJS..194...14P}
}

@ARTICLE{Preibisch2011,
       author = {{Preibisch}, T. and {Ratzka}, T. and {Kuderna}, B. and {Ohlendorf}, H. and {King}, R.~R. and {Hodgkin}, S. and {Irwin}, M. and {Lewis}, J.~R. and {McCaughrean}, M.~J. and {Zinnecker}, H.},
        title = "{Deep wide-field near-infrared survey of the Carina Nebula}",
      journal = {\aap},
         year = 2011,
        month = jun,
       volume = {530},
          eid = {A34},
        pages = {A34},
          doi = {10.1051/0004-6361/201116781},
archivePrefix = {arXiv},
       eprint = {1104.3477},
 primaryClass = {astro-ph.GA},
       adsurl = {https://scixplorer.org/abs/2011A&A...530A..34P}
}

@ARTICLE{Preibisch2014b,
       author = {{Preibisch}, T. and {Zeidler}, P. and {Ratzka}, T. and {Roccatagliata}, V. and {Petr-Gotzens}, M.~G.},
        title = "{The VISTA Carina Nebula Survey . I. Introduction and source catalog}",
      journal = {\aap},
         year = 2014,
        month = dec,
       volume = {572},
          eid = {A116},
        pages = {A116},
          doi = {10.1051/0004-6361/201424045},
       adsurl = {https://scixplorer.org/abs/2014A&A...572A.116P}
}

@ARTICLE{Damiani2017,
       author = {{Damiani}, F. and {Klutsch}, A. and {Jeffries}, R.~D. and {Randich}, S. and {Prisinzano}, L. and {Ma{\'\i}z Apell{\'a}niz}, J. and {Micela}, G. and {Kalari}, V. and {Frasca}, A. and {Zwitter}, T. and {Bonito}, R. and {Gilmore}, G. and {Flaccomio}, E. and {Francois}, P. and {Koposov}, S. and {Lanzafame}, A.~C. and {Sacco}, G.~G. and {Bayo}, A. and {Carraro}, G. and {Casey}, A.~R. and {Alfaro}, E.~J. and {Costado}, M.~T. and {Donati}, P. and {Franciosini}, E. and {Hourihane}, A. and {Jofr{\'e}}, P. and {Lardo}, C. and {Lewis}, J. and {Magrini}, L. and {Monaco}, L. and {Morbidelli}, L. and {Worley}, C.~C. and {Vink}, J.~S. and {Zaggia}, S.},
        title = "{Gaia-ESO Survey: Global properties of clusters Trumpler 14 and 16 in the Carina nebula}",
      journal = {\aap},
         year = 2017,
        month = jul,
       volume = {603},
          eid = {A81},
        pages = {A81},
          doi = {10.1051/0004-6361/201629020},
archivePrefix = {arXiv},
       eprint = {1702.04776},
 primaryClass = {astro-ph.SR},
       adsurl = {https://scixplorer.org/abs/2017A&A...603A..81D}
}

@ARTICLE{Itrich2024,
       author = {{Itrich}, Dominika and {Testi}, Leonardo and {Beccari}, Giacomo and {Manara}, Carlo F. and {Reiter}, Megan and {Preibisch}, Thomas and {McLeod}, Anna F. and {Rosotti}, Giovanni and {Klessen}, Ralf and {Molinari}, Sergio and {Hennebelle}, Patrick},
        title = "{The population of young low-mass stars in Trumpler 14}",
      journal = {\aap},
         year = 2024,
        month = may,
       volume = {685},
          eid = {A100},
        pages = {A100},
          doi = {10.1051/0004-6361/202347380},
archivePrefix = {arXiv},
       eprint = {2309.14168},
 primaryClass = {astro-ph.SR},
       adsurl = {https://scixplorer.org/abs/2024A&A...685A.100I}
}

@ARTICLE{ReiterSmith2014,
       author = {{Reiter}, Megan and {Smith}, Nathan},
        title = "{Kinematics of powerful jets from intermediate-mass protostars in the Carina nebula}",
      journal = {\mnras},
         year = 2014,
        month = dec,
       volume = {445},
       number = {4},
        pages = {3939-3950},
          doi = {10.1093/mnras/stu1979},
archivePrefix = {arXiv},
       eprint = {1411.1008},
 primaryClass = {astro-ph.SR},
       adsurl = {https://scixplorer.org/abs/2014MNRAS.445.3939R}
}

@ARTICLE{Reiter2017,
       author = {{Reiter}, Megan and {Kiminki}, Megan M. and {Smith}, Nathan and {Bally}, John},
        title = "{Proper motions of collimated jets from intermediate-mass protostars in the Carina Nebula}",
      journal = {\mnras},
         year = 2017,
        month = oct,
       volume = {470},
       number = {4},
        pages = {4671-4697},
          doi = {10.1093/mnras/stx1489},
archivePrefix = {arXiv},
       eprint = {1706.04657},
 primaryClass = {astro-ph.SR},
       adsurl = {https://scixplorer.org/abs/2017MNRAS.470.4671R}
}

@ARTICLE{Shull2021,
       author = {{Shull}, J. Michael and {Darling}, Jeremy and {Danforth}, Charles W.},
        title = "{Gaia EDR3 Parallax Distances to the Great Carina Nebula and Its Star Clusters (Trumpler 14, 15, 16)}",
      journal = {\apj},
         year = 2021,
        month = jun,
       volume = {914},
       number = {1},
          eid = {18},
        pages = {18},
          doi = {10.3847/1538-4357/abf4d8},
       adsurl = {https://scixplorer.org/abs/2021ApJ...914...18S}
}

@ARTICLE{Goppl2022,
       author = {{G{\"o}ppl}, C. and {Preibisch}, T.},
        title = "{Gaia EDR3 distances of the young stellar clusters in the extended Carina Nebula complex}",
      journal = {\aap},
         year = 2022,
        month = apr,
       volume = {660},
          eid = {A11},
        pages = {A11},
          doi = {10.1051/0004-6361/202142576},
archivePrefix = {arXiv},
       eprint = {2201.09097},
 primaryClass = {astro-ph.SR},
       adsurl = {https://scixplorer.org/abs/2022A&A...660A..11G}
}

@ARTICLE{Berlanas2023,
       author = {{Berlanas}, S.~R. and {Ma{\'\i}z Apell{\'a}niz}, J. and {Herrero}, A. and {Mahy}, L. and {Blomme}, R. and {Negueruela}, I. and {Dorda}, R. and {Comer{\'o}n}, F. and {Gosset}, E. and {Pantaleoni Gonz{\'a}lez}, M. and {Molina Lera}, J.~A. and {Sota}, A. and {Furst}, T. and {Alfaro}, E.~J. and {Bergemann}, M. and {Carraro}, G. and {Drew}, J.~E. and {Morbidelli}, L. and {Vink}, J.~S.},
        title = "{Gaia-ESO survey: Massive stars in the Carina Nebula. I. A new census of OB stars}",
      journal = {\aap},
         year = 2023,
        month = mar,
       volume = {671},
          eid = {A20},
        pages = {A20},
          doi = {10.1051/0004-6361/202245335},
archivePrefix = {arXiv},
       eprint = {2301.08310},
 primaryClass = {astro-ph.SR},
       adsurl = {https://scixplorer.org/abs/2023A&A...671A..20B}
}

@ARTICLE{Goppl2025,
       author = {{G{\"o}ppl}, C. and {Preibisch}, T.},
        title = "{Spatial distribution and clustering properties of the young stellar populations in the Carina Nebula complex and Car OB1}",
      journal = {\aap},
         year = 2025,
        month = mar,
       volume = {695},
          eid = {A48},
        pages = {A48},
          doi = {10.1051/0004-6361/202452873},
archivePrefix = {arXiv},
       eprint = {2502.02158},
 primaryClass = {astro-ph.SR},
       adsurl = {https://scixplorer.org/abs/2025A&A...695A..48G}
}

@ARTICLE{Yang2026,
       author = {{Yang}, Xinyu and {He}, Yuxin and {Hao}, Chaojie and {Dong}, Yiwei and {Xu}, Ye and {Li}, Yingjie and {Lin}, Zehao and {Liu}, Dejian and {Esimbek}, Jarken and {Zhou}, Jianjun and {Wu}, Gang and {Tang}, Xindi and {Li}, Dalei},
        title = "{Gaia DR3 Reveals the Kinematics of Young Stellar Objects in the Carina Nebula: Peripheral Expansion and Central Rotation}",
      journal = {\aj},
         year = 2026,
        month = dec,
       volume = {172},
       number = {6},
          eid = {348},
        pages = {348},
          doi = {10.3847/1538-3881/aebbb4},
archivePrefix = {arXiv},
       eprint = {2611.06488},
 primaryClass = {astro-ph.GA},
       adsurl = {https://scixplorer.org/abs/2026AJ....172..348Y}
}

@ARTICLE{Cappa2008,
       author = {{Cappa}, C. and {Niemela}, V.~S. and {Amor{\'\i}n}, R. and {Vasquez}, J.},
        title = "{The environs of the H II region Gum 31}",
      journal = {\aap},
         year = 2008,
        month = jan,
       volume = {477},
       number = {1},
        pages = {173-183},
          doi = {10.1051/0004-6361:20067028},
archivePrefix = {arXiv},
       eprint = {0711.2458},
 primaryClass = {astro-ph},
       adsurl = {https://scixplorer.org/abs/2008A&A...477..173C}
}

@ARTICLE{Ohlendorf2013,
       author = {{Ohlendorf}, H. and {Preibisch}, T. and {Gaczkowski}, B. and {Ratzka}, T. and {Ngoumou}, J. and {Roccatagliata}, V. and {Grellmann}, R.},
        title = "{Discovering young stars in the Gum 31 region with infrared observations}",
      journal = {\aap},
         year = 2013,
        month = apr,
       volume = {552},
          eid = {A14},
        pages = {A14},
          doi = {10.1051/0004-6361/201220218},
archivePrefix = {arXiv},
       eprint = {1302.0007},
 primaryClass = {astro-ph.GA},
       adsurl = {https://scixplorer.org/abs/2013A&A...552A..14O}
}

@ARTICLE{Preibisch2014,
       author = {{Preibisch}, T. and {Mehlhorn}, M. and {Townsley}, L. and {Broos}, P. and {Ratzka}, T.},
        title = "{Chandra X-ray observation of the H ii region Gum 31 in the Carina nebula complex}",
      journal = {\aap},
         year = 2014,
        month = apr,
       volume = {564},
          eid = {A120},
        pages = {A120},
          doi = {10.1051/0004-6361/201323133},
archivePrefix = {arXiv},
       eprint = {1403.7047},
 primaryClass = {astro-ph.SR},
       adsurl = {https://scixplorer.org/abs/2014A&A...564A.120P}
}

@ARTICLE{Duronea2015,
       author = {{Duronea}, N.~U. and {Vasquez}, J. and {G{\'o}mez}, L. and {Cappa}, C.~E. and {Firpo}, V. and {L{\'o}pez-Caraballo}, C.~H. and {Rubio}, M.},
        title = "{870 {\ensuremath{\mu}}m continuum observations of the bubble-shaped nebula Gum 31}",
      journal = {\aap},
         year = 2015,
        month = oct,
       volume = {582},
          eid = {A2},
        pages = {A2},
          doi = {10.1051/0004-6361/201424724},
archivePrefix = {arXiv},
       eprint = {1506.08160},
 primaryClass = {astro-ph.GA},
       adsurl = {https://scixplorer.org/abs/2015A&A...582A...2D}
}

@ARTICLE{Rebolledo2016,
       author = {{Rebolledo}, David and {Burton}, Michael and {Green}, Anne and {Braiding}, Catherine and {Molinari}, Sergio and {Wong}, Graeme and {Blackwell}, Rebecca and {Elia}, Davide and {Schisano}, Eugenio},
        title = "{The Carina Nebula and Gum 31 molecular complex - I. Molecular gas distribution, column densities, and dust temperatures}",
      journal = {\mnras},
         year = 2016,
        month = mar,
       volume = {456},
       number = {3},
        pages = {2406-2424},
          doi = {10.1093/mnras/stv2776},
archivePrefix = {arXiv},
       eprint = {1511.07513},
 primaryClass = {astro-ph.GA},
       adsurl = {https://scixplorer.org/abs/2016MNRAS.456.2406R}
}

@ARTICLE{ElmegreenLada1977,
       author = {{Elmegreen}, B.~G. and {Lada}, C.~J.},
        title = "{Sequential formation of subgroups in OB associations.}",
      journal = {\apj},
         year = 1977,
        month = jun,
       volume = {214},
        pages = {725-741},
          doi = {10.1086/155302},
       adsurl = {https://scixplorer.org/abs/1977ApJ...214..725E}
}

@ARTICLE{Pontoppidan2022,
       author = {{Pontoppidan}, Klaus M. and {Barrientes}, Jaclyn and {Blome}, Claire and {Braun}, Hannah and {Brown}, Matthew and {Carruthers}, Margaret and {Coe}, Dan and {DePasquale}, Joseph and {Espinoza}, N{\'e}stor and {Marin}, Macarena Garcia and {Gordon}, Karl D. and {Henry}, Alaina and {Hustak}, Leah and {James}, Andi and {Jenkins}, Ann and {Koekemoer}, Anton M. and {LaMassa}, Stephanie and {Law}, David and {Lockwood}, Alexandra and {Moro-Martin}, Amaya and {Mullally}, Susan E. and {Pagan}, Alyssa and {Player}, Dani and {Proffitt}, Charles and {Pulliam}, Christine and {Ramsay}, Leah and {Ravindranath}, Swara and {Reid}, Neill and {Robberto}, Massimo and {Sabbi}, Elena and {Ubeda}, Leonardo and {Balogh}, Michael and {Flanagan}, Kathryn and {Gardner}, Jonathan and {Hasan}, Hashima and {Meinke}, Bonnie and {Nota}, Antonella},
        title = "{The JWST Early Release Observations}",
      journal = {\apjl},
         year = 2022,
        month = sep,
       volume = {936},
       number = {1},
          eid = {L14},
        pages = {L14},
          doi = {10.3847/2041-8213/ac8a4e},
archivePrefix = {arXiv},
       eprint = {2207.13067},
 primaryClass = {astro-ph.IM},
       adsurl = {https://scixplorer.org/abs/2022ApJ...936L..14P}
}

@ARTICLE{Reiter2022,
       author = {{Reiter}, Megan and {Morse}, Jon A. and {Smith}, Nathan and {Haworth}, Thomas J. and {Kuhn}, Michael A. and {Klaassen}, Pamela D.},
        title = "{Deep diving off the 'Cosmic Cliffs': previously hidden outflows in NGC 3324 revealed by JWST}",
      journal = {\mnras},
         year = 2022,
        month = dec,
       volume = {517},
       number = {4},
        pages = {5382-5405},
          doi = {10.1093/mnras/stac2820},
archivePrefix = {arXiv},
       eprint = {2210.01101},
 primaryClass = {astro-ph.GA},
       adsurl = {https://scixplorer.org/abs/2022MNRAS.517.5382R}
}

@ARTICLE{Dewangan2023,
       author = {{Dewangan}, L.~K. and {Maity}, A.~K. and {Mayya}, Y.~D. and {Bhadari}, N.~K. and {Bhattacharyya}, Suman and {Sharma}, Saurabh and {Banerjee}, Gourav},
        title = "{New Insights in the Bubble Wall of NGC 3324: Intertwined Substructures and a Bipolar Morphology Uncovered by JWST}",
      journal = {\apj},
         year = 2023,
        month = nov,
       volume = {958},
       number = {1},
          eid = {51},
        pages = {51},
          doi = {10.3847/1538-4357/ad004b},
archivePrefix = {arXiv},
       eprint = {2309.13351},
 primaryClass = {astro-ph.GA},
       adsurl = {https://scixplorer.org/abs/2023ApJ...958...51D}
}

@ARTICLE{Crompvoets2024,
       author = {{Crompvoets}, B.~L. and {Di Francesco}, J. and {Teimoorinia}, H. and {Preibisch}, T.},
        title = "{Climbing the Cliffs: Classifying Young Stellar Objects in the Cosmic Cliffs JWST Data Using a Probabilistic Random Forest}",
      journal = {\aj},
         year = 2024,
        month = aug,
       volume = {168},
       number = {2},
          eid = {63},
        pages = {63},
          doi = {10.3847/1538-3881/ad51fc},
archivePrefix = {arXiv},
       eprint = {2301.04772},
 primaryClass = {astro-ph.SR},
       adsurl = {https://scixplorer.org/abs/2024AJ....168...63C}
}

@ARTICLE{Barnes2010,
       author = {{Barnes}, Peter J. and {Yonekura}, Yoshinori and {Ryder}, Stuart D. and {Hopkins}, Andrew M. and {Miyamoto}, Yosuke and {Furukawa}, Naoko and {Fukui}, Yasuo},
        title = "{Discovery of large-scale gravitational infall in a massive protostellar cluster}",
      journal = {\mnras},
         year = 2010,
        month = feb,
       volume = {402},
       number = {1},
        pages = {73-86},
          doi = {10.1111/j.1365-2966.2009.15890.x},
archivePrefix = {arXiv},
       eprint = {0812.1789},
 primaryClass = {astro-ph},
       adsurl = {https://scixplorer.org/abs/2010MNRAS.402...73B}
}

@ARTICLE{Andersen2017,
       author = {{Andersen}, M. and {Barnes}, P.~J. and {Tan}, J.~C. and {Kainulainen}, J. and {de Marchi}, G.},
        title = "{The Stellar Content of the Infalling Molecular Clump G286.21+0.17}",
      journal = {\apj},
         year = 2017,
        month = nov,
       volume = {850},
       number = {1},
          eid = {12},
        pages = {12},
          doi = {10.3847/1538-4357/aa9072},
archivePrefix = {arXiv},
       eprint = {1709.10448},
 primaryClass = {astro-ph.GA},
       adsurl = {https://scixplorer.org/abs/2017ApJ...850...12A}
}

@ARTICLE{Cheng2018,
       author = {{Cheng}, Yu and {Tan}, Jonathan C. and {Liu}, Mengyao and {Kong}, Shuo and {Lim}, Wanggi and {Andersen}, Morten and {Da Rio}, Nicola},
        title = "{The Core Mass Function in the Massive Protocluster G286.21+0.17 Revealed by ALMA}",
      journal = {\apj},
         year = 2018,
        month = feb,
       volume = {853},
       number = {2},
          eid = {160},
        pages = {160},
          doi = {10.3847/1538-4357/aaa3f1},
archivePrefix = {arXiv},
       eprint = {1706.06584},
 primaryClass = {astro-ph.GA},
       adsurl = {https://scixplorer.org/abs/2018ApJ...853..160C}
}

@ARTICLE{Cheng2020,
       author = {{Cheng}, Yu and {Tan}, Jonathan C. and {Liu}, Mengyao and {Lim}, Wanggi and {Andersen}, Morten},
        title = "{Gas Kinematics of the Massive Protocluster G286.21+0.17 Revealed by ALMA}",
      journal = {\apj},
         year = 2020,
        month = may,
       volume = {894},
       number = {2},
          eid = {87},
        pages = {87},
          doi = {10.3847/1538-4357/ab879f},
archivePrefix = {arXiv},
       eprint = {2005.08197},
 primaryClass = {astro-ph.GA},
       adsurl = {https://scixplorer.org/abs/2020ApJ...894...87C}
}

@ARTICLE{Dewangan2026,
       author = {{Dewangan}, L.~K. and {Bhadari}, Naval K. and {Yadav}, Ram K. and {Maity}, A.~K. and {Jadhav}, O.~R. and {Kim}, Kee-Tae and {Goldsmith}, Paul F. and {Saha}, A. and {Alina}, Dana and {Lee}, Chang Won and {Sharma}, Saurabh and {Liu}, Tie and {Sanhueza}, Patricio and {Baug}, Tapas and {Sharma}, Ekta and {Xu}, Fengwei and {Hoque}, Ariful and {Chibueze}, James O. and {Makarova}, Dana and {Jiao}, Wenyu},
        title = "{Discovery of a compact hub-filament system in G286.21 + 0.17 with JWST and ALMA: insights into protocluster formation and competitive accretion}",
      journal = {\mnras},
         year = 2026,
        month = nov,
       volume = {552},
       number = {3},
          eid = {stag1764},
        pages = {stag1764},
          doi = {10.1093/mnras/stag1764},
archivePrefix = {arXiv},
       eprint = {2605.14693},
 primaryClass = {astro-ph.GA},
       adsurl = {https://scixplorer.org/abs/2026MNRAS.552g1764D}
}

@MISC{Andersen2023,
       author = {{Andersen}, Morten and {Tan}, Jonathan Charles and {Cheng}, Yu and {Fedriani}, Ruben and {Li}, Zhi-Yun and {Robberto}, Massimo},
 howpublished = {JWST Proposal, Cycle 2, ID 3768},
         year = 2023,
        month = aug,
       adsurl = {https://scixplorer.org/abs/2023jwst.prop.3768A}
}

@INPROCEEDINGS{Kane2025,
       author = {{Kane}, MaryGrace},
        title = "{Proper motion kinematics of a massive protocluster in formation}",
    booktitle = {American Astronomical Society Meeting Abstracts \#245},
         year = 2025,
       series = {American Astronomical Society Meeting Abstracts},
       volume = {245},
        month = jan,
          eid = {142.03},
        pages = {142.03},
       adsurl = {https://scixplorer.org/abs/2025AAS...24514203K}
}

@ARTICLE{Gardner2023,
       author = {{Gardner}, Jonathan P. and {Mather}, John C. and {Abbott}, Randy and {Abell}, James S. and {Abernathy}, Mark and {Abney}, Faith E. and {Abraham}, John G. and {Abraham}, Roberto and {Abul-Huda}, Yasin M. and {Acton}, Scott and {Adams}, Cynthia K. and {Adams}, Evan and {Adler}, David S. and {Adriaensen}, Maarten and {Aguilar}, Jonathan Albert and {Ahmed}, Mansoor and {Ahmed}, Nasif S. and {Ahmed}, Tanjira and {Albat}, R{\"u}deger and {Albert}, Lo{\"\i}c and {Alberts}, Stacey and {Aldridge}, David and {Allen}, Mary Marsha and {Allen}, Shaune S. and {Altenburg}, Martin and {Altunc}, Serhat and {Alvarez}, Jose Lorenzo and {{\'A}lvarez-M{\'a}rquez}, Javier and {Alves de Oliveira}, Catarina and {Ambrose}, Leslie L. and {Anandakrishnan}, Satya M. and {Andersen}, Gregory C. and {Anderson}, Harry James and {Anderson}, Jay and {Anderson}, Kristen and {Anderson}, Sara M. and {Aprea}, Julio and {Archer}, Benita J. and {Arenberg}, Jonathan W. and {Argyriou}, Ioannis and {Arribas}, Santiago and {Artigau}, {\'E}tienne and {Arvai}, Amanda Rose and {Atcheson}, Paul and {Atkinson}, Charles B. and {Averbukh}, Jesse and {Aymergen}, Cagatay and {Bacinski}, John J. and {Baggett}, Wayne E. and {Bagnasco}, Giorgio and {Baker}, Lynn L. and {Balzano}, Vicki Ann and {Banks}, Kimberly A. and {Baran}, David A. and {Barker}, Elizabeth A. and {Barrett}, Larry K. and {Barringer}, Bruce O. and {Barto}, Allison and {Bast}, William and {Baudoz}, Pierre and {Baum}, Stefi and {Beatty}, Thomas G. and {Beaulieu}, Mathilde and {Bechtold}, Kathryn and {Beck}, Tracy and {Beddard}, Megan M. and {Beichman}, Charles and {Bellagama}, Larry and {Bely}, Pierre and {Berger}, Timothy W. and {Bergeron}, Louis E. and {Bernier}, Antoine-Darveau and {Bertch}, Maria D. and {Beskow}, Charlotte and {Betz}, Laura E. and {Biagetti}, Carl P. and {Birkmann}, Stephan and {Bjorklund}, Kurt F. and {Blackwood}, James D. and {Blazek}, Ronald Paul and {Blossfeld}, Stephen and {Bluth}, Marcel and {Boccaletti}, Anthony and {Boegner}, Jr., Martin E. and {Bohlin}, Ralph C. and {Boia}, John Joseph and {B{\"o}ker}, Torsten and {Bonaventura}, N. and {Bond}, Nicholas A. and {Bosley}, Kari Ann and {Boucarut}, Rene A. and {Bouchet}, Patrice and {Bouwman}, Jeroen and {Bower}, Gary and {Bowers}, Ariel S. and {Bowers}, Charles W. and {Boyce}, Leslye A. and {Boyer}, Christine T. and {Boyer}, Martha L. and {Boyer}, Michael and {Boyer}, Robert and {Bradley}, Larry D. and {Brady}, Gregory R. and {Brandl}, Bernhard R. and {Brannen}, Judith L. and {Breda}, David and {Bremmer}, Harold G. and {Brennan}, David and {Bresnahan}, Pamela A. and {Bright}, Stacey N. and {Broiles}, Brian J. and {Bromenschenkel}, Asa and {Brooks}, Brian H. and {Brooks}, Keira J. and {Brown}, Bob and {Brown}, Bruce and {Brown}, Thomas M. and {Bruce}, Barry W. and {Bryson}, Jonathan G. and {Bujanda}, Edwin D. and {Bullock}, Blake M. and {Bunker}, A.~J. and {Bureo}, Rafael and {Burt}, Irving J. and {Bush}, James Aaron and {Bushouse}, Howard A. and {Bussman}, Marie C. and {Cabaud}, Olivier and {Cale}, Steven and {Calhoon}, Charles D. and {Calvani}, Humberto and {Canipe}, Alicia M. and {Caputo}, Francis M. and {Cara}, Mihai and {Carey}, Larkin and {Case}, Michael Eli and {Cesari}, Thaddeus and {Cetorelli}, Lee D. and {Chance}, Don R. and {Chandler}, Lynn and {Chaney}, Dave and {Chapman}, George N. and {Charlot}, S. and {Chayer}, Pierre and {Cheezum}, Jeffrey I. and {Chen}, Bin and {Chen}, Christine H. and {Cherinka}, Brian and {Chichester}, Sarah C. and {Chilton}, Zachary S. and {Chittiraibalan}, Dharini and {Clampin}, Mark and {Clark}, Charles R. and {Clark}, Kerry W. and {Clark}, Stephanie M. and {Claybrooks}, Edward E. and {Cleveland}, Keith A. and {Cohen}, Andrew L. and {Cohen}, Lester M. and {Col{\'o}n}, Knicole D. and {Coleman}, Benee L. and {Colina}, Luis and {Comber}, Brian J. and {Comeau}, Thomas M. and {Comer}, Thomas and {Conde Reis}, Alain and {Connolly}, Dennis C. and {Conroy}, Kyle E. and {Contos}, Adam R. and {Contreras}, James and {Cook}, Neil J. and {Cooper}, James L. and {Cooper}, Rachel Aviva and {Correia}, Michael F. and {Correnti}, Matteo and {Cossou}, Christophe and {Costanza}, Brian F. and {Coulais}, Alain and {Cox}, Colin R. and {Coyle}, Ray T. and {Cracraft}, Misty M. and {Crew}, Keith A. and {Curtis}, Gary J. and {Cusveller}, Bianca and {Da Costa Maciel}, Cleyciane and {Dailey}, Christopher T. and {Daugeron}, Fr{\'e}d{\'e}ric and {Davidson}, Greg S. and {Davies}, James E. and {Davis}, Katherine Anne and {Davis}, Michael S. and {Day}, Ratna and {de Chambure}, Daniel and {de Jong}, Pauline and {De Marchi}, Guido and {Dean}, Bruce H. and {Decker}, John E. and {Delisa}, Amy S. and {Dell}, Lawrence C. and {Dellagatta}, Gail},
        title = "{The James Webb Space Telescope Mission}",
      journal = {\pasp},
         year = 2023,
        month = jun,
       volume = {135},
       number = {1048},
          eid = {068001},
        pages = {068001},
          doi = {10.1088/1538-3873/acd1b5},
archivePrefix = {arXiv},
       eprint = {2304.04869},
 primaryClass = {astro-ph.IM},
       adsurl = {https://scixplorer.org/abs/2023PASP..135f8001G}
}

@ARTICLE{Rieke2023,
       author = {{Rieke}, Marcia J. and {Kelly}, Douglas M. and {Misselt}, Karl and {Stansberry}, John and {Boyer}, Martha and {Beatty}, Thomas and {Egami}, Eiichi and {Florian}, Michael and {Greene}, Thomas P. and {Hainline}, Kevin and {Leisenring}, Jarron and {Roellig}, Thomas and {Schlawin}, Everett and {Sun}, Fengwu and {Tinnin}, Lee and {Williams}, Christina C. and {Willmer}, Christopher N.~A. and {Wilson}, Debra and {Clark}, Charles R. and {Rohrbach}, Scott and {Brooks}, Brian and {Canipe}, Alicia and {Correnti}, Matteo and {DiFelice}, Audrey and {Gennaro}, Mario and {Girard}, Julien H. and {Hartig}, George and {Hilbert}, Bryan and {Koekemoer}, Anton M. and {Nikolov}, Nikolay K. and {Pirzkal}, Norbert and {Rest}, Armin and {Robberto}, Massimo and {Sunnquist}, Ben and {Telfer}, Randal and {Wu}, Chi Rai and {Ferry}, Malcolm and {Lewis}, Dan and {Baum}, Stefi and {Beichman}, Charles and {Doyon}, Ren{\'e} and {Dressler}, Alan and {Eisenstein}, Daniel J. and {Ferrarese}, Laura and {Hodapp}, Klaus and {Horner}, Scott and {Jaffe}, Daniel T. and {Johnstone}, Doug and {Krist}, John and {Martin}, Peter and {McCarthy}, Donald W. and {Meyer}, Michael and {Rieke}, George H. and {Trauger}, John and {Young}, Erick T.},
        title = "{Performance of NIRCam on JWST in Flight}",
      journal = {\pasp},
         year = 2023,
        month = feb,
       volume = {135},
       number = {1044},
          eid = {028001},
        pages = {028001},
          doi = {10.1088/1538-3873/acac53},
archivePrefix = {arXiv},
       eprint = {2212.12069},
 primaryClass = {astro-ph.IM},
       adsurl = {https://scixplorer.org/abs/2023PASP..135b8001R}
}

@ARTICLE{Nardiello2022,
       author = {{Nardiello}, D. and {Bedin}, L.~R. and {Burgasser}, A. and {Salaris}, M. and {Cassisi}, S. and {Griggio}, M. and {Scalco}, M.},
        title = "{Photometry and astrometry with JWST - I. NIRCam point spread functions and the first JWST colour-magnitude diagrams of a globular cluster}",
      journal = {\mnras},
         year = 2022,
        month = nov,
       volume = {517},
       number = {1},
        pages = {484-497},
          doi = {10.1093/mnras/stac2659},
archivePrefix = {arXiv},
       eprint = {2209.06547},
 primaryClass = {astro-ph.SR},
       adsurl = {https://scixplorer.org/abs/2022MNRAS.517..484N}
}

@ARTICLE{Nardiello2023,
       author = {{Nardiello}, D. and {Bedin}, L.~R. and {Griggio}, M. and {Salaris}, M. and {Scalco}, M. and {Cassisi}, S.},
        title = "{Photometry and astrometry with JWST - III. A NIRCam-Gaia DR3 analysis of the open cluster NGC 2506}",
      journal = {\mnras},
         year = 2023,
        month = oct,
       volume = {525},
       number = {2},
        pages = {2585-2604},
          doi = {10.1093/mnras/stad2445},
archivePrefix = {arXiv},
       eprint = {2308.10575},
 primaryClass = {astro-ph.SR},
       adsurl = {https://scixplorer.org/abs/2023MNRAS.525.2585N}
}

@ARTICLE{Libralato2023,
       author = {{Libralato}, Mattia and {Bellini}, Andrea and {van der Marel}, Roeland P. and {Anderson}, Jay and {Sohn}, Sangmo Tony and {Watkins}, Laura L. and {Alderson}, Lili and {Allen}, Natalie and {Clampin}, Mark and {Glidden}, Ana and {Goyal}, Jayesh and {Hoch}, Kielan and {Huang}, Jingcheng and {Kammerer}, Jens and {Lewis}, Nikole K. and {Lin}, Zifan and {Long}, Douglas and {Louie}, Dana and {MacDonald}, Ryan J. and {Mountain}, Matt and {Pe{\~n}a-Guerrero}, Maria and {Perrin}, Marshall D. and {Pueyo}, Laurent and {Rebollido}, Isabel and {Rickman}, Emily and {Seager}, Sara and {Stevenson}, Kevin B. and {Valenti}, Jeff A. and {Valentine}, Daniel and {Wakeford}, Hannah R.},
        title = "{JWST-TST Proper Motions. I. High-precision NIRISS Calibration and Large Magellanic Cloud Kinematics}",
      journal = {\apj},
         year = 2023,
        month = jun,
       volume = {950},
       number = {2},
          eid = {101},
        pages = {101},
          doi = {10.3847/1538-4357/acd04f},
archivePrefix = {arXiv},
       eprint = {2303.00009},
 primaryClass = {astro-ph.GA},
       adsurl = {https://scixplorer.org/abs/2023ApJ...950..101L}
}

@ARTICLE{Spergel2015,
       author = {{Spergel}, D. and {Gehrels}, N. and {Baltay}, C. and {Bennett}, D. and {Breckinridge}, J. and {Donahue}, M. and {Dressler}, A. and {Gaudi}, B.~S. and {Greene}, T. and {Guyon}, O. and {Hirata}, C. and {Kalirai}, J. and {Kasdin}, N.~J. and {Macintosh}, B. and {Moos}, W. and {Perlmutter}, S. and {Postman}, M. and {Rauscher}, B. and {Rhodes}, J. and {Wang}, Y. and {Weinberg}, D. and {Benford}, D. and {Hudson}, M. and {Jeong}, W.-S. and {Mellier}, Y. and {Traub}, W. and {Yamada}, T. and {Capak}, P. and {Colbert}, J. and {Masters}, D. and {Penny}, M. and {Savransky}, D. and {Stern}, D. and {Zimmerman}, N. and {Barry}, R. and {Bartusek}, L. and {Carpenter}, K. and {Cheng}, E. and {Content}, D. and {Dekens}, F. and {Demers}, R. and {Grady}, K. and {Jackson}, C. and {Kuan}, G. and {Kruk}, J. and {Melton}, M. and {Nemati}, B. and {Parvin}, B. and {Poberezhskiy}, I. and {Peddie}, C. and {Ruffa}, J. and {Wallace}, J.~K. and {Whipple}, A. and {Wollack}, E. and {Zhao}, F.},
        title = "{Wide-Field InfrarRed Survey Telescope-Astrophysics Focused Telescope Assets WFIRST-AFTA 2015 Report}",
      journal = {arXiv e-prints},
         year = 2015,
        month = mar,
          eid = {arXiv:1503.03757},
        pages = {arXiv:1503.03757},
          doi = {10.48550/arXiv.1503.03757},
archivePrefix = {arXiv},
       eprint = {1503.03757},
 primaryClass = {astro-ph.IM},
       adsurl = {https://scixplorer.org/abs/2015arXiv150303757S}
}

@ARTICLE{Akeson2019,
       author = {{Akeson}, Rachel and {Armus}, Lee and {Bachelet}, Etienne and {Bailey}, Vanessa and {Bartusek}, Lisa and {Bellini}, Andrea and {Benford}, Dominic and {Bennett}, David and {Bhattacharya}, Aparna and {Bohlin}, Ralph and {Boyer}, Martha and {Bozza}, Valerio and {Bryden}, Geoffrey and {Calchi Novati}, Sebastiano and {Carpenter}, Kenneth and {Casertano}, Stefano and {Choi}, Ami and {Content}, David and {Dayal}, Pratika and {Dressler}, Alan and {Dor{\'e}}, Olivier and {Fall}, S. Michael and {Fan}, Xiaohui and {Fang}, Xiao and {Filippenko}, Alexei and {Finkelstein}, Steven and {Foley}, Ryan and {Furlanetto}, Steven and {Kalirai}, Jason and {Gaudi}, B. Scott and {Gilbert}, Karoline and {Girard}, Julien and {Grady}, Kevin and {Greene}, Jenny and {Guhathakurta}, Puragra and {Heinrich}, Chen and {Hemmati}, Shoubaneh and {Hendel}, David and {Henderson}, Calen and {Henning}, Thomas and {Hirata}, Christopher and {Ho}, Shirley and {Huff}, Eric and {Hutter}, Anne and {Jansen}, Rolf and {Jha}, Saurabh and {Johnson}, Samson and {Jones}, David and {Kasdin}, Jeremy and {Kelly}, Patrick and {Kirshner}, Robert and {Koekemoer}, Anton and {Kruk}, Jeffrey and {Lewis}, Nikole and {Macintosh}, Bruce and {Madau}, Piero and {Malhotra}, Sangeeta and {Mandel}, Kaisey and {Massara}, Elena and {Masters}, Daniel and {McEnery}, Julie and {McQuinn}, Kristen and {Melchior}, Peter and {Melton}, Mark and {Mennesson}, Bertrand and {Peeples}, Molly and {Penny}, Matthew and {Perlmutter}, Saul and {Pisani}, Alice and {Plazas}, Andr{\'e}s and {Poleski}, Radek and {Postman}, Marc and {Ranc}, Cl{\'e}ment and {Rauscher}, Bernard and {Rest}, Armin and {Roberge}, Aki and {Robertson}, Brant and {Rodney}, Steven and {Rhoads}, James and {Rhodes}, Jason and {Ryan}, Jr., Russell and {Sahu}, Kailash and {Sand}, David and {Scolnic}, Dan and {Seth}, Anil and {Shvartzvald}, Yossi and {Siellez}, Karelle and {Smith}, Arfon and {Spergel}, David and {Stassun}, Keivan and {Street}, Rachel and {Strolger}, Louis-Gregory and {Szalay}, Alexander and {Trauger}, John and {Troxel}, M.~A. and {Turnbull}, Margaret and {van der Marel}, Roeland and {von der Linden}, Anja and {Wang}, Yun and {Weinberg}, David and {Williams}, Benjamin and {Windhorst}, Rogier and {Wollack}, Edward and {Wu}, Hao-Yi and {Yee}, Jennifer and {Zimmerman}, Neil},
        title = "{The Wide Field Infrared Survey Telescope: 100 Hubbles for the 2020s}",
      journal = {arXiv e-prints},
         year = 2019,
        month = feb,
          eid = {arXiv:1902.05569},
        pages = {arXiv:1902.05569},
          doi = {10.48550/arXiv.1902.05569},
archivePrefix = {arXiv},
       eprint = {1902.05569},
 primaryClass = {astro-ph.IM},
       adsurl = {https://scixplorer.org/abs/2019arXiv190205569A}
}

@ARTICLE{Mosby2020,
       author = {{Mosby}, Gregory and {Rauscher}, Bernard J. and {Bennett}, Chris and {Cheng}, Edward S. and {Cheung}, Stephanie and {Cillis}, Analia and {Content}, David and {Cottingham}, Dave and {Foltz}, Roger and {Gygax}, John and {Hill}, Robert J. and {Kruk}, Jeffrey W. and {Mah}, Jon and {Meier}, Lane and {Merchant}, Chris and {Miko}, Laddawan and {Piquette}, Eric C. and {Waczynski}, Augustyn and {Wen}, Yiting},
        title = "{Properties and characteristics of the Nancy Grace Roman Space Telescope H4RG-10 detectors}",
      journal = {Journal of Astronomical Telescopes, Instruments, and Systems},
         year = 2020,
        month = oct,
       volume = {6},
          eid = {046001},
        pages = {046001},
          doi = {10.1117/1.JATIS.6.4.046001},
archivePrefix = {arXiv},
       eprint = {2005.00505},
 primaryClass = {astro-ph.IM},
       adsurl = {https://scixplorer.org/abs/2020JATIS...6d6001M}
}

@ARTICLE{WFIRST2019,
       author = {{WFIRST Astrometry Working Group} and {Sanderson}, Robyn E. and {Bellini}, Andrea and {Casertano}, Stefano and {Lu}, Jessica R. and {Melchior}, Peter and {Libralato}, Mattia and {Bennett}, David and {Shao}, Michael and {Rhodes}, Jason and {Sohn}, Sangmo Tony and {Malhotra}, Sangeeta and {Gaudi}, Scott and {Fall}, S. Michael and {Nelan}, Ed and {Guhathakurta}, Puragra and {Anderson}, Jay and {Ho}, Shirley},
        title = "{Astrometry with the Wide-Field Infrared Space Telescope}",
      journal = {Journal of Astronomical Telescopes, Instruments, and Systems},
         year = 2019,
        month = oct,
       volume = {5},
          eid = {044005},
        pages = {044005},
          doi = {10.1117/1.JATIS.5.4.044005},
archivePrefix = {arXiv},
       eprint = {1712.05420},
 primaryClass = {astro-ph.IM},
       adsurl = {https://scixplorer.org/abs/2019JATIS...5d4005W}
}

@ARTICLE{McKinnon2026,
       author = {{McKinnon}, Kevin A. and {van der Marel}, Roeland P.},
        title = "{Simulating Roman+Gaia Combined Astrometry, Parallaxes, and Proper Motions}",
      journal = {\pasp},
         year = 2026,
        month = apr,
       volume = {138},
       number = {4},
          eid = {044507},
        pages = {044507},
          doi = {10.1088/1538-3873/ae5a73},
archivePrefix = {arXiv},
       eprint = {2602.00310},
 primaryClass = {astro-ph.IM},
       adsurl = {https://scixplorer.org/abs/2026PASP..138d4507M}
}

@INPROCEEDINGS{Schlieder2024,
       author = {{Schlieder}, Joshua E. and {Barclay}, Thomas and {Barnes}, Amethyst and {Bray}, Evan and {Choi}, Ami and {Cromey}, Benjamin and {Delker}, Thomas and {Finch}, Timothy and {Frater}, Eric H. and {Hill}, Robert J. and {Kruk}, Jeffrey and {Lasco}, Jeffrey and {Louie}, Dana R. and {Malhotra}, Sangeeta and {McEnery}, Julie E. and {Mosby}, Gregory and {Paine}, Jennie and {Perkins}, Jeremy S. and {Rauscher}, Bernard J. and {Rhoads}, James E. and {Rizzo}, Maxime and {Sabatke}, Derek and {Schweickart}, Rusty and {Shukis}, Diana and {Switzer}, Eric R. and {Wollack}, Edward J. and {Zellem}, Robert T. and {Zimmerman}, Neil T.},
        title = "{Survey science with the Nancy Grace Roman Space Telescope Wide Field Instrument}",
    booktitle = {Space Telescopes and Instrumentation 2024: Optical, Infrared, and Millimeter Wave},
         year = 2024,
       editor = {{Coyle}, Laura E. and {Matsuura}, Shuji and {Perrin}, Marshall D.},
       series = {Society of Photo-Optical Instrumentation Engineers (SPIE) Conference Series},
       volume = {13092},
        month = aug,
          eid = {130920S},
        pages = {130920S},
          doi = {10.1117/12.3020622},
       adsurl = {https://scixplorer.org/abs/2024SPIE13092E..0SS}
}

@ARTICLE{RomanGPS2025,
       author = {{Roman Galactic Plane Survey Definition Committee}},
        title = "{Roman Galactic Plane Survey Definition Committee Report}",
      journal = {arXiv e-prints},
         year = 2025,
        month = nov,
          eid = {arXiv:2511.07494},
        pages = {arXiv:2511.07494},
          doi = {10.48550/arXiv.2511.07494},
archivePrefix = {arXiv},
       eprint = {2511.07494},
 primaryClass = {astro-ph.GA},
       adsurl = {https://scixplorer.org/abs/2025arXiv251107494G}
}

@ARTICLE{GaiaDR4,
       author = {{Gaia Collaboration} and {Brown}, A.~G.~A. and {Vallenari}, A. and {Sahlmann}, J. and {de Bruijne}, J.~H.~J. and {Prusti}, T. and {Arenou}, F. and {Babusiaux}, C. and {Bakker}, J. and {Barbier}, A. and {Biermann}, M. and {Creevey}, O.~L. and {Ducourant}, C. and {Evans}, D.~W. and {Eyer}, L. and {Jordi}, C. and {Klioner}, S.~A. and {Lammers}, U. and {Lindegren}, L. and {Luri}, X. and {Mignard}, F. and {Randich}, S. and {Sartoretti}, P. and {Smiljanic}, R. and {Tanga}, P. and {Teyssier}, D. and {Walton}, N.~A. and {Aerts}, C. and {Bailer-Jones}, C.~A.~L. and {Bastian}, U. and {Cropper}, M. and {Drimmel}, R. and {Hutton}, A. and {Jansen}, F. and {Katz}, D. and {Lattanzi}, M.~G. and {Nicolas}, C. and {Soubiran}, C. and {Th{\'e}venin}, F. and {van Leeuwen}, F. and {Andrae}, R. and {Audard}, M. and {Blomme}, R. and {Casta{\~n}eda}, J. and {De Angeli}, F. and {Fabricius}, C. and {Fouesneau}, M. and {Fr{\'e}mat}, Y. and {Galluccio}, L. and {Guerrier}, A. and {Heiter}, U. and {Masana}, E. and {Messineo}, R. and {Nienartowicz}, K. and {Pailler}, F. and {Panuzzo}, P. and {Roux}, W. and {Seabroke}, G.~M. and {Sordo}, R. and {Gracia-Abril}, G. and {Mora}, A. and {Portell}, J. and {Altmann}, M. and {Benson}, K. and {Berthier}, J. and {Burgess}, P.~W. and {Busonero}, D. and {Busso}, G. and {Cacciari}, C. and {C{\'a}novas}, H. and {Carrasco}, J.~M. and {Carry}, B. and {Cellino}, A. and {Cheek}, N. and {Clementini}, G. and {Damerdji}, Y. and {Davidson}, M. and {de Teodoro}, P. and {Delchambre}, L. and {Dell'Oro}, A. and {Fraile Garcia}, E. and {Garabato}, D. and {Garc{\'\i}a-Lario}, P. and {Garralda Torres}, N. and {Gavras}, P. and {Haigron}, R. and {Hambly}, N.~C. and {Harrison}, D.~L. and {Hatzidimitriou}, D. and {Hern{\'a}ndez}, J. and {Hestroffer}, D. and {Hodgkin}, S.~T. and {Holl}, B. and {Jamal}, S. and {Jevardat de Fombelle}, G. and {Jordan}, S. and {Krone-Martins}, A. and {Lanzafame}, A.~C. and {Lobel}, A. and {L{\"o}ffler}, W. and {Lorca}, A. and {Marchal}, O. and {Marrese}, P.~M. and {Moitinho}, A. and {Montegriffo}, P. and {Muinonen}, K. and {Nu{\~n}ez Campos}, M. and {Oreshina-Slezak}, I. and {Osborne}, P. and {Pancino}, E. and {Pauwels}, T. and {Recio-Blanco}, A. and {Riello}, M. and {Robin}, A.~C. and {Roegiers}, T. and {Sarro}, L.~M. and {Siopis}, C. and {Smith}, M. and {Sozzetti}, A. and {Utrilla}, E. and {Weingrill}, K. and {Zhao}, H. and {Abbas}, U. and {{\'A}brah{\'a}m}, P. and {Abreu Aramburu}, A. and {Ahmed}, S. and {Akhmetov}, V.~S. and {Alessi}, B. and {Almeida}, D. and {Altavilla}, G. and {{\'A}lvarez}, M.~A. and {Anders}, F. and {Anderson}, R.~I. and {Anglada Varela}, E. and {Antoja}, T. and {Baig}, S. and {Baines}, D. and {Bakaev}, N. and {Baker}, S.~G. and {Balaguer-N{\'u}{\~n}ez}, L. and {Balog}, Z. and {Barache}, C. and {Barbieri}, A. and {Barstow}, M.~A. and {Bartolom{\'e}}, S. and {Bashi}, D. and {Bassilana}, J.-L. and {Baudeau}, N. and {Becciani}, U. and {Bellas-Velidis}, I. and {Bellazzini}, M. and {Beordo}, W. and {Bernet}, M. and {Bertolotto}, C. and {Bertone}, S. and {Bianchi}, L. and {Binnenfeld}, A. and {Bland-Hawthorn}, J. and {Boch}, T. and {Boeche}, C. and {Boix Duran}, F. and {Bombrun}, A. and {Bossini}, D. and {Bouquillon}, S. and {Bragaglia}, A. and {Braine}, J. and {Bramante}, L. and {Breedt}, E. and {Brouillet}, N. and {Bucciarelli}, B. and {Butkevich}, A.~G. and {Buzzi}, R. and {Caballero}, I. and {Cabezas}, D. and {Caffau}, E. and {Cancelliere}, R. and {Cantat-Gaudin}, T. and {Cantero Mitjans}, C. and {Capilla Guilarte}, D. and {Carballo}, R. and {Carlucci}, T. and {Carnerero}, M.~I. and {Casamiquela}, L. and {Casey}, A.~R. and {Cassam-Chena{\"\i}}, G. and {Castellani}, M. and {Castro-Ginard}, A. and {Cesare}, V. and {Chamarthi}, S. and {Charlot}, P. and {Chaudet}, C. and {Chemin}, L. and {Chiavassa}, A. and {Chornay}, N. and {Chosson}, D. and {Chritin}, M. and {Cooper}, W.~J. and {Cornez}, T. and {Couanon}, A. and {Cowell}, S.},
        title = "{Gaia Data Release 4. Content and Properties}",
      journal = {arXiv e-prints},
         year = 2026,
        month = dec,
          eid = {arXiv:2612.06191},
        pages = {arXiv:2612.06191},
          doi = {10.48550/arXiv.2612.06191},
archivePrefix = {arXiv},
       eprint = {2612.06191},
 primaryClass = {astro-ph.IM},
       adsurl = {https://scixplorer.org/abs/2026arXiv261206191G}
}

@ARTICLE{Hernandez2026,
       author = {{Hern{\'a}ndez}, J. and {Lindegren}, L. and {Klioner}, S. and {Bastian}, U. and {Bombrun}, A. and {Crowley}, C. and {Gerlach}, E. and {Ramos-Lerate}, M. and {Steidelm{\"u}ller}, H. and {Casta{\~n}eda}, J. and {Davidson}, M. and {Rowell}, N. and {de Torres}, A. and {Delgado}, A. and {Sahlmann}, J. and {Teyssier}, D. and {Hobbs}, D. and {Dolgakov}, I. and {Geyer}, R. and {Meichsner}, J. and {Torra}, F. and {Biermann}, M. and {Lammers}, U. and {Ortiz de Landaluce}, I. and {Gaillard}, N. and {Fabricius}, C. and {Portell}, J. and {Gracia-Abril}, G. and {Abbas}, U. and {Abreu Aramburu}, A. and {Akhmetov}, V.~S. and {Altmann}, M. and {Balaguer-N{\'u}{\~n}ez}, L. and {Balog}, Z. and {Barache}, C. and {Becciani}, U. and {Bernet}, M. and {Bertolotto}, C. and {Bertone}, S. and {Bianchi}, L. and {Bouquillon}, S. and {Brown}, A.~G.~A. and {Bucciarelli}, B. and {Busonero}, D. and {Butkevich}, A.~G. and {Buzzi}, R. and {Cabezas}, D. and {Cancelliere}, R. and {C{\'a}novas}, H. and {Carlucci}, T. and {Cesare}, V. and {Charlot}, P. and {Crosta}, M. and {Drimmel}, R. and {Esquej}, P. and {Fernandez Centeno}, A. and {Fern{\'a}ndez-Hern{\'a}ndez}, J. and {Fienga}, A. and {Filipello}, L. and {Fraile Garcia}, E. and {Gai}, M. and {Garralda Torres}, N. and {Guerra}, R. and {Guti{\'e}rrez-S{\'a}nchez}, R. and {Hambly}, N.~C. and {Hilger}, T. and {Hurtado Moreno}, J. and {Jordan}, S. and {Jorissen}, A. and {Lattanzi}, M.~G. and {Liao}, S. and {Licata}, E. and {Lister}, T.~A. and {L{\"o}ffler}, W. and {L{\'o}pez-Miralles}, J. and {Manche}, H. and {Marchant}, J.~M. and {Mar{\'\i}n Pina}, D. and {Mart{\'\i}n-Fleitas}, J.~M. and {Masip}, A. and {McMillan}, P.~J. and {Mignard}, F. and {Mints}, A. and {Molina}, D. and {Montero}, A. and {Mora}, A. and {Morbidelli}, R. and {Mudimadugula}, R. and {Nu{\~n}ez Campos}, M. and {Pagani}, C. and {Panuzzo}, P. and {del Peloso}, E.~F. and {Perina}, S. and {Poggio}, E. and {Prusti}, T. and {Re Fiorentin}, P. and {Riva}, A. and {Sagrist{\`a} Sell{\'e}s}, A. and {Sanchez Gimenez}, V. and {Sarasso}, M. and {Sciacca}, E. and {Serpell}, E. and {Smart}, R.~L. and {Souami}, D. and {Spagna}, A. and {Steele}, I.~A. and {Stuhlinger}, M. and {Taris}, F. and {Utrilla}, E. and {Vecchiato}, A. and {Villar}, E. and {Weingrill}, K.},
        title = "{Gaia Data Release 4: The astrometric solution}",
      journal = {arXiv e-prints},
         year = 2026,
        month = dec,
          eid = {arXiv:2612.03167},
        pages = {arXiv:2612.03167},
          doi = {10.48550/arXiv.2612.03167},
archivePrefix = {arXiv},
       eprint = {2612.03167},
 primaryClass = {astro-ph.GA},
       adsurl = {https://scixplorer.org/abs/2026arXiv261203167H}
}

@misc{Bushouse2022,
       author = {{Bushouse}, Howard and {Eisenhamer}, Jonathan and {Dencheva}, Nadia and {Davies}, James and {Greenfield}, Perry and {Morrison}, Jane and {Hodge}, Phil and {Simon}, Bernie and {Grumm}, David and {Droettboom}, Michael and {Slavich}, Edward and {Sosey}, Megan and {Pauly}, Tyler and {Miller}, Todd and {Jedrzejewski}, Robert and {Hack}, Warren and {Davis}, David and {Crawford}, Steven and {Law}, David and {Gordon}, Karl and {Regan}, Michael and {Cara}, Mihai and {MacDonald}, Ken and {Bradley}, Larry and {Shanahan}, Clare and {Jamieson}, William},
        title = "{JWST Calibration Pipeline}",
         year = 2022,
        month = aug,
          eid = {10.5281/zenodo.7038885},
          doi = {10.5281/zenodo.7038885},
      version = {1.7.0},
    publisher = {Zenodo},
       adsurl = {https://scixplorer.org/abs/2022zndo...7038885B}
}

@ARTICLE{Sirianni2005,
       author = {{Sirianni}, M. and {Jee}, M.~J. and {Ben{\'\i}tez}, N. and {Blakeslee}, J.~P. and {Martel}, A.~R. and {Meurer}, G. and {Clampin}, M. and {De Marchi}, G. and {Ford}, H.~C. and {Gilliland}, R. and {Hartig}, G.~F. and {Illingworth}, G.~D. and {Mack}, J. and {McCann}, W.~J.},
        title = "{The Photometric Performance and Calibration of the Hubble Space Telescope Advanced Camera for Surveys}",
      journal = {\pasp},
         year = 2005,
        month = oct,
       volume = {117},
       number = {836},
        pages = {1049-1112},
          doi = {10.1086/444553},
archivePrefix = {arXiv},
       eprint = {astro-ph/0507614},
 primaryClass = {astro-ph},
       adsurl = {https://scixplorer.org/abs/2005PASP..117.1049S}
}

@ARTICLE{Holtzman1995,
       author = {{Holtzman}, Jon A. and {Burrows}, Christopher J. and {Casertano}, Stefano and {Hester}, J. Jeff and {Trauger}, John T. and {Watson}, Alan M. and {Worthey}, Guy},
        title = "{The Photometric Performance and Calibration of WFPC2}",
      journal = {\pasp},
         year = 1995,
        month = nov,
       volume = {107},
        pages = {1065},
          doi = {10.1086/133664},
       adsurl = {https://scixplorer.org/abs/1995PASP..107.1065H}
}

@ARTICLE{Smith2010b,
       author = {{Smith}, Nathan and {Bally}, John and {Walborn}, Nolan R.},
        title = "{HST/ACS H{\ensuremath{\alpha}} imaging of the Carina Nebula: outflow activity traced by irradiated Herbig-Haro Jets}",
      journal = {\mnras},
         year = 2010,
        month = jun,
       volume = {405},
       number = {2},
        pages = {1153-1186},
          doi = {10.1111/j.1365-2966.2010.16520.x},
archivePrefix = {arXiv},
       eprint = {1002.4898},
 primaryClass = {astro-ph.SR},
       adsurl = {https://scixplorer.org/abs/2010MNRAS.405.1153S}
}

@INPROCEEDINGS{Kimble2008,
       author = {{Kimble}, Randy A. and {MacKenty}, John W. and {O'Connell}, Robert W. and {Townsend}, Jacqueline A.},
        title = "{Wide Field Camera 3: a powerful new imager for the Hubble Space Telescope}",
    booktitle = {Space Telescopes and Instrumentation 2008: Optical, Infrared, and Millimeter},
         year = 2008,
       editor = {{Oschmann}, Jr., Jacobus M. and {de Graauw}, Mattheus W.~M. and {MacEwen}, Howard A.},
       series = {Society of Photo-Optical Instrumentation Engineers (SPIE) Conference Series},
       volume = {7010},
        month = jul,
          eid = {70101E},
        pages = {70101E},
          doi = {10.1117/12.789581},
       adsurl = {https://scixplorer.org/abs/2008SPIE.7010E..1EK}
}

@ARTICLE{WrightMIRI2023,
       author = {{Wright}, Gillian S. and {Rieke}, George H. and {Glasse}, Alistair and {Ressler}, Michael and {Garc{\'\i}a Mar{\'\i}n}, Macarena and {Aguilar}, Jonathan and {Alberts}, Stacey and {{\'A}lvarez-M{\'a}rquez}, Javier and {Argyriou}, Ioannis and {Banks}, Kimberly and {Baudoz}, Pierre and {Boccaletti}, Anthony and {Bouchet}, Patrice and {Bouwman}, Jeroen and {Brandl}, Bernard R. and {Breda}, David and {Bright}, Stacey and {Cale}, Steven and {Colina}, Luis and {Cossou}, Christophe and {Coulais}, Alain and {Cracraft}, Misty and {De Meester}, Wim and {Dicken}, Daniel and {Engesser}, Michael and {Etxaluze}, Mireya and {Fox}, Ori D. and {Friedman}, Scott and {Fu}, Henry and {Gasman}, Danny and {G{\'a}sp{\'a}r}, Andr{\'a}s and {Gastaud}, Ren{\'e} and {Geers}, Vincent and {Glauser}, Adrian Michael and {Gordon}, Karl D. and {Greene}, Thomas and {Greve}, Thomas R. and {Grundy}, Timothy and {G{\"u}del}, Manuel and {Guillard}, Pierre and {Haderlein}, Peter and {Hashimoto}, Ryan and {Henning}, Thomas and {Hines}, Dean and {Holler}, Bryan and {Detre}, {\"O}rs Hunor and {Jahromi}, Amir and {James}, Bryan and {Jones}, Olivia C. and {Justtanont}, Kay and {Kavanagh}, Patrick and {Kendrew}, Sarah and {Klaassen}, Pamela and {Krause}, Oliver and {Labiano}, Alvaro and {Lagage}, Pierre-Olivier and {Lambros}, Scott and {Larson}, Kirsten and {Law}, David and {Lee}, David and {Libralato}, Mattia and {Lorenzo Alverez}, Jose and {Meixner}, Margaret and {Morrison}, Jane and {Mueller}, Migo and {Murray}, Katherine and {Mycroft}, Matthew and {Myers}, Richard and {Nayak}, Omnarayani and {Naylor}, Bret and {Nickson}, Bryony and {Noriega-Crespo}, Alberto and {{\"O}stlin}, G{\"o}ran and {O'Sullivan}, Brian and {Ottens}, Richard and {Patapis}, Polychronis and {Penanen}, Konstantin and {Pietraszkiewicz}, Martin and {Ray}, Tom and {Regan}, Michael and {Roteliuk}, Anthony and {Royer}, Pierre and {Samara-Ratna}, Piyal and {Samuelson}, Bridget and {Sargent}, Beth A. and {Scheithauer}, Silvia and {Schneider}, Analyn and {Schreiber}, J{\"u}rgen and {Shaughnessy}, Bryan and {Sheehan}, Evan and {Shivaei}, Irene and {Sloan}, G.~C. and {Tamas}, Laszlo and {Teague}, Kelly and {Temim}, Tea and {Tikkanen}, Tuomo and {Tustain}, Samuel and {van Dishoeck}, Ewine F. and {Vandenbussche}, Bart and {Weilert}, Mark and {Whitehouse}, Paul and {Wolff}, Schuyler},
        title = "{The Mid-infrared Instrument for JWST and Its In-flight Performance}",
      journal = {\pasp},
         year = 2023,
        month = apr,
       volume = {135},
       number = {1046},
          eid = {048003},
        pages = {048003},
          doi = {10.1088/1538-3873/acbe66},
       adsurl = {https://scixplorer.org/abs/2023PASP..135d8003W}
}

@ARTICLE{Benjamin2003,
       author = {{Benjamin}, Robert A. and {Churchwell}, E. and {Babler}, Brian L. and {Bania}, T.~M. and {Clemens}, Dan P. and {Cohen}, Martin and {Dickey}, John M. and {Indebetouw}, R{\'e}my and {Jackson}, James M. and {Kobulnicky}, Henry A. and {Lazarian}, Alex and {Marston}, A.~P. and {Mathis}, John S. and {Meade}, Marilyn R. and {Seager}, Sara and {Stolovy}, S.~R. and {Watson}, C. and {Whitney}, Barbara A. and {Wolff}, Michael J. and {Wolfire}, Mark G.},
        title = "{GLIMPSE. I. An SIRTF Legacy Project to Map the Inner Galaxy}",
      journal = {\pasp},
         year = 2003,
        month = aug,
       volume = {115},
       number = {810},
        pages = {953-964},
          doi = {10.1086/376696},
archivePrefix = {arXiv},
       eprint = {astro-ph/0306274},
 primaryClass = {astro-ph},
       adsurl = {https://scixplorer.org/abs/2003PASP..115..953B}
}

@ARTICLE{Carraro2001,
       author = {{Carraro}, G. and {Patat}, F. and {Baumgardt}, H.},
        title = "{Star clusterings in the Carina complex: vec \{UBVRI\} photometry of NGC 3324 and Loden 165}",
      journal = {\aap},
         year = 2001,
        month = may,
       volume = {371},
        pages = {107-114},
          doi = {10.1051/0004-6361:20010307},
archivePrefix = {arXiv},
       eprint = {astro-ph/0102387},
 primaryClass = {astro-ph},
       adsurl = {https://scixplorer.org/abs/2001A&A...371..107C}
}

@ARTICLE{Bisht2021,
       author = {{Bisht}, D. and {Zhu}, Qingfeng and {Yadav}, R.~K.~S. and {Ganesh}, Shashikiran and {Rangwal}, Geeta and {Durgapal}, Alok and {Sariya}, Devesh P. and {Jiang}, Ing-Guey},
        title = "{Multicolour photometry and Gaia EDR3 astrometry of two couples of binary clusters (NGC 5617 and Trumpler 22) and (NGC 3293 and NGC 3324)}",
      journal = {\mnras},
         year = 2021,
        month = jun,
       volume = {503},
       number = {4},
        pages = {5929-5947},
          doi = {10.1093/mnras/stab691},
archivePrefix = {arXiv},
       eprint = {2103.04596},
 primaryClass = {astro-ph.GA},
       adsurl = {https://scixplorer.org/abs/2021MNRAS.503.5929B}
}

@ARTICLE{Cheng2022,
       author = {{Cheng}, Yu and {Tan}, Jonathan C. and {Tobin}, John J. and {Fedriani}, Rub{\'e}n and {Andersen}, Morten and {Wang}, Junfeng},
        title = "{The Disk Population in a Distant Massive Protocluster}",
      journal = {\apj},
         year = 2022,
        month = dec,
       volume = {940},
       number = {2},
          eid = {124},
        pages = {124},
          doi = {10.3847/1538-4357/ac9b54},
archivePrefix = {arXiv},
       eprint = {2210.09870},
 primaryClass = {astro-ph.GA},
       adsurl = {https://scixplorer.org/abs/2022ApJ...940..124C}
}

@ARTICLE{Cheng2020b,
       author = {{Cheng}, Yu and {Andersen}, Morten and {Tan}, Jonathan},
        title = "{Stellar Variability in a Forming Massive Star Cluster}",
      journal = {\apj},
         year = 2020,
        month = jul,
       volume = {897},
       number = {1},
          eid = {51},
        pages = {51},
          doi = {10.3847/1538-4357/ab93bc},
archivePrefix = {arXiv},
       eprint = {2005.08198},
 primaryClass = {astro-ph.GA},
       adsurl = {https://scixplorer.org/abs/2020ApJ...897...51C}
}

@ARTICLE{Kuhn2021,
       author = {{Kuhn}, Michael A. and {de Souza}, Rafael S. and {Krone-Martins}, Alberto and {Castro-Ginard}, Alfred and {Ishida}, Emille E.~O. and {Povich}, Matthew S. and {Hillenbrand}, Lynne A. and {COIN Collaboration}},
        title = "{SPICY: The Spitzer/IRAC Candidate YSO Catalog for the Inner Galactic Midplane}",
      journal = {\apjs},
         year = 2021,
        month = jun,
       volume = {254},
       number = {2},
          eid = {33},
        pages = {33},
          doi = {10.3847/1538-4365/abe465},
archivePrefix = {arXiv},
       eprint = {2011.12961},
 primaryClass = {astro-ph.GA},
       adsurl = {https://scixplorer.org/abs/2021ApJS..254...33K}
}

@ARTICLE{AndersonKing2000,
       author = {{Anderson}, Jay and {King}, Ivan R.},
        title = "{Toward High-Precision Astrometry with WFPC2. I. Deriving an Accurate Point-Spread Function}",
      journal = {\pasp},
         year = 2000,
        month = oct,
       volume = {112},
       number = {776},
        pages = {1360-1382},
          doi = {10.1086/316632},
archivePrefix = {arXiv},
       eprint = {astro-ph/0006325},
 primaryClass = {astro-ph},
       adsurl = {https://scixplorer.org/abs/2000PASP..112.1360A}
}

@ARTICLE{Bellini2011,
       author = {{Bellini}, A. and {Anderson}, J. and {Bedin}, L.~R.},
        title = "{Astrometry and Photometry with HST WFC3. II. Improved Geometric-Distortion Corrections for 10 Filters of the UVIS Channel}",
      journal = {\pasp},
         year = 2011,
        month = may,
       volume = {123},
       number = {903},
        pages = {622},
          doi = {10.1086/659878},
archivePrefix = {arXiv},
       eprint = {1102.5218},
 primaryClass = {astro-ph.IM},
       adsurl = {https://scixplorer.org/abs/2011PASP..123..622B}
}
\bibliographystyle{aasjournalv7}

\end{document}